\documentclass[aps,prd,twocolumn,superscriptaddress]{revtex4-2}
\usepackage{amsmath}
\usepackage{graphicx}
\usepackage{dcolumn}
\usepackage{bm}
\usepackage{float} 
\usepackage{hyperref} 
\usepackage{xcolor} 
\usepackage{booktabs}
\usepackage{comment}
\usepackage[caption=false]{subfig}

\usepackage{placeins}
 \usepackage{pifont,xcolor}

\usepackage{xcolor}

\definecolor{darkgreen}{rgb}{0.0,0.45,0.0}

\definecolor{purple}{rgb}{0.5,0.0,0.5}

\definecolor{red}{rgb}{0.5,0.0,0.0}

\definecolor{orange}{rgb}{0.7,0.3,0.0}

\definecolor{dvkteal}{rgb}{0.0,0.5,0.55}

\definecolor{cornflowerblue}{rgb}{0.392,0.584,0.929}

\newcommand{\dendrogr}{\textsc{Dendro-GR}}

\begin{document}

\preprint{APS/123-QED}

\title{Towards Higher Accuracy Gravitational Waveforms with Compact Finite Differences}

\author{Andrew Carroll}
\email{andrew.ajc.carroll@gmail.com}
\affiliation{Department of Physics and Astronomy, Brigham Young University, Provo, Utah 84602, USA}

\author{\href{https://orcid.org/0009-0001-6860-923X}{Nathanael Garey}}
\email{nathanaelgarey.garey9@gmail.com}
\affiliation{Department of Physics and Astronomy, Brigham Young University, Provo, Utah 84602, USA}

\author{\href{https://orcid.org/0000-0003-2164-8001}{Eric W. Hirschmann}}
\email{ehirsch@byu.edu}
\affiliation{Department of Physics and Astronomy, Brigham Young University, Provo, Utah 84602, USA}

\author{\href{https://orcid.org/0000-0002-6142-5542}{David Neilsen}}
\email{david.neilsen@byu.edu}
\affiliation{Department of Physics and Astronomy, Brigham Young University, Provo, Utah 84602, USA}

\author{Luke Papenfuss}
\email{lukepapenfuss13@gmail.com}
\affiliation{Department of Physics and Astronomy, Brigham Young University, Provo, Utah 84602, USA}

\author{\href{https://orcid.org/0000-0003-0610-0806}{David F. Van Komen}}
\email{david.vankomen@gmail.com}
\affiliation{Kahlert School of Computing, University of Utah, Salt Lake City, Utah 84112, USA}

\author{James Bleazard}
\email{jambleaz@outlook.com}
\affiliation{Department of Physics and Astronomy, Brigham Young University, Provo, Utah 84602, USA}

\date{\today}

\begin{abstract}
Next generation
gravitational wave detectors will require numerical
relativity waveforms much more accurate than those computed today.
To address this challenge, we develop compact finite 
difference (CFD) operators for numerical
relativity and implement them in the \dendrogr\ code.  
We generalize the approach of Wu
and Kim, in which boundary closures extrapolate the solution with a
high-order polynomial, so that stencils at and near boundaries remain
centered-like.  Our generalization leaves free
parameters in both the interior and boundary stencils, which
are fixed to minimize a measure of spectral error.
The result is families of spectrally
optimized, fourth and sixth order operators for first and second
derivatives.  We test the operators on the Maxwell equations, Burgers'
equation, a nonlinear sigma model, and Teukolsky gravitational waves
evolved with the full BSSN equations.  In these tests the fourth order
CFDs give errors comparable to fourth order explicit operators at
twice the resolution, and the sixth order CFDs reduce the error by
about an order of magnitude relative to sixth order explicit
operators.  Finally, we evolve a Schwarzschild black hole 
in spherical symmetry using the puncture gauge.  
The presence of the black hole introduces new numerical challenges in using CFDs.  We introduce a hybrid CFD operator combined with an explicit operator restricted to a ``core" region near the singularity.  We improve the Kreiss-Oliger dissipation by weighting it by the shift to suppress noise near the black hole horizon.  
With these modifications, the
fourth order hybrid operator reduces the constraint violation outside the
horizon by a factor of $\simeq 50$ relative to current explicit practice,
and the sixth order hybrid by up to a factor of three.  Both
modifications are point-wise and carry over directly to
three-dimensional binary black hole simulations.
\end{abstract}
\maketitle
 

\section{Introduction}
\label{sec:intro}

The last decade has seen dramatic growth in the field of gravitational wave astronomy~\cite{Abbott2016b,GWTC1,GWTC2,GWTC3,GWTC4,GWTC5,theligoscientificcollaboration2026gwtc60observationsendfourth}. LIGO-Virgo-KAGRA (LVK) has discovered the gravitational wave signals of
nearly five hundred compact mergers, the majority being binary black hole mergers~\cite{theligoscientificcollaboration2026gwtc60observationsendfourth}.  Additional detections will continue to be made and new gravitational wavebands will open up with planned and proposed gravitational wave detectors~\cite{Maggiore2020_ET,Reitze2019_CosmicExplorer,Evans2021_CEHorizon}.  With these, there will come an increasing need for more comprehensive and ever more accurate simulated gravitational waveforms~\cite{Lindblom2008AccuracyStandards,Purrer2020_AccuracyRequirements,Jan2024AccuracyLimitations}.  

While the exact level of precision required is not entirely clear, there is broad agreement that significant improvements in simulation fidelity will be required~\cite{Lindblom2008AccuracyStandards,Purrer2020_AccuracyRequirements,Jan2024AccuracyLimitations}.
For example, future gravitational wave detectors such as
LISA, Einstein Telescope, and Cosmic Explorer will have higher signal-to-noise
ratios than current detectors~\cite{Maggiore2020_ET,Reitze2019_CosmicExplorer,Evans2021_CEHorizon}. This will increase accuracy requirements
for simulated waveforms; some estimates suggest by as much as two orders of
magnitude~\cite{Ferguson2021_Readiness,Purrer2020_AccuracyRequirements,Jan2024AccuracyLimitations,Thompson2025}.
While there are some 
ideas~\cite{Fernando2019,Fernando2023,Black2025_ORBIT,Etienne2024,Assumpcao2022_HyperbolicRelaxation,Tootle2025,Daszuta2024} 
of how to improve the efficiency and accuracy of current numerical relativity codes, the size of the hoped for increase is daunting.
 
Current numerical relativity codes run on CPUs have probably wrung about as much
efficiency and time savings as possible from standard finite difference
and finite volume techniques.  Adaptive methods have become fairly state-of-the-art,
and a number of codes have adopted octree partitioning to improve
the distributed aspects of binary inspiral calculations~\cite{Fernando2019,Fernando2023,Radia2022_AMR,Rashti2024_AMR,Daszuta2024_AdaptiveMeshes}.  It is natural to ask
where accuracy
improvements for waveform simulations might come from.  Two possible areas
where improvements in accuracy may be obtainable include moving to GPUs to speed up calculations and using improved, higher order accuracy algorithms~\cite{Lewis2018_GPU,Tootle2025,AthenaK2024_NR,Lele1992,Daszuta2024}.  A number of groups and codes have begun to develop for GPUs, as have we~\cite{Fernando2019}.  But in this work we will focus on the latter of these, namely higher accuracy finite
differencing schemes in the form of compact finite differences (CFDs)~\cite{Lele1992,Kim2007,Kim2010,Kim2013,KimSandberg2012,Daszuta2024,WuKim2024}.

To the best of our knowledge, the first use of CFD operators in numerical
relativity was by Daszuta~\cite{Daszuta2024}.
He developed spectrally-tuned CFD operators for the
``boundary approximation approach,'' where the CFD operators
are applied to each sub-domain of the computational
domain independently.  Derivatives at sub-domain boundaries are
computed with explicit stencils whose spectral properties match
those of the interior CFD at leading order.  In addition, he
developed an iterative boundary matching technique
to further eliminate error at sub-domain boundaries.
The operators reduced phase errors in Z4c gauge-wave tests by more
than an order of magnitude, and in a short ($\sim$2.5 orbit)
binary black hole inspiral and merger with {\sc GR-Athena++}
they reduced the error in the gravitational-wave phase by a factor of 2.
While the improvement in the black hole inspiral test was
less than anticipated, Daszuta noted that sub-domain boundary noise
was greater than expected, and the {\sc GR-Athena++} infrastructure
did not readily permit a test of the iterative boundary matching algorithm.
Nonetheless, CFDs have been used for over thirty years in the engineering
literature~\cite{Lele1992,Kim2007,WuKim2024,VisbalGaitonde2002,BradyLivescu2019} with impressive accuracy improvements
in the simulation of both linear and nonlinear systems of equations.  So one might think that use of these in numerical relativity may be one route to improved accuracy in binary simulations and the gravitational radiation they source.

Our aim in the current work is to develop high order compact finite difference schemes together with boundary closures and test them on linear and nonlinear time evolution systems in three dimensions.
Indeed, we are able to demonstrate the utility of these schemes and that, in the test cases considered here, an increase in the effective order of accuracy is possible.

The paper is structured as follows. Section~\ref{sec:background} provides background on compact finite difference schemes and discusses their advantages relative to explicit finite difference methods, together with the challenges associated with boundary closures and stability. Section~\ref{sec:constructing_CFDs} describes the construction and optimization of the first derivative operators, including the treatment of interior and boundary stencils and the resulting fourth and sixth order schemes. Section~\ref{sec:CFD_second_der} presents the corresponding construction of compact operators for second derivatives. In Sec.~\ref{sec:tests}, we test the operators on a sequence of linear and nonlinear systems, including Maxwell's equations, 
Burgers' equation, a nonlinear sigma model, and Teukolsky gravitational wave evolutions using the BSSN equations.  We conclude this section 
with a black hole puncture in spherical symmetry, where we introduce the hybrid operators and the shift-weighted dissipation. Finally, Sec.~\ref{sec:conclusion} summarizes our results and discusses future applications of compact finite differences in numerical relativity.

\section{Background}
\label{sec:background}

Finite difference (FD) schemes are widely used in numerical relativity.  This is partly due to their simplicity and relative ease of implementation. Unfortunately,
higher order FD schemes require large stencils, particularly when shifted stencils near boundaries may be required.  In a given implementation, this can lead to a large spread in memory access.  In general, this will 
complicate numerical treatments near boundaries and increase 
communication costs for ghost regions at both processor and refinement boundaries~\cite{Fernando2019,KimSandberg2012,Kim2013,Daszuta2024}. 
Moreover, at a fixed number of points per wavelength, the accuracy of explicit operators
improves only slowly with order.  Even a sixth order centered operator
resolves only a modest fraction of the wavenumbers that the grid can represent.
The resulting dispersion error accumulates as phase error over the many
wave cycles of an inspiral, which is
one reason waveform accuracy is so expensive to improve using explicit
operators~\cite{Lindblom2008AccuracyStandards,Jan2024AccuracyLimitations}.
As such, seeking higher accuracy gravitational waveforms using standard FDs would appear to incur increasing computational costs and thereby compromise those hoped for gains.

Compact finite difference (CFD) schemes, a generalization of
Pad\'e approximants, couple the derivatives at neighboring points
through a banded linear system~\cite{Lele1992}.  For a given stencil
width, they achieve higher order and, more importantly, much better
spectral resolution than explicit operators.  The modified wavenumber of
a tridiagonal or pentadiagonal scheme follows the exact wavenumber over a much wider
band~\cite{Lele1992,Kim2007,Wang2018}.  The free coefficients that
remain after the order conditions are imposed can be chosen to
optimize this spectral behavior.  CFDs have been used for more than
thirty years in computational fluid dynamics and aeroacoustics, on
curvilinear and deforming meshes and for turbulent, nonlinear
flows~\cite{Lele1992,VisbalGaitonde2002,Kim2007,BradyLivescu2019,WuKim2024}.
A common rule of thumb in that community is that 
fourth-order explicit
finite differences need about twice the resolution in each dimension to
match a compact (or pseudospectral) scheme of the same
order~\cite{WilsonDemurenCarpenter1998,Akpan_compact,SAN2012105}.  In
three dimensions this corresponds to roughly an order of magnitude
fewer grid points for the same error, and, because the time step
scales with $h$, fewer time steps as well.  These savings are reduced
somewhat in practice because a CFD's better resolution of high wavenumbers also
gives its spectrum a larger extent, which lowers the stable Courant
factor of an explicit time integrator by a modest amount.

The price to pay for this accuracy is that a CFD is implicit.  As such, each derivative
requires the solution of a banded linear system along each grid line.
Tridiagonal and pentadiagonal systems are solved
directly at a cost proportional to the number of points, but the global coupling
complicates domain decomposition, and a variety of strategies have been
developed to parallelize compact
schemes~\cite{KimSandberg2012,Kim2013,Daszuta2024}.  The octree
adaptive mesh of \dendrogr\ avoids much of this particular difficulty.  The
equations are evolved on leaf blocks of a fixed number of points,
independent of refinement level.  The compact operator on a block can
therefore be inverted once, and each derivative becomes a small, dense,
matrix-vector product that is the same on every block and maps well to
vectorized and GPU linear algebra~\cite{Fernando2019,Fernando2023,vankomenCFDframework}.

We here describe the development and evaluation of new families of CFD operators appropriate
for use within distributed numerical relativity codes using adaptive meshes.
This has required the careful consideration of two crucial issues, namely appropriate
boundary closures for these CFD operators and the question of the stability of the
operators for both linear and nonlinear systems of equations.

With regard to the issue of CFD boundary closures, it is somewhat ironic that it is exactly \dendrogr\ $\!\!$'s octree adaptive mesh that necessitates such careful consideration.  This is because every edge or face of any leaf block of the octree acts like a boundary for any CFD operators, whether it is a physical, processor or refinement boundary.  Thus it is the boundary closures for the CFDs that will largely determine their overall accuracy and stability.  Naturally, CFD stencils on the ``interior" of the mesh will take different forms than the boundary stencils.  In general, shifted (one-sided) boundary stencils will have worse spectral properties than interior schemes and those boundary closures that are accurate are often unstable~\cite{Kim2007,BradyLivescu2019}.  The common practice of using shifted FD stencils in the vicinity of any of these types of boundaries together with some form of interpolation can sometimes introduce much larger errors than those expected from uniform, centered stencils.  Such remains true for CFDs.  To address this, we follow an ingenious approach due to Wu and Kim~\cite{Kim2007,WuKim2024} who extrapolate the solution beyond the boundary with a high-order polynomial so that the stencils at and near the boundary remain centered-like.  We generalize this approach to constructing families of first and second derivative CFD operators at a given order of accuracy by leaving free parameters in both the interior and boundary stencils and fixing them via the minimization of a measure of the spectral error.   

The issue of stability is, of course, key to the applicability of CFDs in numerical relativity.  
Centered interior schemes are nondissipative, so stability depends
on the boundary closures and on the coupling to the time integrator.
Numerical relativity codes routinely add Kreiss--Oliger
dissipation~\cite{KreissOliger1973} to damp unresolved,
high-frequency modes, and we do the same here.
The stability of the families of CFD operators we derive in this work are determined
in two complementary ways.  A version of linear stability is defined with
respect to a simple advection (for first derivatives) or wave equation (for
second derivatives)
by considering the eigenvalue spectrum of the operator.
Given our definitions, the linear stability of a CFD derivative is established
if all the eigenvalues are restricted to a portion of the complex frequency
plane (left half plane for first derivatives and negative real axis for second
derivatives).
We verify
stability empirically by evolving the operators for long times in linear and
nonlinear systems, including the BSSN equations, while monitoring their errors.  Indeed, the 
tests of Sec.~\ref{sec:tests} show that, for example, the fourth order CFDs give
errors comparable to fourth order explicit operators at twice the
resolution helping confirm the stability of these operators (see Fig.~\ref{fig:maxwell_fourth_order_error}).
We leave for future work a more complete discussion of stability for the CFD operators presented here.

The equations of general relativity contain second derivatives of the metric
variables and requires us to construct CFDs appropriate for second derivatives.  In general, less work has been done on second derivatives. 
Compact operators can be constructed directly for the second
derivative~\cite{Lele1992}, with the same banded structure as first derivatives, and their
modified wavenumber can be optimized in a similar way.  We construct
such operators, with closures built on the same extrapolation in
Sec.~\ref{sec:CFD_second_der}.  Mixed derivatives are computed by applying
first derivative operators in two directions.
The operators are then further tested in the model systems already mentioned.  
Normed error quantities
are monitored and checked to ensure 
that the CFD operators do, indeed, produce stable
evolutions.

\section{Constructing CFD Operators}
\label{sec:constructing_CFDs}

\subsection{First derivative operators}
\label{sec:first_der}

We begin this section by reviewing the construction of high order, compact finite difference (CFD) schemes. 
The basic idea behind CFDs is a straightforward generalization of a standard, explicit, centered finite difference stencil, such as that for the fourth order approximation of the first derivative 
\begin{equation}
    f_i' = \frac{1}{12h} \bigl[ f_{i-2} - 8 f_{i-1} + 8 f_{i+1} - f_{i+2} \bigr] + {\cal O}(h^4),
\end{equation}
\label{explicit}
to include values of the derivative at nearby grid points.  
For example, one such generalization might be 
\begin{align}
    \alpha_2 f_{i-2}'& + \alpha_1 f_{i-1}' + f_i' + \alpha_1 f_{i+1}' + \alpha_2 f_{i+2}' \nonumber \\  
    & = \frac{1}{h} \Bigl[ a_1 ( f_{i+1} - f_{i-1} )  \nonumber \\
    & \qquad\qquad + a_2 ( f_{i+2} - f_{i-2} ) \Bigr] 
        + {\cal O}(h^{2n}) 
\label{eighth_order_cfd}
\end{align}
where the constant coefficients, $\alpha_1, \alpha_2, a_1$ and $a_2$ can be found by demanding a particular order of accuracy for the approximation ($2n$ in this example).  In this case, by matching Taylor coefficients, up to an eighth order centered scheme ($n=4$) may be defined with four linear conditions on the four coefficients.    

Similar such interior schemes are readily obtained.  Note that one need not solve for all of the coefficients.  In this case, some may be left as free parameters, thereby becoming subject to conditions other than the order of accuracy of the scheme.  

Complications with this approach potentially include the treatment of boundaries and the extension to multiple spatial dimensions.  
We will consider boundaries below.  As for considering this in higher dimensions, the extension is straightforward.  

As our intent is to approximate a first derivative, $f'(x)$, we assume a uniform grid in 1D with $N+1$ points and grid spacing, $h$.  The earlier example can now be generalized to the following matrix system:
\begin{equation}
P_{ij} f_j' = \frac{1}{h} Q_{ij} f_j,
\label{cfd_linear_system}
\end{equation}
where $f_j$ is the vector of function values, $f_j'$ the vector of derivative values, and the matrices $P_{ij}$ and $Q_{ij}$ define the nature of the coupling between neighboring derivative and function values, respectively.  Of course, for an explicit finite difference scheme $P$ would be the identity.  Anything else will constitute some form of what we will refer to as a compact finite difference scheme.  
As in the example above, the derivatives at 
interior points 
are straightforwardly obtained by matching the coefficients of a Taylor expansion of both sides in powers of the grid spacing $h$.  For the interior points, we always use centered stencils such as that in Eq.(\ref{eighth_order_cfd}).
Note that this particular example will result in the interior portions of $P$ and $Q$ both being pentadiagonal matrices. The particular forms of these matrices for other families of CFD operators are shown in Appendix (\ref{sec:appx:matrices}). As mentioned, if all four coefficients are solved for, the accuracy of the interior scheme would be eighth order.  But if we were to extend this to having septadiagonal $P$ and $Q$ matrices for the interior, we could go to twelfth order accuracy, in principle.  We will find it useful, however, to choose a lower order of accuracy, solve for a subset of the  coefficients by Taylor matching and to allow constraints other than accuracy to fix the remaining or ``free" parameter values in our CFD schemes.    

Of course, our $P$ and $Q$ matrices include boundary and near boundary rows or stencils that we must incorporate.  
Centered stencils will no longer be usable near non-periodic boundaries.  For explicit schemes, shifted stencils are often used.  Applied here and akin to our above interior example, we might have for the $i = 1$ boundary row,
\begin{align}
    \beta_{10} f_0'& + f_1' + \beta_{12} f_2' + \beta_{13} f_3' + \cdots \nonumber \\
    & = \frac{1}{h} \bigl( b_{10} f_0 + b_{11} f_1 + b_{12} f_2 + \cdots \bigr) + {\cal O}(h^n).
\end{align}
Note that a choice of an overall normalization is made with the coefficient of $f'_i$ being 1 for all values of $i$.   Were we to choose to maintain the pentadiagonality of $P$, we would have three unknown coefficients on the LHS of the equation.  For an accuracy of order $n$, we would then need $n-3$ coefficients on the right hand side. Depending on other constraints, it is unlikely that $Q$ could likewise remain a pentadiagonal matrix while also having the near boundary derivative CFD scheme retain an order of accuracy comparable to that of the interior.  In general, we will aim to have boundary schemes that have an order of accuracy similar to that of the interior while preserving the tridiagonality or pentadiagonality of $P$.  As a result, the $Q$ matrices will in general not be tri- or pentadiagonal.  This shouldn't matter too much as computationally it is $P$ that we will need to invert, and having a simple banded structure will make the calculation of $P^{-1}$ faster.  The price to pay is that the $Q$ matrix will not share as simple a structure.  

\subsection{Optimization}
\subsubsection{Interior Scheme}
\label{sec:first_der_int}

One advantage of compact finite difference schemes is that they have better spectral characteristics than standard finite differences~\cite{Lele1992,Kim2007,ZhouZhang2011}.  While not as good as spectral methods themselves, we can optimize CFDs for improved behavior at large wavenumbers.  
We will choose to sacrifice some accuracy in an attempt to improve and optimize for these sorts of properties.  To this end, we will construct the spectral or transfer function associated with the CFD scheme~\cite{Lele1992},
and optimize on an error measure built from the spectral function~\cite{Kim2007}.

\begin{figure}\centering
  \includegraphics[width=\linewidth]{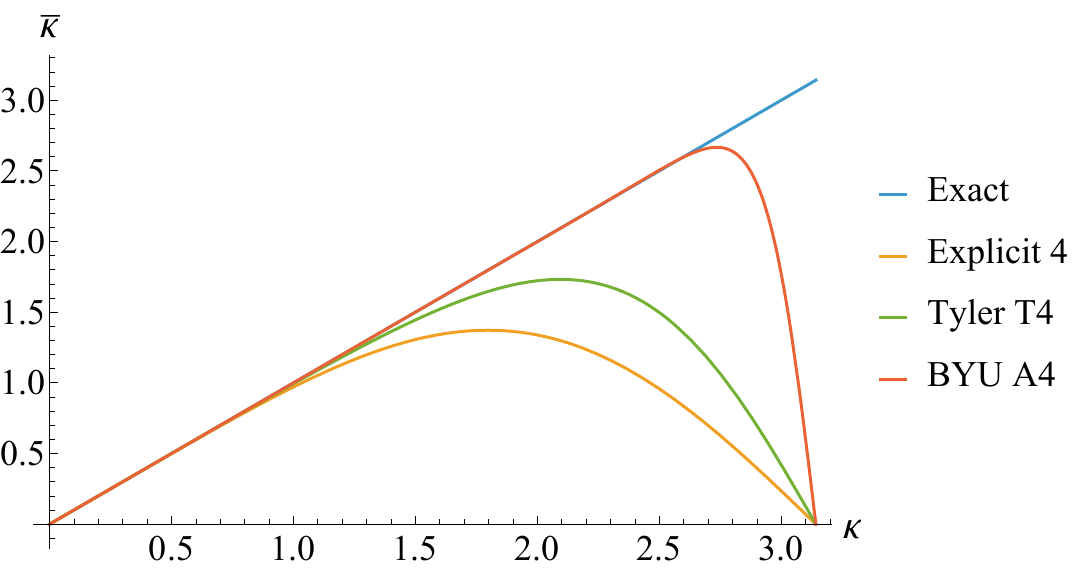}
  \vspace{-.75cm}
  \caption{
   Comparison of spectral functions $\bar{\kappa}$ as a function of $\kappa$ for several 4th order first derivative schemes: an explicit 4th order finite difference (orange), a tridiagonal 4th order compact finite difference (green)~\cite{Tyler2007}, and a spectrally-optimized pentadiagonal 4th order compact finite difference from this work (red). Deviations of the spectral function from the blue line represent deviations of the numerical solution from the exact solution for different wavenumbers, $\kappa$. The spectrally optimized scheme (red) matches the exact solution more accurately up to higher wavenumbers than the other schemes.
}
\label{fig:4th_spectral_functions}
\end{figure}

Consider a general interior (central) first derivative CFD scheme such as 
\begin{equation}
{\bar f}_i' + \sum_{j=1}^{m_L} \alpha_j ({\bar f}_{i+j}' + {\bar f}_{i-j}') = \frac{1}{h} \, \sum_{j=1}^{m_R}a_j (f_{i+j} - f_{i-j}),
\end{equation}
where $m_L$ and $m_R$ indicate the number of CFD parameters to be solved for on the left and right hand sides, or that are present in the $P$ and $Q$ matrices, respectively.  The function, ${\bar f}$, is really just a ploy to allow the use of the equality in the above equation.  The difference between it and the original $f$ is merely a remainder term of order ${\cal O}(h^{2n})$ where $2n$ is the order of accuracy of our differencing scheme.  
On Fourier transforming this, rearranging and setting $\kappa=hk$ to be the rescaled wavenumber, we get the expression
\begin{equation}
{\bar \kappa}(\kappa) \equiv \kappa \, \frac{\tilde{\bar f}(k)}{\tilde f(k)} = \frac{2 \sum_{j=1}^{m_R} a_j \sin(j\kappa)}{1 + 2 \, \sum_{j=1}^{m_L} \alpha_j \cos(j\kappa)},
\label{spectral_function}
\end{equation}
where tildes designate the Fourier transform.  This is the spectral or transfer function and measures the dispersion present in this (interior) CFD scheme.  For small $\kappa$, there is little dispersion.  As $\kappa \rightarrow \pi$, clearly ${\bar \kappa} \rightarrow 0$ indicating maximum dispersion for the highest frequency modes.  Figure ~\ref{fig:4th_spectral_functions} plots this for several possible interior schemes.

We construct the following error quantity from the spectral function~\cite{Kim2007}, 
namely 
\begin{equation}
E(\alpha_i, a_i) = \int_{0}^{r \pi}{\bigl[ \bar{\kappa} - \kappa \bigr]^2 Z^2 \, d\kappa}
\end{equation}
where $Z$ is simply the denominator in the spectral function, Eq. (\ref{spectral_function})
\begin{equation}
    Z = 1 + 2 \sum_{j=1}^{m_L}{\alpha_j \cos{(j \kappa)}}.
\end{equation}
In general, an arbitrary weighting function can be used instead of $Z^2$, but this form is chosen so that the integral can be computed analytically~\cite{ZhouZhang2011} and so that the error quantity is quadratic in its arguments. The parameter $r \in (0,1]$ in the upper bound of the integral is referred to as the ``fractional cutoff wavenumber,'' and it represents the maximum wavenumber $\kappa$ over which the spectral error is minimized. It has been suggested~\cite{Chen2023} to have a lower cutoff wavenumber around $0.5$ or $0.75$ to avoid over-optimization on higher-wavenumber modes, while others~\cite{Kim2007} have used higher cutoff wavenumbers such as $0.839$. In this work, we develop families of CFD operators for several values of the cutoff wavenumber from $0.6$ to $0.85$.

We minimize the error $E(\alpha_j, a_j)$ by substituting the solutions of the Taylor constraint equations up to a given order of accuracy for our ``fixed parameters'' and by imposing
\begin{equation}
    \frac{\partial E}{\partial c_j} = 0
\end{equation}
for each ``free parameter'' $c_j \in \{\alpha_j, a_j\}$. Since the error quantity is quadratic with respect to its arguments, it can be shown that the resulting constraint equations form a nonsingular linear system with respect to these free parameters with a unique solution minimizing $E$, yielding a spectrally-optimized CFD scheme.

\subsubsection{Boundary Scheme}
\label{sec:first_der_bd}
If we wish to maintain the banded-diagonal form of these CFD operators on the boundary, we must develop a boundary closure using shifted stencils. However, it has been argued~\cite{Kim2007} that centered stencils provide greater benefits in terms of accuracy and stability. Following the approach of Wu and Kim~\cite{WuKim2024}, we use a high-order polynomial to extrapolate our function to grid points which lie beyond the boundary of our numerical domain.

We consider the same general interior scheme as in the previous section, with $m_L$ CFD parameters on the LHS and $m_R$ parameters on the RHS. We construct an extrapolation polynomial of order $S = m_L + 3m_R + 2$,
\begin{equation}
\mathcal{P}(\hat{x}) = \sum_{s=0}^{S} p_s {\hat x}^s, 
\end{equation}
where ${\hat x} \equiv (x - x_0)/h$, and we use the information from the function and its derivatives to determine the coefficients of the polynomial
\begin{align}
    \mathcal{P}(j) &= f_j, \quad j = 0, 1, \dots, 2 m_R \nonumber \\
    \frac{d\mathcal{P}}{dx}(j) &= f'_j, \quad j = 0, 1, \dots, m_L + m_R \nonumber \\
    \frac{d^\zeta \mathcal{P}}{dx^\zeta}(\hat{y}) &= 0.
\end{align}
The parameter $\hat{y}$ is a free parameter which will be used in the following for optimizing the spectral behavior at and near the boundary. The integer $\zeta$ is an arbitrary parameter which should be greater than or equal to the order of accuracy of the scheme and less than the order of the extrapolation polynomial. We have found that a smaller value of $\zeta$ tends to lead to a larger family of minima in our boundary error quantity and therefore a larger family of error-optimized boundary closures.

Once we have solved this system to find the coefficients of the extrapolation polynomial, we construct a centered stencil for each of the boundary nodes, substituting in the extrapolation polynomial at each of the grid points which lie beyond the domain. Additional information about the couplings comes from each of the boundary rows when substituted back into the linear system.  
Finally, we rearrange the resulting equations into the shifted stencils for each boundary row such that the shifted stencil boundary coefficients can be read off in terms of the free parameter, $\hat{y}$.

As with the approach to optimizing the interior scheme, we Fourier transform the shifted boundary stencils to define a spectral transfer function. For the $\ell^{\rm th}$ boundary node, we find
\begin{equation}
\bar{\kappa}_\ell(\kappa) = \frac{1}{A_\ell^2 + B_\ell^2} \bigl[ A_\ell D_\ell - B_\ell C_\ell - i \bigl( A_\ell C_\ell + B_\ell D_\ell \bigr) \bigr],
\end{equation}
where we have defined the following functions of $\kappa$,
\begin{align}
    A_\ell &= \sum_{j=0}^{n_L}{\beta_{\ell j} \cos{(j \kappa)}}, \quad B_\ell = \sum_{j=0}^{n_L}{\beta_{\ell j} \sin{(j \kappa)}}, \nonumber \\
    C_\ell &= \sum_{j=0}^{n_R}{b_{\ell j} \cos{(j \kappa)}}, \quad D_\ell = \sum_{j=0}^{n_R}{b_{\ell j} \sin{(j \kappa)}}.
\label{bd_spectral_function_num}
\end{align}
The coefficients $\beta_{\ell j}$ and $b_{\ell j}$ are simply the coefficients of the shifted boundary stencil on the LHS and RHS, respectively. The parameters $n_L$ and $n_R$ represent the number of boundary coefficients on the respective left and right hand sides of any given boundary row. The parameter $n_L$ is typically chosen so that the $P$ matrix remains tridiagonal or pentadiagonal, and $n_R$ sets the width of the boundary stencil. Since the extrapolation polynomial does not impose Taylor constraints on the boundary rows directly, the formal order of accuracy for the boundary closure depends on the construction of the polynomial. For the A family first derivative schemes, this matches the interior order, while for the sixth order C family first derivative schemes, the boundary closures may be one order lower than the interior scheme. However, a boundary closure one order below the interior scheme does not reduce the global convergence rate of a stable scheme for first-order hyperbolic problems~\cite{Gustafsson1981}. For example, the A families of schemes in Appendix (\ref{sec:appx:matrices}) have $n_L = \ell + 2$ (to maintain pentadiagonality) and $n_R = 6$, while the C families of schemes have $n_L = \ell + 2$ and $n_R = 4$. Similar to the interior stencil, our boundary schemes are normalized so that $\beta_{\ell\ell} = 1$.

Note that because the boundary stencils are shifted, their spectral functions have real and imaginary components, corresponding to both dispersive and dissipative behavior in the numerical scheme.

At this point, many different error quantities could be constructed in order to optimize specific spectral features of the boundary closure. For example, an error quantity could be chosen to optimize only on the imaginary part of the spectral function in order to minimize unwanted dissipative modes. In the present work, we use the error quantity
\begin{equation}
E_\ell = \int_{0}^{r \pi}{\Big( \big| \bar{\kappa}_\ell \big| - \kappa \Big)^2 \ d\kappa},
\end{equation}
where we choose the same fractional cutoff wavenumber $r$ as the interior scheme. This error quantity measures deviations in the magnitude of the modified wavenumber, and dissipative errors enter only through their effect on $|\bar{\kappa}_\ell|$.

Note that each boundary node has a spectral function and thus error quantity which is independent from the other boundary error functions. As each of the boundary coefficients $\beta_{\ell j}$ and $b_{\ell j}$ only depend on the free parameter $\hat{y}$, then each error quantity also only depends on $\hat{y}$. Since the error functions are decoupled, we opt to use a separate free parameter $\hat{y}_\ell$ for each boundary node. Clearly, even with a similar weighting function to the interior scheme, this error integral is not analytically integrable, so we must numerically integrate the error quantity over a grid of possible values for $\hat{y}_\ell$. Wu and Kim~\cite{WuKim2024} suggest testing $\hat{y}_\ell \in (-6,6)$, but we have found that the minima in the error for the schemes we considered are typically found for $\hat{y}_\ell \in (-1,5)$.

Since each boundary error function $E_\ell(\hat{y}_\ell)$ has several minima, we obtain an initial family of spectrally-optimized boundary closures by taking all possible combinations with optimal $\hat{y}_\ell$ values. 
We further restrict the possible members of each family via experimental verification of the stability of the schemes.  In practice, we test every possible resulting operator in the Maxwell equations and keep only those operators whose error remains bounded after some time.

\label{sec:firstderivs}

\section{Second derivative operators}
\label{sec:CFD_second_der}

In this section, we mirror the construction of CFD operators from Section \ref{sec:constructing_CFDs} for second derivative approximations. Consider the fourth order approximation of the second derivative,
\begin{equation}
    f''_i = \frac{1}{12 h^2} \bigl[ -f_{i-2} + 16 f_{i-1} - 30 f_i + 16 f_{i+1} - f_{i+2} \bigr] + \mathcal{O}(h^4).
\end{equation}
Note that while first derivative stencils are antisymmetric on the RHS, the second derivative stencils are symmetric on the RHS. One example of a generalization of this explicit second derivative scheme to a compact scheme is
\begin{align}
    \alpha_2 f''_{i-2}& + \alpha_1 f''_{i-1} + f''_i + \alpha_1 f''_{i+1} + \alpha_2 f''_{i+2} \nonumber \\
    & = \frac{1}{h^2} \Bigl[ -2 (a_1 + a_2) f_i + a_1 (f_{i-1} + f_{i+1}) \nonumber \\
    & \qquad + a_2 (f_{i-2} + f_{i+2}) \Bigr] + \mathcal{O}(h^{2n}).
\end{align}
The coefficients $\alpha_1$, $\alpha_2$, $a_1$, and $a_2$ are found by imposing a certain order of accuracy ($2n$ here) and matching Taylor coefficients. In this particular scheme, imposing conditions on all four coefficients would yield an eighth order scheme. However, it is often convenient to leave some parameters free to be set by other conditions, such as for spectral optimization. We can generalize the example CFD scheme to a matrix system similar to Eq. (\ref{cfd_linear_system}),
\begin{equation}
    P_{ij} f''_j = \frac{1}{h^2} Q_{ij} f_j.
\end{equation}
In an effort to maintain the banded-diagonal structure of these matrices, centered stencils are used at all interior points on the grid, while boundary and near-boundary points use shifted stencils. As an example, the boundary stencil for $i = 1$ can be written as
\begin{align}
    \beta_{10} f_0''& + f_1'' + \beta_{12} f_2'' + \beta_{13} f_3'' + \cdots \nonumber \\
    & = \frac{1}{h^2} \bigl( b_{10} f_0 + b_{11} f_1 + b_{12} f_2 + \cdots \bigr) + {\cal O}(h^n).
\end{align}
We make a normalization choice with the coefficient of $f''_i$ being 1 for all rows. Maintaining the banded-diagonal structure of the LHS matrix $P$ ensures that it is faster to invert in solving the linear system, though the boundary closures of the RHS matrix $Q$ contaminate its banded-diagonal structure, as seen in Appendix (\ref{sec:appx:matrices}).

\subsection{Optimization}
\label{sec:second_der_optimization}

\subsubsection{Interior Scheme}
\label{sec:second_der_int}

As with the first derivative CFD schemes, our goal in optimizing the second derivative schemes is to sacrifice some of the accuracy from Taylor consistency in order to improve the spectral behavior at high wavenumbers. We do this by constructing a spectral transfer function associated with the scheme, deriving an error quantity which measures how much the scheme's spectral function differs from that of an exact solution, and minimizing the error to constrain the scheme coefficients.

\begin{figure}\centering
  \includegraphics[width=\linewidth]{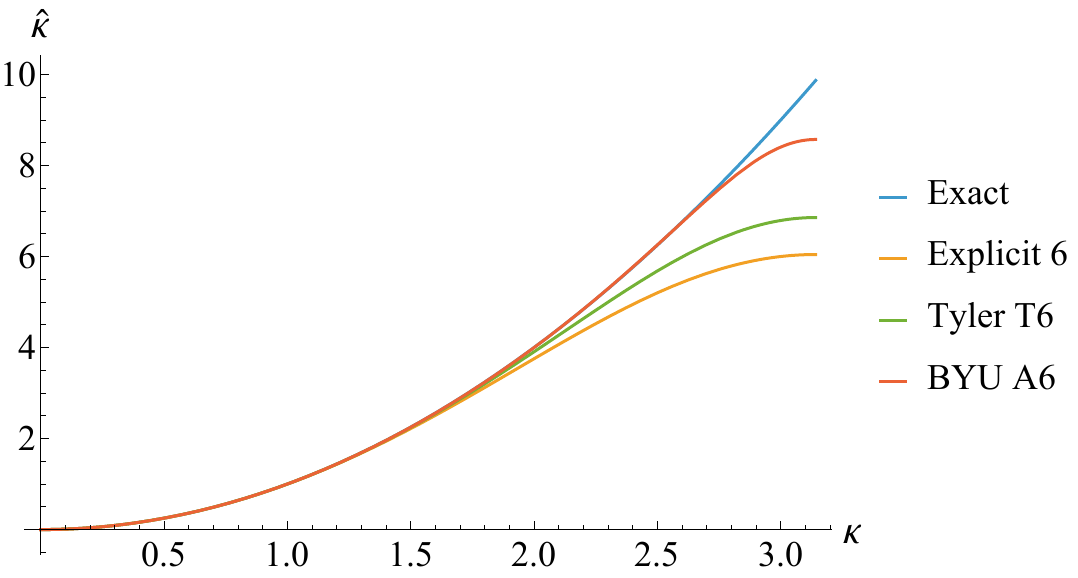}
  \vspace{-.75cm}
  \caption{
   Comparison of spectral functions $\hat{\kappa}$ as a function of $\kappa$ for several 6th order second derivative schemes: an explicit 6th order finite difference (orange), a tridiagonal 6th order compact finite difference (green)~\cite{Tyler2007}, and a spectrally-optimized pentadiagonal 6th order compact finite difference from this work (red). Deviations of the spectral function from the blue line represent deviations of the numerical solution from the exact solution for different wavenumbers, $\kappa$. The spectrally optimized scheme (red) matches the exact solution more accurately up to higher wavenumbers than the other schemes.
}
\label{fig:6th_spectral_functions}
\end{figure}

We can write a general interior second derivative CFD scheme as
\begin{equation}
    \bar{f}''_i + \sum_{j=1}^{m_L}{\alpha_j (\bar{f}''_{i+j} + \bar{f}''_{i-j})} = \frac{1}{h^2} \sum_{j=1}^{m_R}{a_j (f_{i-j} - 2 f_i + f_{i+j})},
\end{equation}
with $m_L$ and $m_R$ indicating the number of CFD scheme coefficients to be solved for on the left and right sides of the stencil. The function $\bar{f}$ is used so that the equality above holds without a term for the truncation error. Upon Fourier transforming this equation and setting $\kappa = kh$, we define the spectral transfer function for the scheme to be
\begin{equation}
    \hat{\kappa}(\kappa) \equiv \kappa^2 \frac{\tilde{\bar{f}}(k)}{\tilde{f}(k)} = \frac{4 \sum_{j=1}^{m_R}{a_j \sin^2{(\tfrac{j \kappa}{2})}}}{1 + 2 \sum_{j=1}^{m_L}{\alpha_j \cos{(j \kappa)}}}.
    \label{second_der_spectral_function}
\end{equation}
Figure \ref{fig:6th_spectral_functions} shows the spectral transfer function for several second derivative interior schemes. Unlike first derivatives, this spectral transfer function does not have maximum dispersion at the highest frequency modes since $\hat{\kappa} \not\to 0$ as $\kappa \to \pi$, although $\hat{\kappa}(\pi)$ sits below $\pi^2$ for all the schemes shown in Figure \ref{fig:6th_spectral_functions}.

We construct the error quantity
\begin{equation}
    E(\alpha_i,a_i) = \int_{0}^{r \pi}{\bigl[ \hat{\kappa} - \kappa^2 \bigr]^2 Z^2 \, d\kappa},
\end{equation}
with $Z$ being the denominator in the spectral transfer function, which is identical to the denominator for first derivatives in Eq. (\ref{spectral_function}). The fractional cutoff wavenumber $r$ is chosen to range from $0.6$ to $0.85$ for several different families of CFD schemes.

To minimize the error quantity $E(\alpha_i,a_i)$, we substitute the solutions to the Taylor constraint equations up to a given order of accuracy determined by the scheme coefficients chosen to be fixed in the optimization process. For each remaining free coefficient $c_j \in \{\alpha_j,a_j\}$, we impose a condition of the form
\begin{equation}
    \frac{\partial E}{\partial c_j} = 0.
\end{equation}
Since $E(\alpha_i,a_i)$ is quadratic with respect to the free coefficients, the system of equations resulting from these constraints can be shown to form a nonsingular linear system. This system can be solved uniquely for the free coefficients, and the solution minimizes the spectral error quantity. The resulting solution is taken to be a spectrally-optimized CFD scheme for approximating a second derivative, appropriate for all interior grid points.

\subsubsection{Boundary Scheme}
\label{sec:second_der_bd}

Although the boundary closures for our CFD scheme require the use of shifted stencils, we would like the boundaries to include the same accuracy and stability benefits that centered stencils achieve. To construct ``centered-like'' boundary schemes, we extrapolate to grid points beyond the boundary of our grid using a polynomial of order $S = m_L + 3 m_R + 2$,
\begin{equation}
    \mathcal{P}(\hat{x}) = \sum_{s=0}^{S}{p_s \hat{x}^s},
\end{equation}
with $\hat{x} \equiv (x - x_0)/h$. The coefficients of the polynomial are determined by
\begin{align}
    \mathcal{P}(j) &= f_j, \quad j = 0, 1, ..., 2 m_R \nonumber \\
    \frac{d^2 \mathcal{P}}{dx^2}(j) &= f''_j, \quad j = 0, 1, ..., m_L + m_R \nonumber \\
    \frac{d^\zeta \mathcal{P}}{dx^\zeta}(\hat{y}) &= 0.
\end{align}
The free parameter $\hat{y}$ is used for optimizing the spectral behavior for boundary rows, and $\zeta$ is an arbitrary integer greater than or equal to the order of accuracy of the scheme and less than the order of the extrapolation polynomial.

Upon solving the system and constructing the polynomial $\mathcal{P}$, we use it to construct a centered stencil for the boundary rows. The resulting stencil is matched to a shifted stencil, and the boundary coefficients are determined as functions of $\hat{y}$.

To optimize the spectral properties of the boundary rows, we perform a Fourier transform and define a spectral transfer function analogous to Eq. (\ref{second_der_spectral_function}). For the $\ell^{\mathrm{th}}$ boundary node, we have
\begin{equation}
    \hat{\kappa}_\ell(\kappa) = \frac{1}{A_\ell^2 + B_\ell^2} \bigl[ -A_\ell C_\ell - B_\ell D_\ell + i \bigl( B_\ell C_\ell - A_\ell D_\ell \bigr) \bigr],
\end{equation}
with the same definitions as in Eq. (\ref{bd_spectral_function_num}). The order of accuracy for the boundary closure is determined by the construction of the extrapolation polynomial rather than imposing Taylor constraints directly. For the A family second derivative schemes, the order of the boundary closure matches that of the interior scheme. For the C family second derivative schemes, the boundary closure may be two orders lower without reducing the global convergence rate~\cite{SvardNordstrom2006}. The boundary coefficients $\beta_{\ell j}$ and $b_{\ell j}$ are the coefficients of the left and right sides of the shifted boundary stencil for the $\ell^{\mathrm{th}}$ row, and normalization is chosen such that $\beta_{\ell \ell} = 1$.

We construct an error quantity for the boundary nodes which quantifies how much the numerical approximation differs from an exact solution in wavenumber space, given by
\begin{equation}
    E_\ell = \int_{0}^{r \pi}{\Big( \big| \hat{\kappa}_\ell \big| - \kappa^2 \Big)^2 \ d\kappa},
\end{equation}
with the fractional cutoff wavenumber $r$ chosen the same as the interior scheme. Each boundary node has its own error quantity in terms of the free parameter $\hat{y}$. We choose to optimize each boundary's error quantity separately with a different parameter $\hat{y}_\ell$ for each row. We identify minima in the error for values of $\hat{y}_\ell \in (-1,5)$, and taking all possible combinations of such $\hat{y}_\ell$ values gives a family of spectrally-optimized boundary closures associated with each optimized interior second derivative scheme.
\label{sec:cfds_2}







\section{Test cases}
\label{sec:tests}

Having sketched the process of computing boundary-closed CFD operators for a given order of accuracy, we here present several tests of these operators as applied in specific systems of PDEs.  

We begin by considering Maxwell's equations in full 3D, together with hyperbolic divergence cleaning.  We also consider a 1D nonlinear system, namely Burgers' equation.  We retain nonlinearity and return to 3D problems with a nonlinear sigma model, and we conclude with two examples using the Einstein equations. The first is a test in three dimensions 
with linearized Teukolsky waves, and the second is a nonlinear black hole evolution in one dimension with the
spherically reduced BSSN equations.

In each case, the basic results are similar.  Namely, the use of CFDs at a given order of accuracy perform better than a comparable explicit FD scheme, sometimes by more than an order of magnitude.
Effectively, the CFDs provide comparable error profiles at up to half the resolution of the FDs.

\subsection{Maxwell equations in 3D}
\label{sec:maxwell_equations}

The first system that we will consider is that of the Maxwell equations in full 3D.  These provide a useful physical system for testing and
comparing different numerical methods. They form a linear system with
known solutions while retaining sufficient structure to make the numerical
tests nontrivial. The sourced Maxwell equations contain hyperbolic
evolution equations for the electric and magnetic fields, $E_i(t,x^j)$ 
and $B_i(t,x^j)$,
respectively,
\begin{equation}
    \label{eq:maxwell_evolution}
    \partial_t E_i = \epsilon_{ijk} \nabla^j B^k - 4\pi J_i , \quad \partial_t B_i = - \epsilon_{ijk} \nabla^j E^k 
\end{equation}
together with constraint equations that must hold at the initial time and all subsequent times 
\begin{equation}
    \label{eq:maxwell_constraints}
    \nabla_i E^i = 4\pi \rho_e, \quad \nabla_i B^i = 0 .
\end{equation}
given sources in the form of the current, $J_i(t,x^j)$, and the charge density, $\rho_e(t,x^j)$.  While the above are familiar, these equations can be written in a variety of different formulations. 

As a testbed for incorporating involving CFDs, we consider the source free version of the above Maxwell system but with additional
constraint damping fields, $\Psi$ and $\Phi$, which are used to damp
violations of the electric and magnetic constraints, respectively.  This turns the usual elliptic constraints into hyperbolic equations.  In this form, the evolved equations are
\begin{align}
\partial_t E_i
    &= \epsilon_{ijk}\nabla^j B^k - \partial_i \Psi, \nonumber
\\
\partial_t B_i
    &= -\epsilon_{ijk}\nabla^j E^k + \partial_i \Phi, \nonumber
\\
\partial_t \Psi
    &= - \partial_i E^i - \kappa_1 \Psi, \nonumber
\\
\partial_t \Phi
    &= \partial_i B^i - \kappa_2 \Phi.
\label{eq:maxwell_evolution_eqs}
\end{align}

For the current test, we use an exact solution of Maxwell's equations, namely a propagating dipole wave. In
particular, we choose the exact solution given by Knapp et al.~\cite{Knapp:2002fm}.  For the dipole, we take the toroidal component of the gauge field for all time to be
\begin{equation}
\label{eq:maxwell_dipole_potential}
A^{\hat{\phi}}
=
\mathcal{A}\sin\theta
\left[
\frac{e^{-\lambda u^2}-e^{-\lambda v^2}}{r^2}
-
2\lambda
\frac{u e^{-\lambda u^2}+ v e^{-\lambda v^2}}{r}
\right].
\end{equation}
where we define  
\begin{equation}
u = t-r
\quad {\rm and} \quad 
v = t+r
\end{equation}
to be the retarded and advanced time coordinates, respectively.
The corresponding electric and magnetic field components are given by 
\begin{equation}
\label{eq:maxwell_dipole_electric_field}
\begin{aligned}
E^{\hat{\phi}}
&=
2\lambda\mathcal{A}\sin\theta
\Bigl[
\frac{
    u e^{-\lambda u^2}
    -
    v e^{-\lambda v^2}
}{r^2}
\\
&\qquad\quad
+
\frac{1}{r}
\bigl[
    (1-2\lambda u^2)e^{-\lambda u^2}
    +
    (1-2\lambda v^2)e^{-\lambda v^2}
\bigr]
\Bigr], \\
B^{\hat r} & = {2{\cal A} \cos\theta} \Bigl[ \frac{1}{r^3} \bigl( e^{-\lambda u^2} - e^{-\lambda v^2} \bigr) 
\\
& \qquad\qquad\qquad 
  - \frac{2 \lambda}{r^2} \bigl( u e^{-\lambda u^2} + v e^{-\lambda v^2} \bigr) \Bigr] , \\
B^{\hat \theta} & = {\cal A} \sin\theta \Bigl[ \frac{1}{r^3} \bigl( e^{-\lambda u^2} - e^{-\lambda v^2} \bigr) 
\\
  & \qquad\qquad\qquad 
  - \frac{2\lambda}{r^2} \bigl( u e^{-\lambda u^2} + v e^{-\lambda v^2} \bigr) 
\\
  & \quad
  + \frac{2\lambda}{r} \Bigl( \bigl( 1 - 2\lambda u^2 \bigr) e^{-\lambda u^2} - \bigl( 1 - 2\lambda v^2\bigr) e^{-\lambda v^2} \Bigr) \Bigr] . \\
\end{aligned}
\end{equation}
The initial data follows from these exact expressions.  The only nontrivial component initially is the electric field, namely 
\begin{equation}
\begin{aligned}
    E^{\hat\phi} \big\vert_{t=0} & = - 8\lambda^2 {\cal A} \, r \sin\theta \, e^{-\lambda r^2} \\
\end{aligned}
\end{equation}
Note that the parameter $\mathcal{A}$ sets the initial amplitude, while $\lambda$
controls the width of the pulse. The corresponding Cartesian components are
obtained using the standard coordinate transformation from spherical to
Cartesian coordinates.

\begin{figure}[t]
    \centering
    \includegraphics[width=\linewidth]{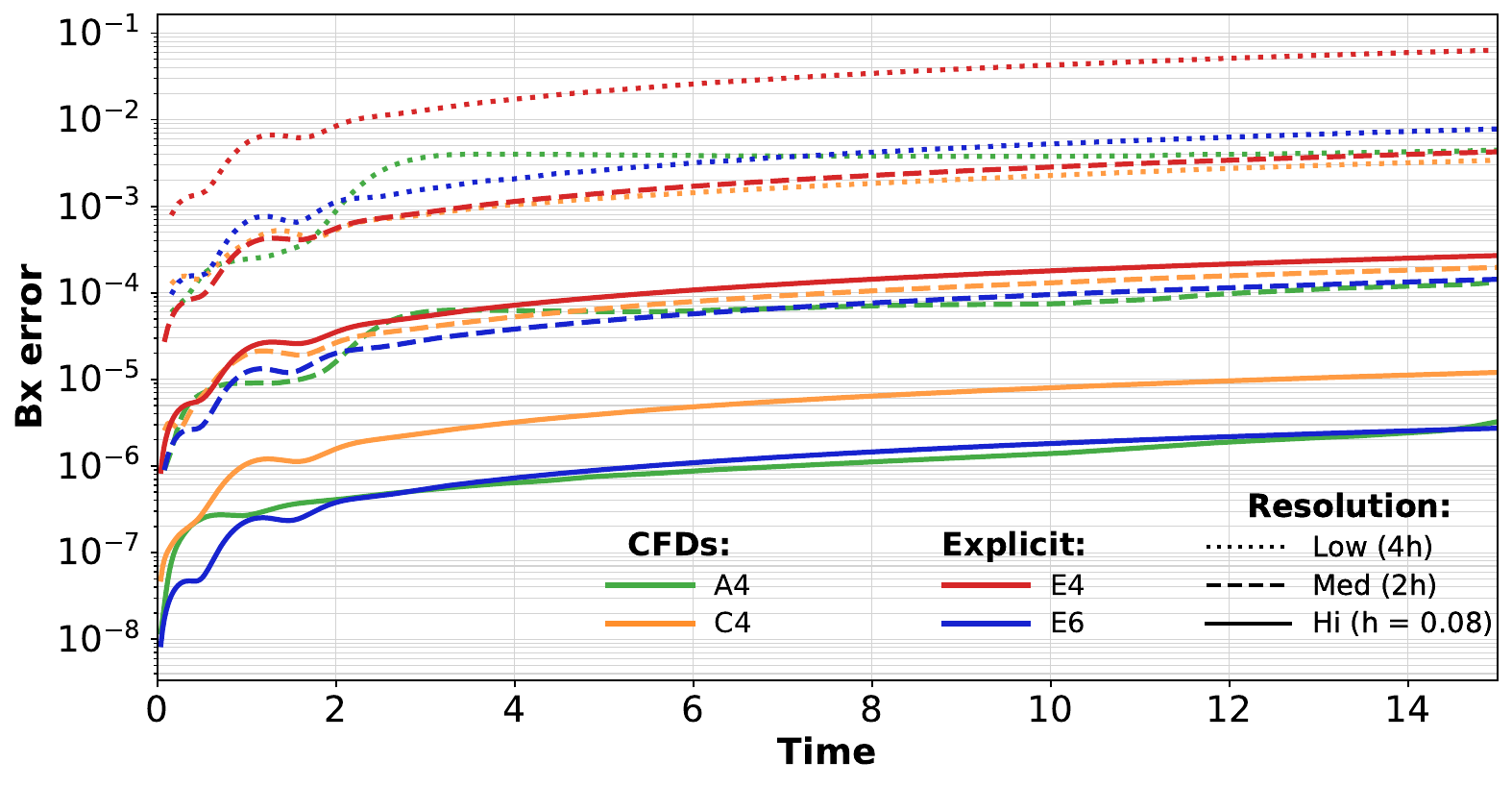}
    \includegraphics[width=\linewidth]{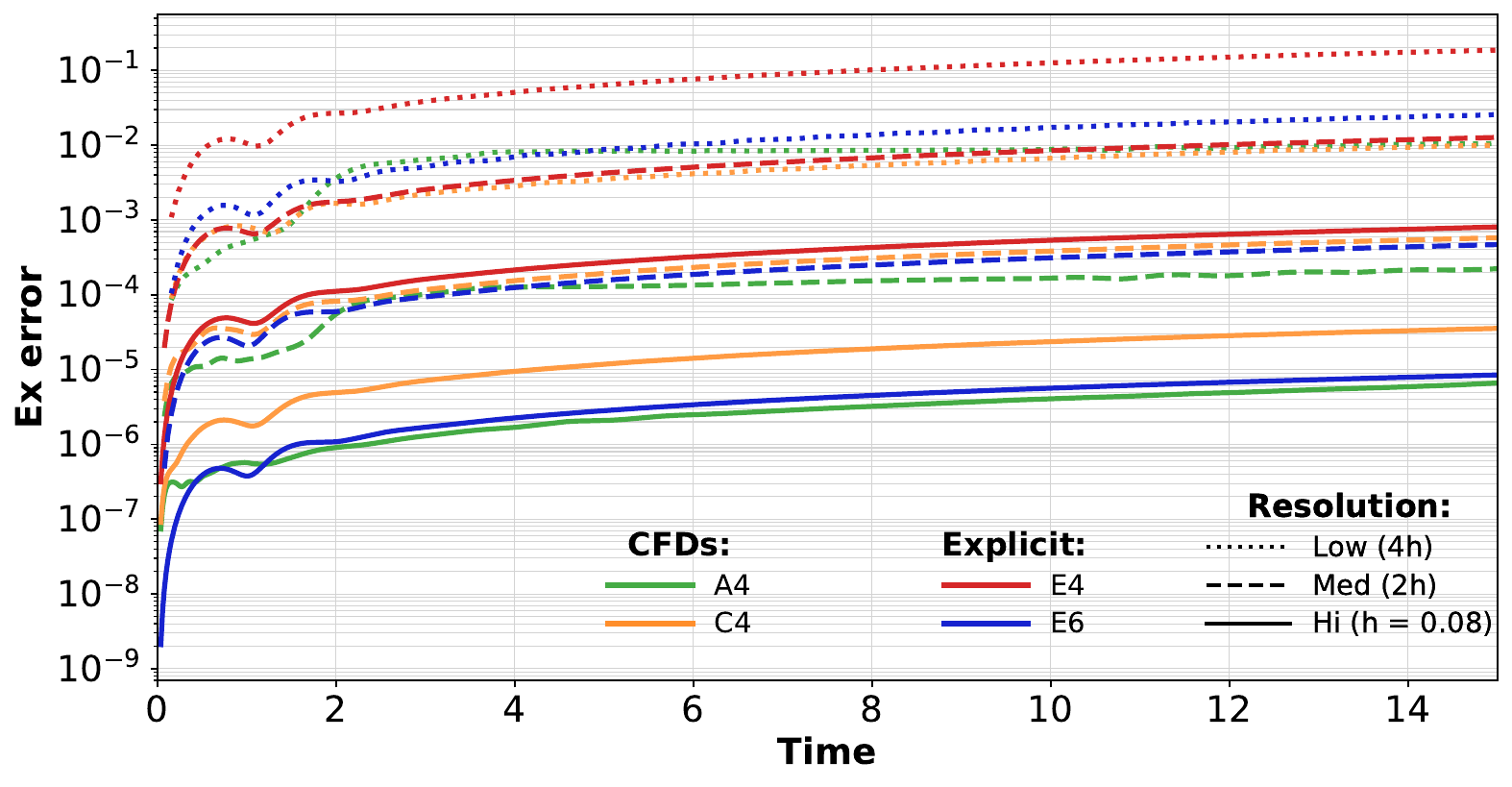}
    \vspace{-.75cm}
    \caption{
    Comparison of the errors in the magnetic and electric field components,
    $B_x$ and $E_x$, for different fourth order compact and explicit finite
    difference schemes. We plot the $L_2$ error of the numerical solution 
    across the grid relative to the analytic solution. Dotted lines denote
    the low resolution runs, dashed lines denote the medium resolution runs,
    and solid lines denote the high resolution runs. The grid spacing is
    halved between each successive resolution. The fourth order compact
    operators perform comparably to their explicit counterparts at half the
    resolution and achieve error levels comparable to those of the sixth
    order explicit operators. This behavior is observed for both the A4 and
    C4 families of operators tested here.
    }
    \label{fig:maxwell_fourth_order_error}
\end{figure}

\begin{figure}[t]
    \centering
    \includegraphics[width=\linewidth]{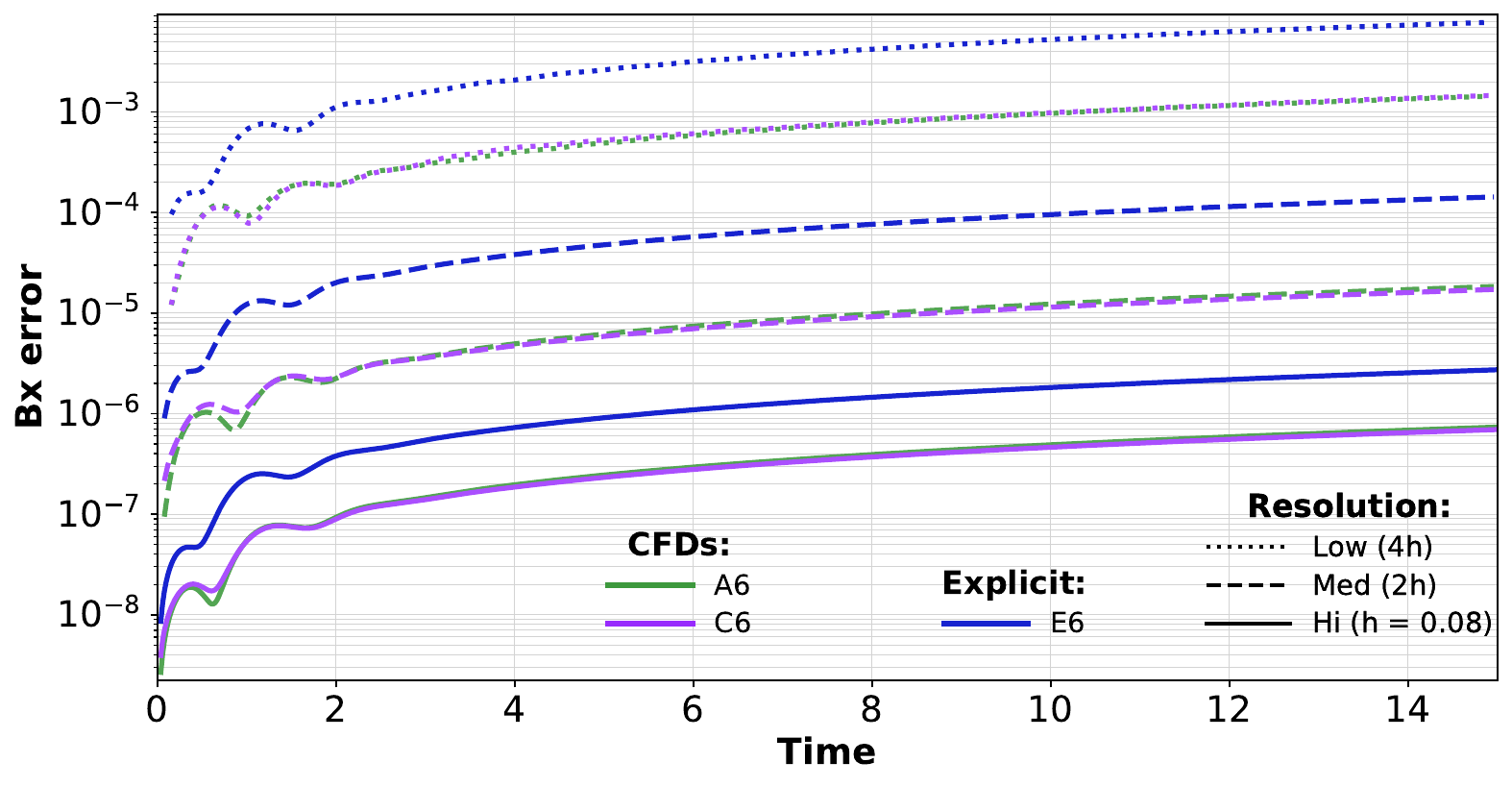}
    \includegraphics[width=\linewidth]{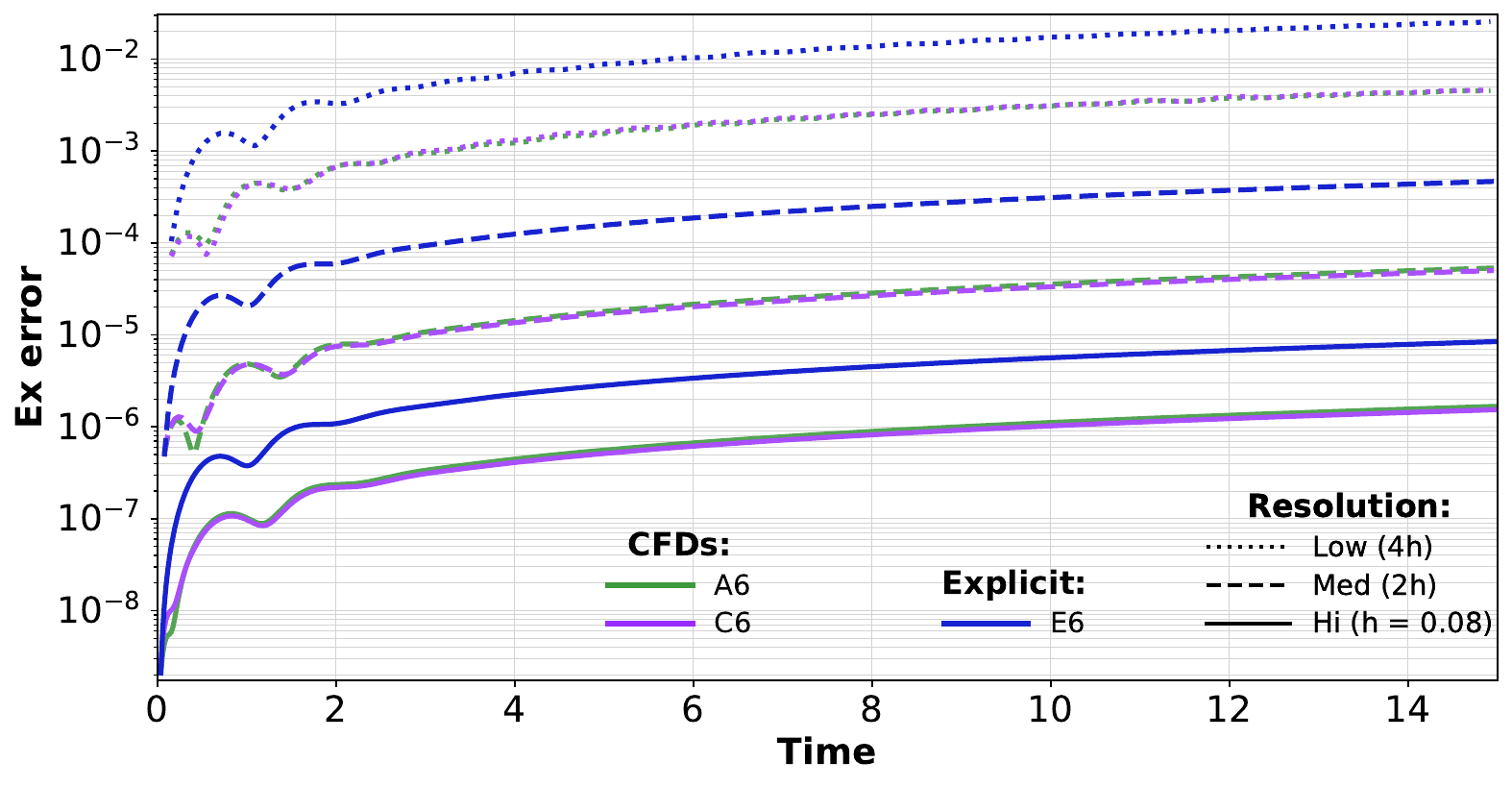}
    \vspace{-.75cm}
    \caption{
    Comparison of the errors in the magnetic and electric field components,
    $B_x$ and $E_x$, for different sixth order compact and explicit finite
    difference schemes. We plot the $L_2$ error of the numerical solution
    across the grid relative to the analytic solution. Dotted lines denote
    the low resolution runs, dashed lines denote the medium resolution runs,
    and solid lines denote the high resolution runs. The grid spacing is
    halved between each successive resolution. Although the sixth order
    compact operators do not provide a full factor of two improvement in
    resolution over their explicit counterparts of the same order, they
    still produce more than an order of magnitude improvement in accuracy.
    This behavior is observed for both the A6 and C6 families of operators
    tested here.
    }
    \label{fig:maxwell_sixth_order_error}
\end{figure}

Time integration is done using a fourth order Runge-Kutta scheme as will be true for all subsequent tests as well.  
We use discretized versions of the first derivative operators that are either explicit FDs or CFDs arising from the same family.  For these evolutions, there is no mixing of operators. More particularly, in Figure~\ref{fig:maxwell_fourth_order_error}, ``E4" stands for an explicit fourth order operator.  The ``A4" and ``C4" designations are members of two families of fourth order compact operators that were derived using the methods described in previous sections. Likewise, the ``A6" and ``C6" operators in Figure~\ref{fig:maxwell_sixth_order_error} are members of two families of sixth order CFDs.  Specific forms for these are given in Appendix~\ref{sec:appx:matrices}.  

\begin{figure}[t]
    \centering
    \includegraphics[width=\columnwidth]{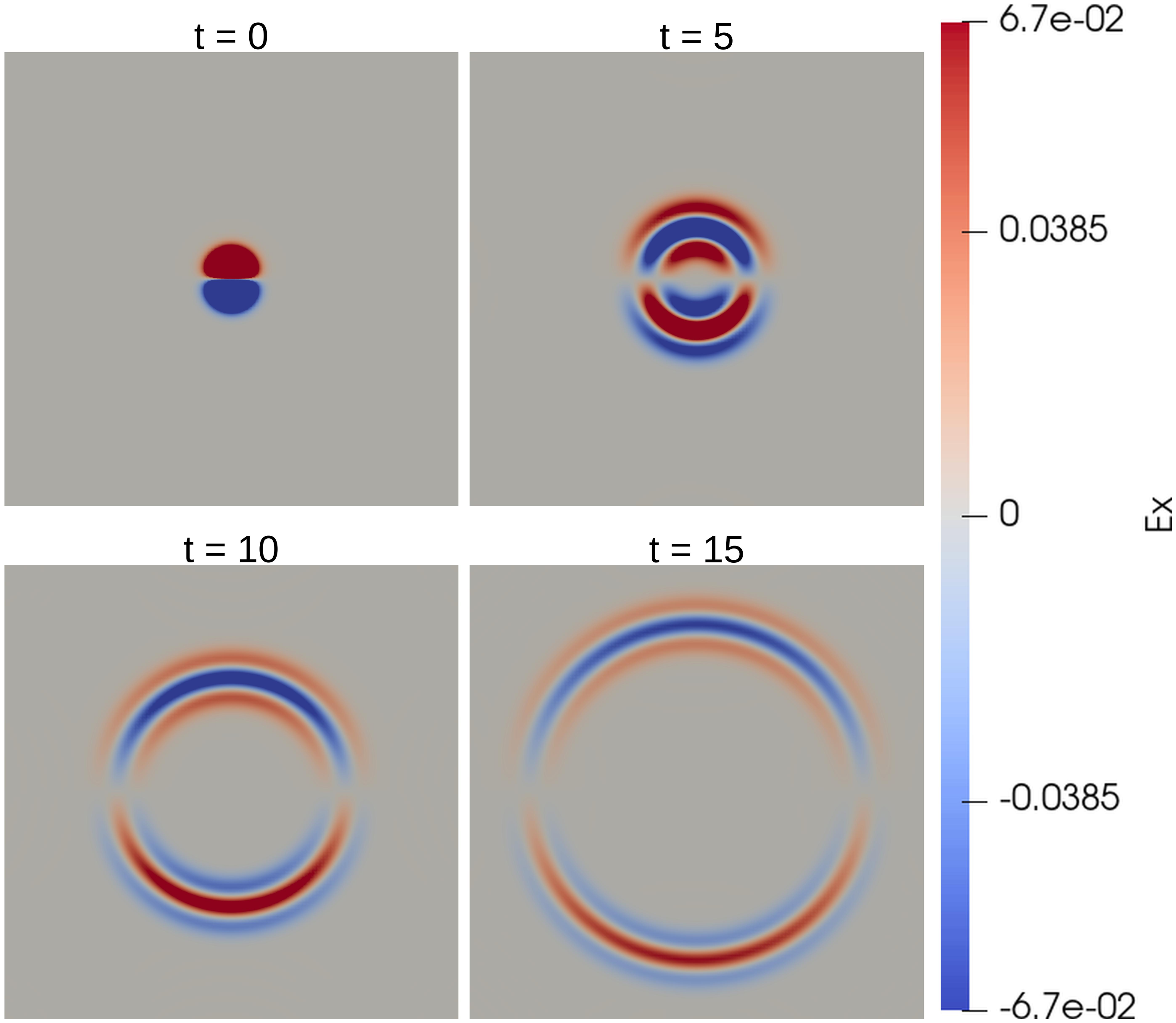}
    \caption{
    Evolution of the electric field component $E_x$ for the dipolar Maxwell
    test problem. The panels show representative snapshots during the
    evolution, with a shared color scale shown on the right. The initial
    dipolar pulse gradually propagates outward.
    }
    \label{fig:em4_e0_panel}
\end{figure}

In our experiments, we work on a domain $-20 \le x,y,z \le 20$ with a uniform grid spacing of $h=0.08$ for the highest resolution.  We set $\mathcal{A}=1.0$ and $\lambda=0.5$.
Snapshots in time for a representative evolution are shown in Fig.~\ref{fig:em4_e0_panel}.  
We calculate the normed difference of the analytic and numerical solutions at three resolutions.  
Fig.~\ref{fig:maxwell_fourth_order_error} shows these for fourth order CFDs compared against both fourth and sixth order explicit first derivative FD operators.  
While we show the absolute errors associated with the $x$ component of the electric and magnetic fields, each of the remaining Maxwell fields exhibit similar behavior.  
It is clear that 
the CFDs have an improved error profile in comparison to the standard explicit FD schemes.  
They all demonstrate the expected convergence but, in addition, the medium resolution CFDs perform as well or better than the high resolution explicit FDs of the same nominal order of accuracy.
Further, when compared with the explicit operators of higher accuracy (sixth order, in this case), the nominally fourth order CFDs perform almost or as well.  
Note, too, that the medium (low) resolution fourth order CFDs are comparable to the high (medium) resolution explicit fourth order operator.  This can be interpreted as saying that the CFDs approximately achieve an extra level of resolution at the same order of accuracy as the explicit FD.

On considering Fig.~\ref{fig:maxwell_sixth_order_error} for sixth order first derivative CFDs, we see an analogous improvement for sixth order first derivative CFDs.  Again, both the CFDs and explicit operators show the expected convergence and the CFDs have an error profile as much as an order of magnitude improved over the explicit versions.  Note, however that in the sixth order case, the improvement is not as large as for the fourth order CFDs.  We find that the boundary closures of our CFDs, when applied to the faces of our integration blocks, are not as accurate as the interior CFDs~\cite{vankomenCFDframework}.

\subsection{One-dimensional nonlinear Burgers' equation}

For our next test we evolve the nonlinear viscous Burgers' equation in one spatial dimension.  In particular, we consider 
\begin{equation}
    \frac{\partial f}{\partial t} = -f\frac{\partial f}{\partial x} + \frac{\partial^2 f}{\partial x^2}, \quad -\infty < x < \infty, \quad t \ge 0, \label{eq:BurgersEq}
\end{equation}
where the solution $f(t,x)$ depends only on $x$ and $t$, and the viscosity coefficient is set to be $1$ for simplicity.  With this problem, we introduce a second derivative term as well as a nonlinearity with which to test our CFD operators.  

The system admits a closed form solution against which we will compare the numerical solution.  This solution is 
\begin{equation}
    f(t,x) = \frac{2}{1+e^{x-t}}.
\end{equation}
The initial condition, of course, is thus 
\begin{equation}
    f(t=0,x) = \frac{2}{1+e^x}.
\end{equation}

In solving this problem numerically, we approximate both first and second spatial derivatives using CFDs and explicit FDs separately.  

To focus in this test problem on the interior parts of the CFDs, we take a domain of $-100 \le x \le 100$ and limit the simulation time to $0 \le t < 50$. Because the solution approaches constant states far from the transition region near $x=t$, fixed Dirichlet boundary conditions provide a sufficiently accurate approximation on the truncated domain.  Appropriate boundary-closed operators continue to be used, but because we are limiting interactions with the boundaries, the results are more reflective of the behavior of the interior CFDs.  

\begin{figure}
    \centering
    \includegraphics[width=\linewidth]{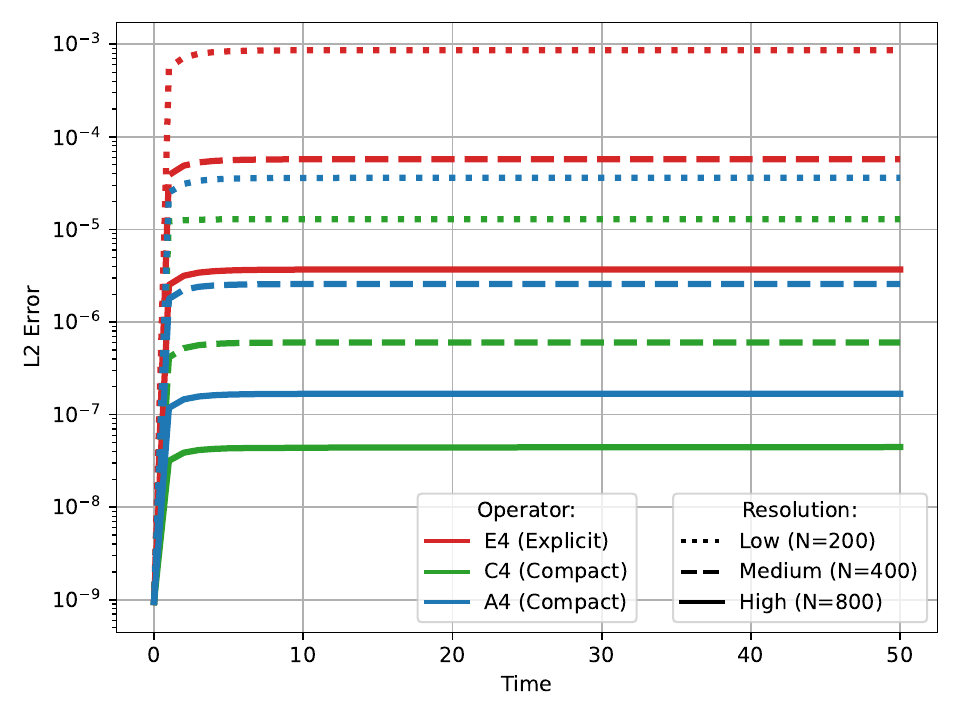}
    \vspace{-.75cm}
    \caption{
    Analytic error for Burgers' equation at different resolutions using
    fourth order operators. The dotted lines correspond to the lowest
    resolution, the dashed lines correspond to the medium resolution, and the
    solid lines correspond to the highest resolution. Notice that the fourth order compact
    operators perform comparably to the fourth order explicit operator while
    using only half the resolution. In the case of the C4 and A4 operators, the error
    is even smaller than that of the comparable explicit scheme at twice the
    resolution.
    }
    \label{fig:4th_burgers_error}
\end{figure}

\begin{figure}
    \centering
    \includegraphics[width=\linewidth]{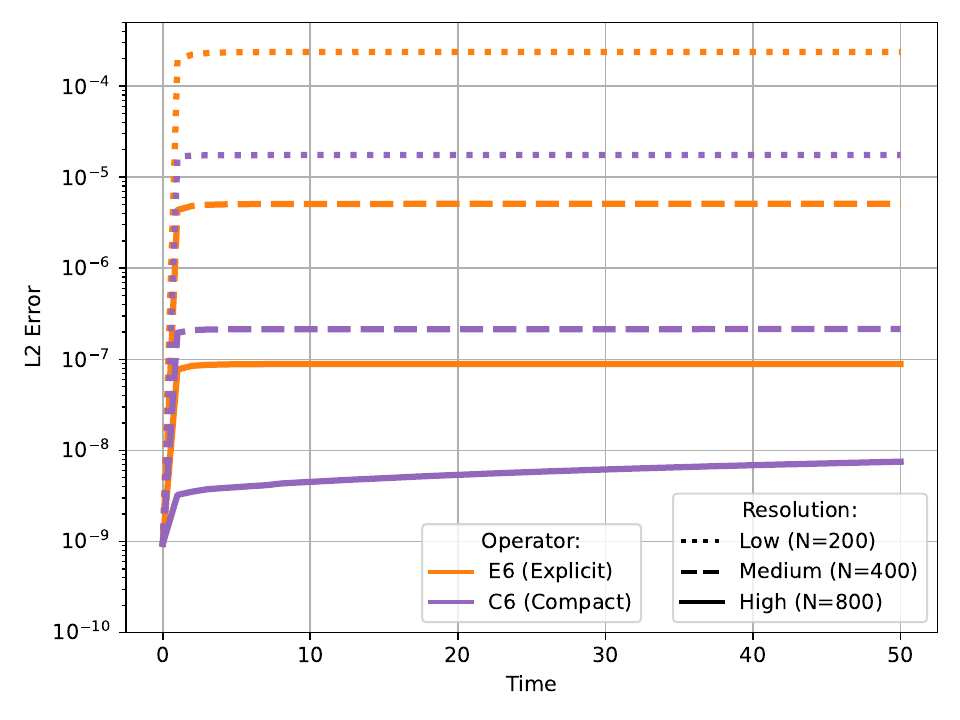}
    \vspace{-.75cm}
    \caption{
    Analytic error for Burgers' equation at different resolutions using
    sixth order operators. The dotted lines correspond to the lowest
    resolution, the dashed lines correspond to the medium resolution, and the
    solid lines correspond to the highest resolution. The sixth order compact
    operators perform almost as well as the comparable explicit operators
    while again using a grid with half the resolution.
    }
    \label{fig:6th_burgers_error}
\end{figure}

The continuous domain $[-100,100]$ is divided into $N$ uniform cells of width $h$. Using a grid defined at the cell boundaries, we will have $N+1$ grid points to represent the domain. Defining $f_i(t) = f(-100 + ih,t)$ to be the $i$th point of the solution along the domain, with $i$ ranging from $0$ to $N$, we can write Eq. (\ref{eq:BurgersEq}) in the semi-discrete form:
\begin{equation}
    \frac{d f_i}{d t} = -f_i (D_1 f)_i + (D_2 f)_i,
\end{equation}
where $D_1$ and $D_2$ simply denote the discrete first- and second-derivative operators, respectively.
As with the Maxwell problem, we use a standard fourth-order Runge--Kutta (RK4) method to advance the solution in time. 
We impose Dirichlet boundary conditions at the endpoints of our domain, $x=\pm100$ and evolve the system at three resolutions, namely $N=200,400$, and $800$.   
With the analytic solution in hand, we take the difference of it with the numerically generated solution at each resolution and calculate their $L_2$-norms.  
These absolute errors for different explicit FD and CFD operators are plotted in Figures \ref{fig:4th_burgers_error} and \ref{fig:6th_burgers_error}.  

We again use discretized versions of spatial derivatives, this time for both first and second derivative operators.  Note that these are either explicit FDs or CFDs arising from the same family.  For these figures, there is again no mixing of operators.  
In Figure \ref{fig:4th_burgers_error}, E4, A4 and C4 again stand for explicit fourth order operators and two families of fourth order CFDs, respectively.  
From the figure, it is clear that within each type of difference operator, there is the expected convergence from low to high resolution.  Indeed, convergence is fourth order for each operator.  In addition, the plot shows that CFD operators result in an overall error profile that is one to two orders of magnitude better than the corresponding explicit FDs.  Perhaps more significantly, it can be seen that the medium resolution CFDs have an improved error profile over the high resolution FD scheme.  Effectively, the CFDs are providing improved accuracy at lower resolution.  

A similar story holds from Figure \ref{fig:6th_burgers_error} on comparing a standard sixth order explicit (E6) finite difference scheme for both first and second derivatives with an earlier derived sixth order CFD (C6).  Note that the C6 operator is an optimized 6th order compact scheme for first and second derivatives.  
In both cases, the compact schemes at low resolutions perform almost as well or better than the explicit schemes at a resolution with twice as many points. This shows a definite improvement in accuracy with the compact schemes in a nonlinear 1D system.

\subsection{Nonlinear sigma model}

The next problem for which we test our CFDs is a nonlinear sigma model.  In this case, we again test our second derivative CFDs, but now returning to full 3D, and with nonlinear source terms.  We write the system as first order in time and second order in space.  We evolve the scalar field $\chi$ together with its conjugate momentum $\phi$.  The evolution equations are
\begin{align}
\partial_t \phi
&= \nabla^2 \chi - \frac{\sin(2\chi)}{r^2}, \nonumber \\
\partial_t \chi
&= \phi .
\end{align}
where $\nabla^2$ denotes the flat space Laplacian.  The term $\sin(2\chi)/r^2$ provides a useful test of the stability and accuracy of our numerical method in a nonlinear system. 

The initial scalar profile, $\chi(t=0,{\vec x})$, is taken to be the sum of two regularized, spherically symmetric Gaussian shells centered
on the origin: 
\begin{equation} 
\chi {\big\vert}_{t=0} = A\, {r \over R} \Bigl[ e^{-( \tilde{r} - R )^2/\delta^2} + e^{-( \tilde{r} + R)^2/\delta^2} \Bigr] , 
\end{equation} 
where we let 
\begin{equation}
\tilde r = \sqrt{ \epsilon_x(x-x_c)^2 + \epsilon_y(y-y_c)^2 + \epsilon_z(z-z_c)^2 }.
\end{equation}
We take time symmetric initial data so that the conjugate momentum is initially set to vanish, i.e. $\phi(t=0,{\vec x})=0$.

\begin{figure}[t]
    \centering
    \includegraphics[width=\linewidth]{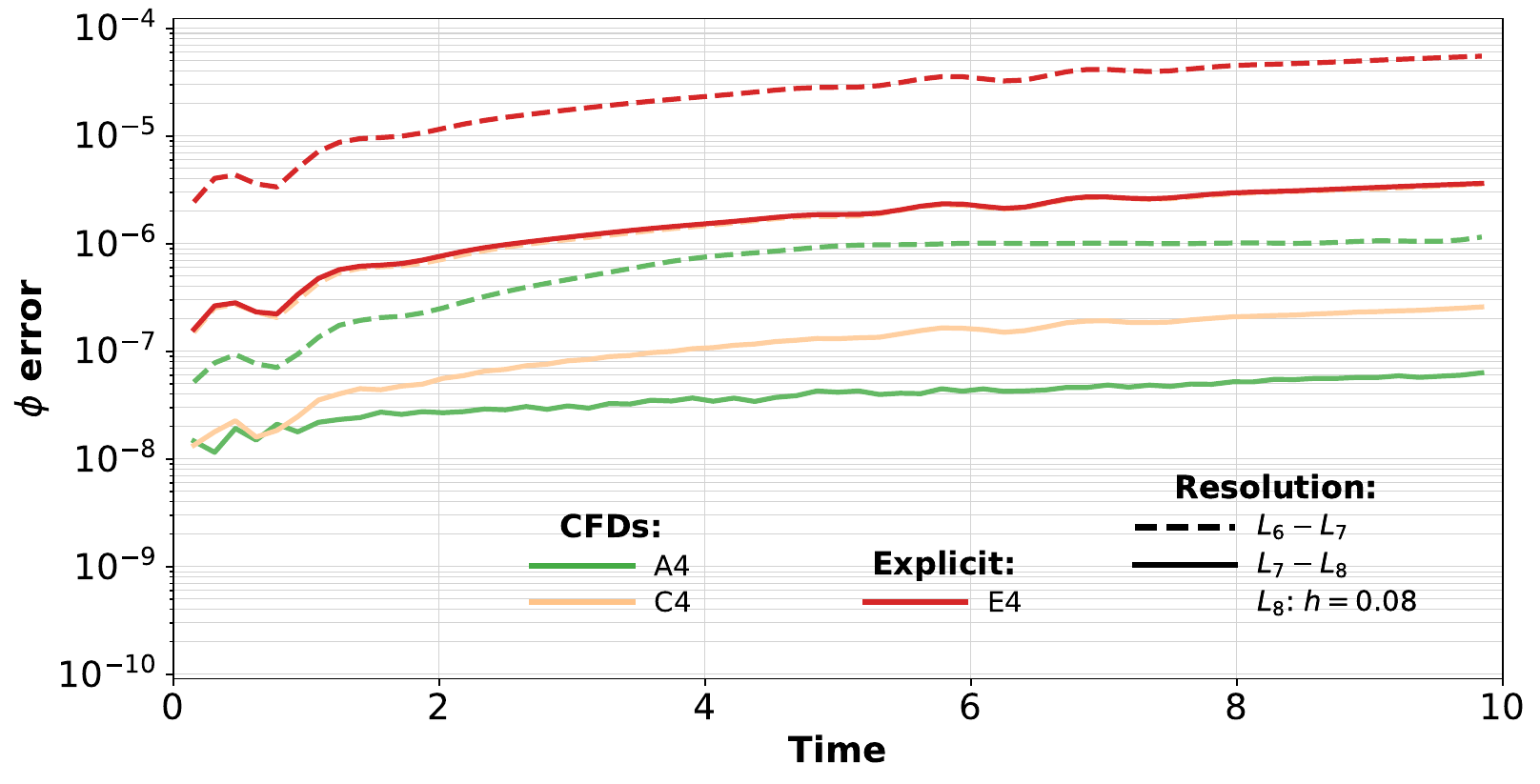}
    \vspace{-.75cm}
    \caption{
    Convergence of the nonlinear sigma model field, $\phi$,
    for the fourth
    order compact and explicit finite difference schemes. The plotted
    quantity is the difference between successive resolutions. Dashed lines
    denote the low and medium resolution comparison, and solid lines denote the
    medium and high resolution comparison. The grid spacing is halved between each successive
    resolution. The compact operators remain stable in the nonlinear system. Notice that again in this nonlinear system the 4th order A4 and C4 operators perform similarly to the explicit 4th order operators at half the resolution. 
    }
    \label{fig:nlsm_fourth_order_error}
\end{figure}

\begin{figure}[t]
    \centering
    \includegraphics[width=\linewidth]{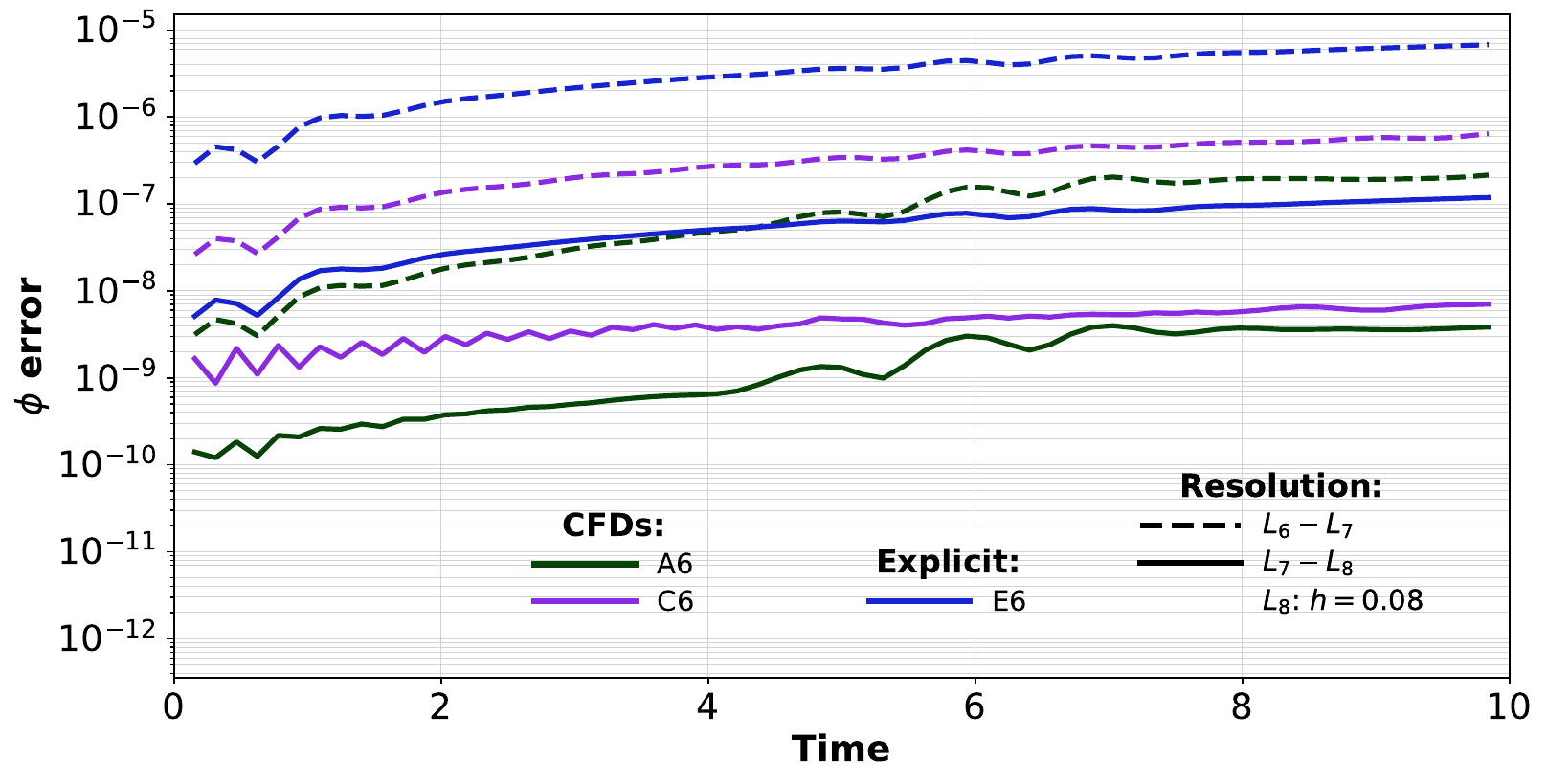}
    \vspace{-.75cm}
    \caption{
    Convergence of the nonlinear sigma model field, $\phi$, for the sixth
    order compact and explicit finite difference schemes. The plotted
    quantity is the difference between successive resolutions. Dashed lines
    denote the low and medium resolution comparison, and solid lines denote the
    medium and high resolution comparison. The grid spacing is halved between each successive
    resolution. 
    Both compact operators remain stable in this nonlinear system.  Both 6th order CFDs are an order of magnitude better than the explicit operator and the A6 operator, in particular, performs similarly to the explicit case at half the resolution.  
    }
    \label{fig:nlsm_sixth_order_error}
\end{figure}

For the simulations considered here, we choose
\begin{equation}
A=0.2, \quad \delta=1.25,\quad R=6 
\end{equation}
together with 
\begin{equation} 
x_c=y_c=z_c=0, \quad {\rm and} \quad 
\epsilon_x=\epsilon_y=\epsilon_z=1. 
\end{equation}
We work, again, on a domain $-20 \le x,y,z \le 20$ with a uniform grid spacing of $h=0.08$ for the highest resolution.  
In this case we do not have an analytic solution and thus do not have a measure of the absolute error.  We can, however, consider the relative difference in the numerical solutions at different resolutions. 
These convergence-like tests are shown in Figs.~\ref{fig:nlsm_fourth_order_error} and~\ref{fig:nlsm_sixth_order_error}. We see a similar story play out as with our previous two tests, albeit with respect to the relative errors in the solution between resolution levels.  The explicit fourth order FD scheme sees a decrease in the error on going to higher resolution.  But, again, the two CFD examples, also nominally fourth order, demonstrate expected convergence and have at least an order of magnitude better relative error profile as compared with the explicit case.  From Fig.~\ref{fig:nlsm_sixth_order_error} we see similar behavior for sixth order schemes, with the A6 family of CFD operators, in particular, demonstrating comparable accuracy to the explicit case when run at half the resolution.  This is a nice confirmation of our approach to CFDs for second as well as first derivatives; likewise for this nonlinear system.

\subsection{Gravitational waves}
\label{sec:teukolsky}

The next test for our CFD operators is to evolve Teukolsky wave initial data within full general relativity using the BSSN formalism and equations. Details on Teukolsky wave initial data and evolutions can be found in~\cite{Teukolsky1982,Baumgarte2013,Hilditch2013_Teukolsky}.  The BSSN formulation is described in detail elsewhere, for example in Ref.~\cite{Baumgarte2010}.  These data describe a wave solution to the linearized Einstein equations.  
For sufficiently small amplitude, it is expressible as a small perturbation of the metric.  As the size of the perturbation increases, one enters the nonlinear evolutionary regime.  For our purposes, it provides a useful test problem for wave propagation in a numerical relativity setting.  We emphasize that for the evolution system, we do not solve the linearized Einstein equations but rather the full Einstein equations with these linearized Teukolsky waves as initial data.  Thus we have a propagation problem and with it we test our CFDs.  

\begin{figure}[t]
    \centering
    \includegraphics[width=\columnwidth]{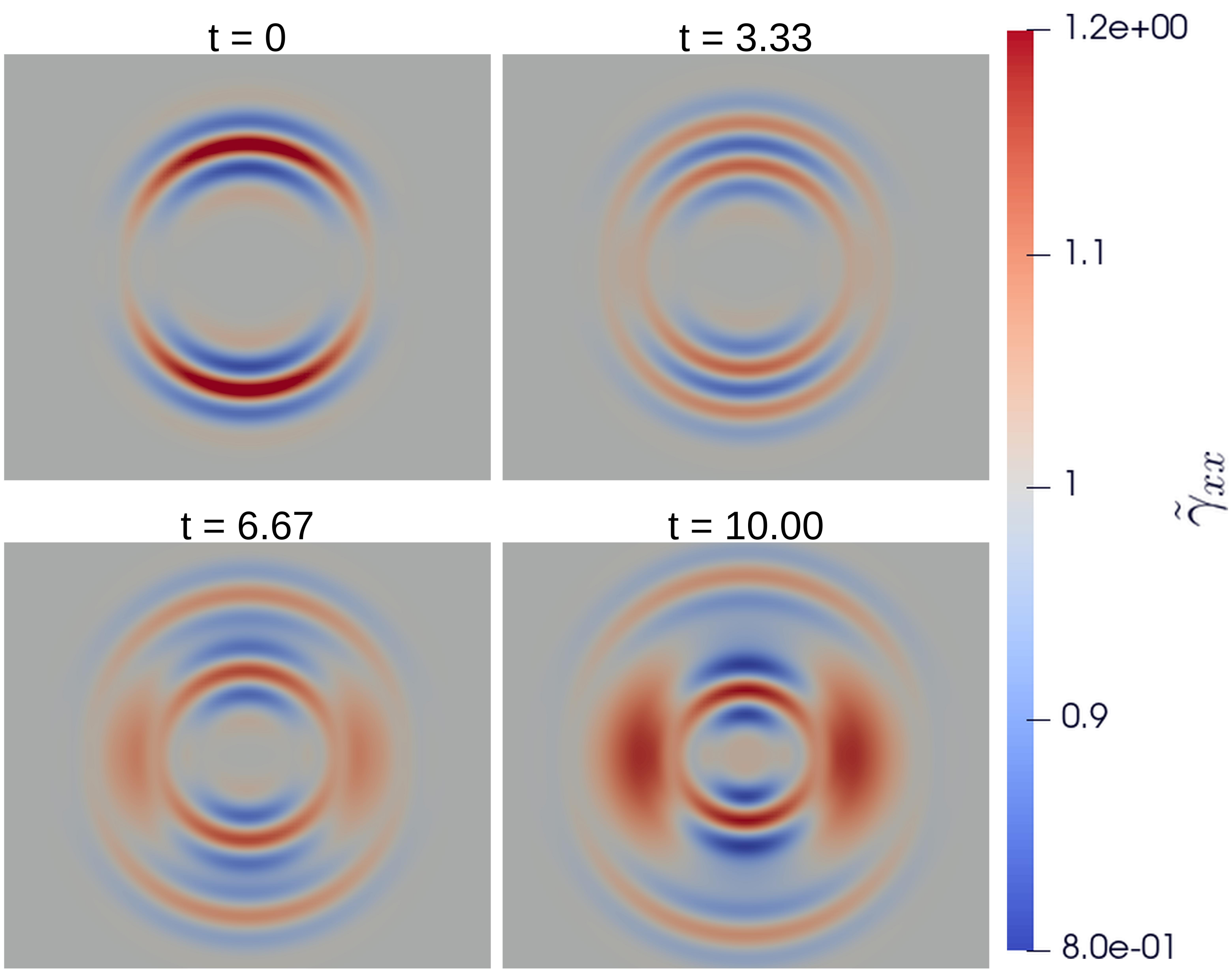}
    \caption{
    Evolution of the metric component $\tilde{\gamma}_{xx}$  for the Teukolsky wave test problem.
    The panels show snapshots at $t=0$, $t=3.33$, $t=6.67$, and $t=10.00$.
    The shared color scale on the right applies to all four panels.
    }
    \label{fig:bssn_gt00_panel}
\end{figure}

For the results shown here, we perform direct convergence tests rather than
comparing against an analytic solution. The computational domain extends over
$x,y,z\in[-40,40]$, and the initial perturbation is centered at the origin with radius $r_0=20.0$.
Using the construction in~\cite{Teukolsky1982}, we build time symmetric, even-parity Teukolsky wave initial data with
quadrupolar mode $(\ell,m)=(2,0)$ and amplitude $\mathcal{A}=10^{-2}$.
The radial profile is a compactly supported $C^k$ polynomial with $k=6$ and
half-width $2.0$. A representative visualization of the resulting evolution
is shown in Fig.~\ref{fig:bssn_gt00_panel}.

\begin{figure}[t]
    \centering
    \includegraphics[width=\linewidth]{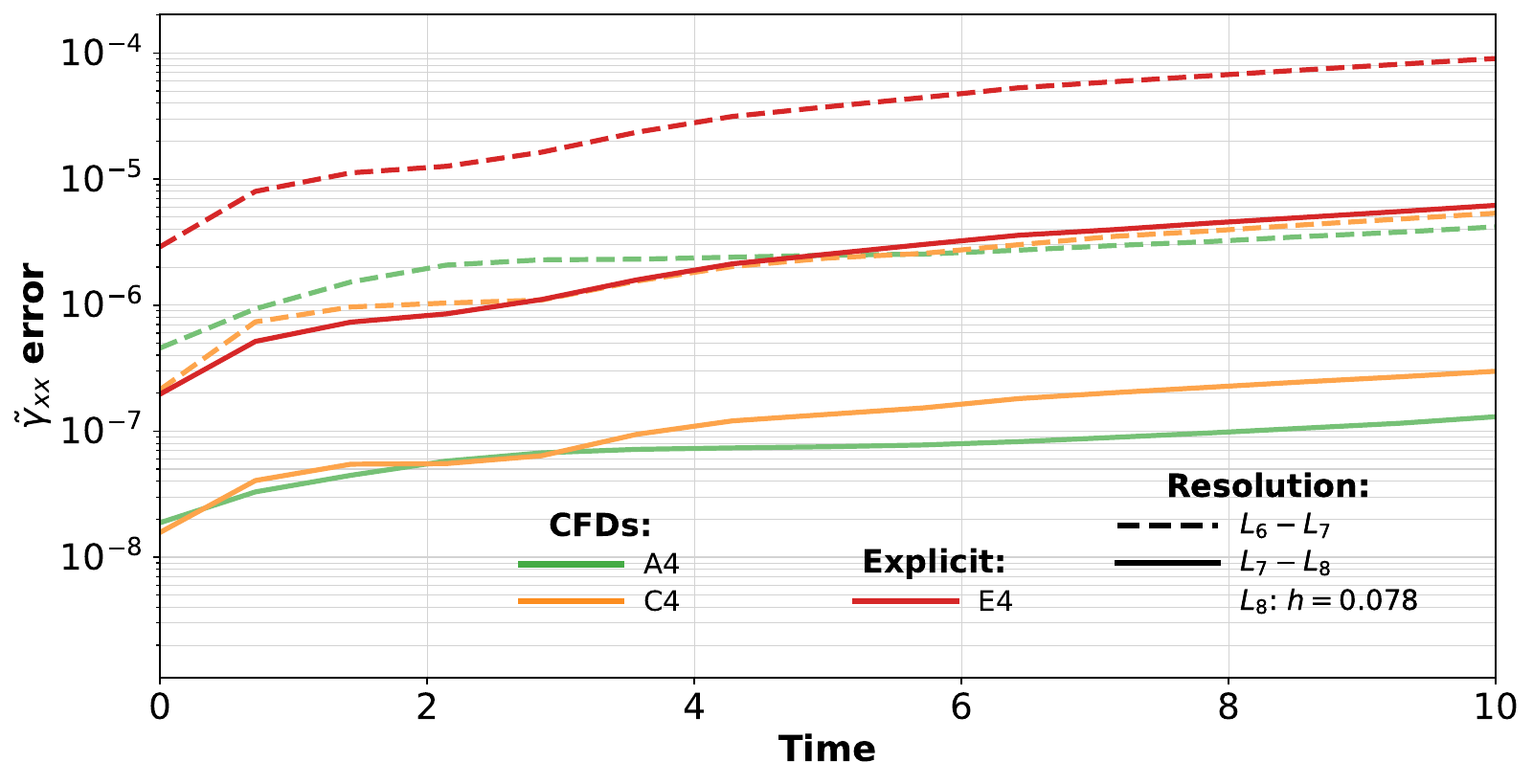}
    \includegraphics[width=\linewidth]{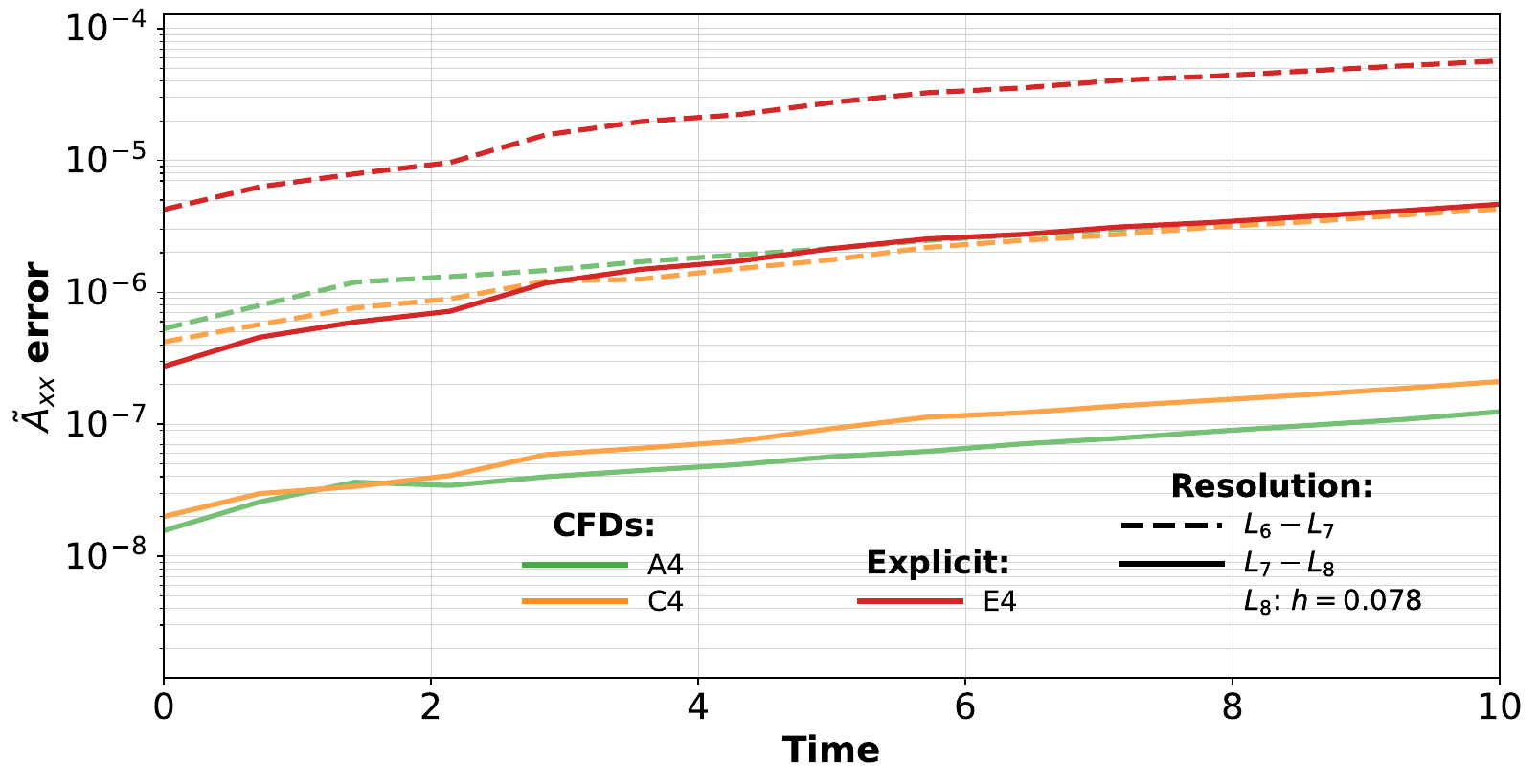}
    \vspace{-.75cm}
    \caption{
    Convergence of the metric component $\tilde{\gamma}_{xx}$ and the conformal extrinsic
    curvature component $\tilde{A}_{xx}$ for the fourth order compact and
    explicit finite difference schemes. The plotted quantities are the
    differences between successive resolutions. Dotted lines denote the low
    and medium resolution comparison, dashed lines denote the medium and high
    resolution comparison, and solid lines denote the highest resolution run.
    The grid spacing is halved between each successive resolution. The compact
    operators remain stable during the Teukolsky wave evolution. Notice that,
    as in the nonlinear sigma model, the fourth order A4 and C4 operators
    perform comparably to the explicit fourth order operator at half the
    resolution.
    }
    \label{fig:teukolsky_fourth_order_error}
\end{figure}

\begin{figure}[t]
    \centering
    \includegraphics[width=\linewidth]{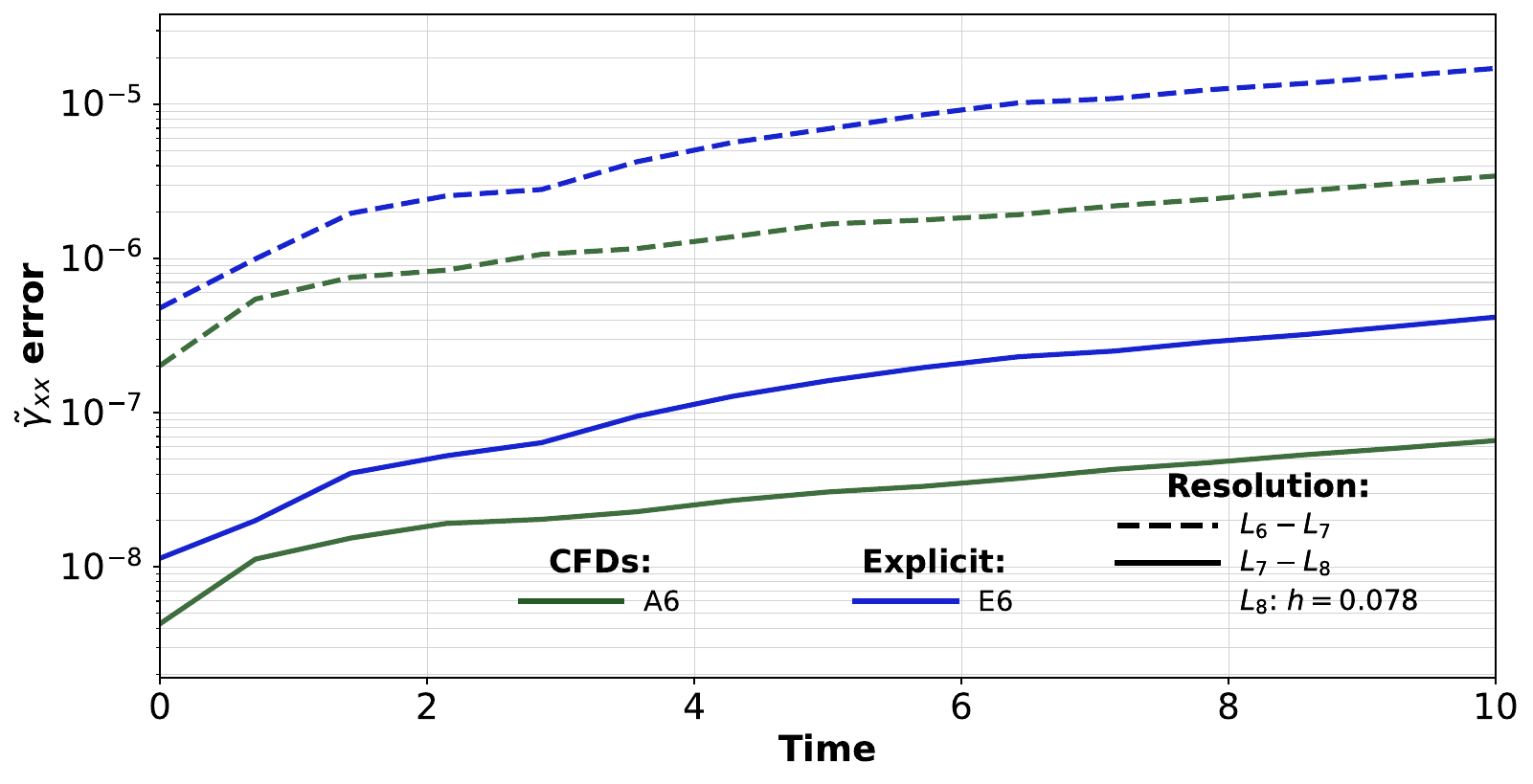}
    \includegraphics[width=\linewidth]{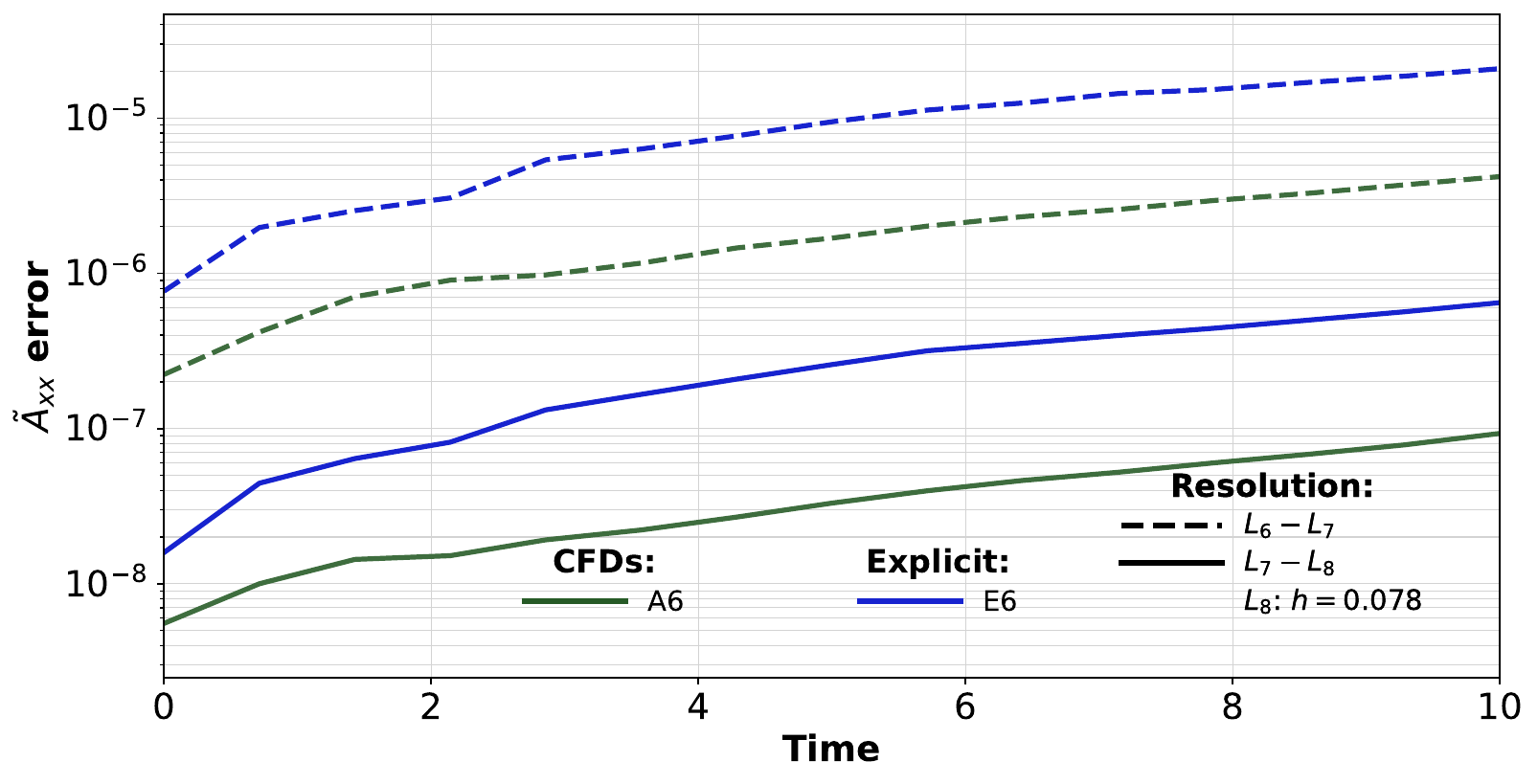}
    \vspace{-.75cm}
    \caption{
    Convergence of the metric component $\tilde{\gamma}_{xx}$ and the conformal extrinsic
    curvature component $\tilde{A}_{xx}$ for the sixth order compact and
    explicit finite difference schemes. The plotted quantities are the
    differences between successive resolutions. Dotted lines denote the low
    and medium resolution comparison, dashed lines denote the medium and high
    resolution comparison, and solid lines denote the highest resolution run.
    The grid spacing is halved between each successive resolution. As in the
    nonlinear sigma model, the sixth order compact operators do not achieve
    the full resolution improvement seen for the fourth order operators, but
    they still provide close to an order of magnitude improvement in accuracy.
    }
    \label{fig:teukolsky_sixth_order_error}
\end{figure}

The relative errors of the evolutions are shown in Figs.~\ref{fig:teukolsky_fourth_order_error} and~\ref{fig:teukolsky_sixth_order_error}.  Again, these CFDs are for both first and second derivatives and are the optimized operators with boundary closures from our A and C families of CFDs.
In the plots, one of the metric coefficients and one of the extrinsic curvature coefficients are shown.  Other metric and extrinsic curvature components behave similarly.  For the nominally fourth order CFDs, they again perform comparable to the explicit FDs at half the resolution.  The sixth order CFDs do not perform quite as well, but continue to have almost an order of magnitude improvement in their relative error profiles.  Hence CFDs are a promising route to increased accuracy in numerical relativity.  

\subsection{Black hole in spherical {BSSN} equations}
\label{sec:puncture}

Our final test evolves a single Schwarzschild black hole in one
dimension using the Einstein equations of the previous example
reduced to spherical symmetry.  The problem is strong-field and
fully nonlinear.  In the moving-puncture approach, the black hole is
represented by a puncture, a coordinate singularity at $r=0$, where the
solution is not smooth. 
The solution is dynamical for a short
time, as the slice evolves from the wormhole of the initial data to a
stationary trumpet solution.
This is a crucial test for CFDs in numerical relativity because we need to ensure that the 
non-smooth black hole solution does not trigger poor numerical behavior
or instabilities in a nonlinear problem.  As this
physical system is close to our ultimate goal of using CFDs
in numerical studies of binary black hole mergers,
we discuss this case in some detail.
We first describe the nature of the solution, and why the black hole
puncture is challenging for CFDs.  We then discuss a modification to the
CFD operators and the results of our numerical tests.
The evolution and constraint equations for
this problem together with the initial data and other details of our tests are described in Appendix~\ref{sec:appx:1D_BSSN}.

\begin{figure}[tbp]
    \centering
    \includegraphics[width=\linewidth]{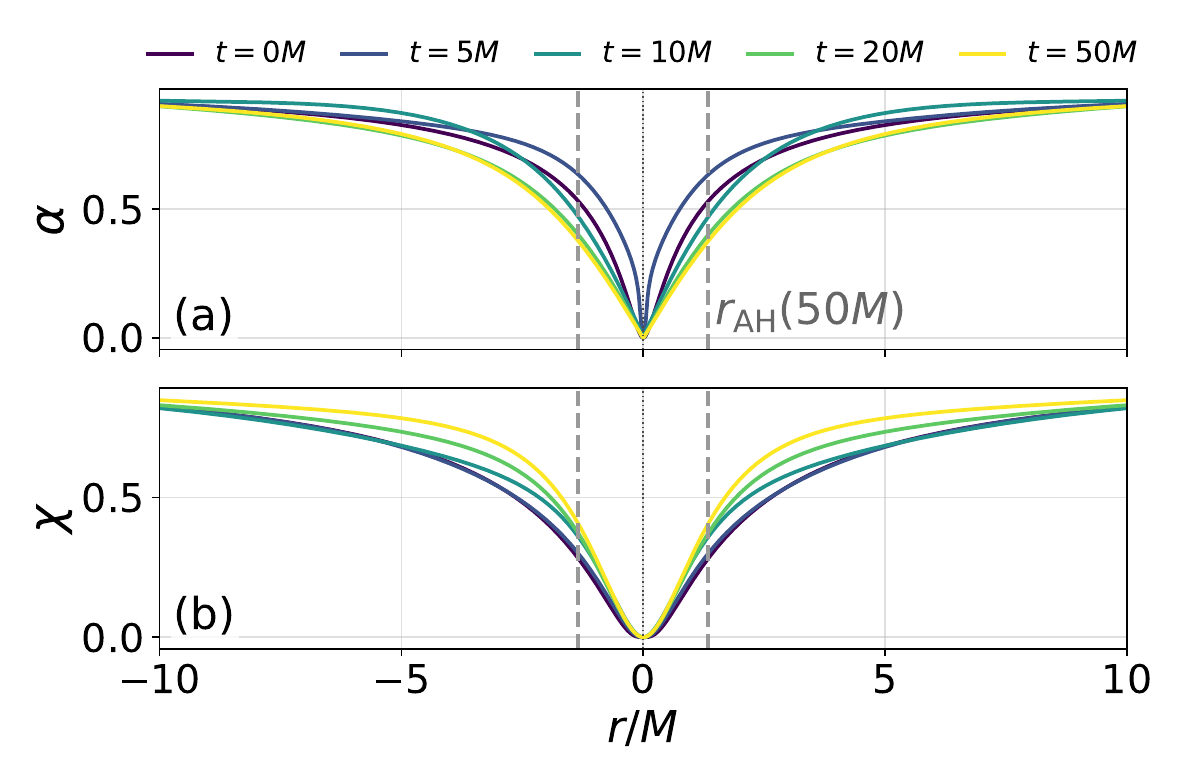}
    \vspace{-.5cm}
    \caption{
    This plots (a) the lapse,$\alpha$, and (b) the conformal factor, $\chi$, on both sides of the puncture at $t=0$, $5$, $10$, $20$, and $50M$ (C4h-$\beta$KO, $h=0.02$).  The puncture at $r=0$ (the dotted lines) is an interior point of the grid.  Crucially, the fields are not smooth at this coordinate singularity.  Dashed lines show the coordinate location of the apparent horizon at $t=50M$.  The slice settles to a stationary trumpet by $t\approx20M$.  At this scale the profiles are the same for all operators, explicit and CFD.
    }
    \label{fig:puncture_profiles}
\end{figure}

\begin{figure}[tbp]
    \centering
    \includegraphics[width=\linewidth]{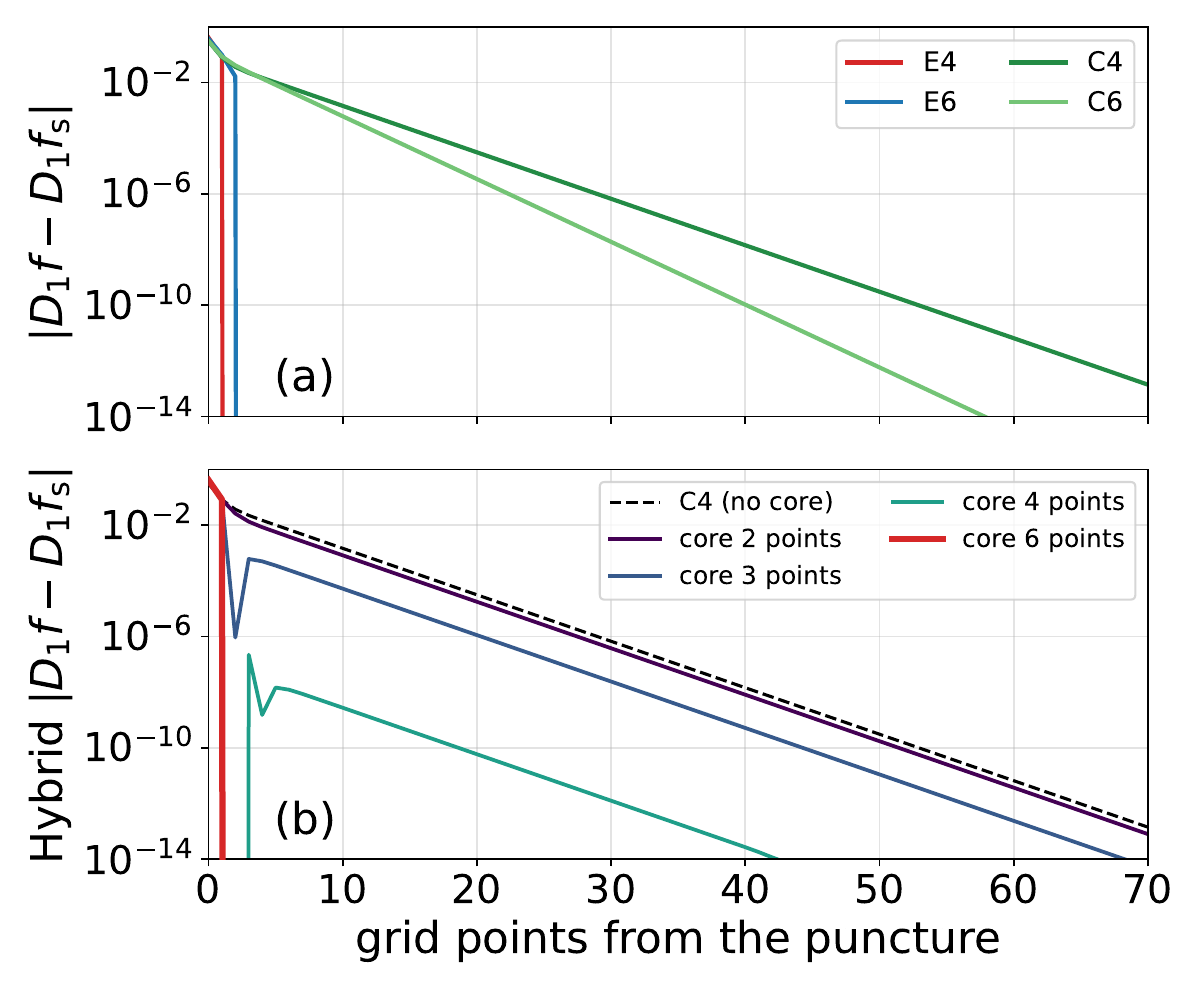}
    \vspace{-.5cm}
    \caption{
     Illustration of a model test showing the difficulty in using CFDs near a puncture.  This shows the error that a puncture-like kink adds to a first derivative, $|D_1f-D_1f_{\rm s}|$ for $f=|r|e^{-r^2/4}$ and $f_{\rm s}=re^{-r^2/4}$, plotted against the distance from the puncture in grid points ($h=0.02$).  Panel (a) shows
    the difference for standard operators. The error for explicit operators (E4, E6) is confined to the stencils that cover the origin, while that of the CFDs (C4, C6) decays slowly away from the origin.  In panel (b), the error for the hybrid C4h is plotted for explicit cores with widths of 2, 3, 4, and 6 points (a transition width equal to the core). Six points in the core are sufficient to confine the error to the same region observed for the explicit stencils.
    }
    \label{fig:puncture_kink}
\end{figure}

\subsubsection{The puncture on the grid}

We evolve a Schwarzschild puncture of mass $M=1$ with 1+log
slicing and the Gamma-driver
shift~\cite{Campanelli2006,Baker2006,Alcubierre2003}, using the
BSSN equations in reference-metric
form~\cite{Brown2009,Montero2012,Baumgarte2013}, whose evolution
variables represent deviations from flat space in spherical
coordinates (see Appendix~\ref{sec:appx:1D_BSSN}).  Following
Brown~\cite{Brown2008}, the radial coordinate is extended to
$r\in[-120M,120M]$, with the fields continued to $r<0$ by parity.
The grid is cell-centered, so no grid point lies at $r=0$.  As in a
three-dimensional code, the puncture does not sit on a grid point.  Rather, it lies in the interior of the
grid between two grid points. The CFD boundary closures act
only at the outer boundaries. 
Figure~\ref{fig:puncture_profiles}
shows the lapse, $\alpha$, and the conformal factor, $\chi$, on both
sides of the puncture.  During a short initial transient the lapse
collapses, and by $t\approx20M$ the slice has settled to a
stationary trumpet~\cite{Hannam2007}, with the apparent horizon at
$r_{\rm AH}\approx1.34M$.

The solution is not smooth at the puncture.  On the trumpet slice
the lapse behaves as $\alpha\propto|r|$, so its derivative is
discontinuous at $r=0$, and $\chi$ is likewise not smooth there.
Moving-puncture codes do not treat this point specially:
there is no black-hole excision (cf.~\cite{PhysRevD.64.061501}), and no special derivative 
stencils are used around this point (cf.~\cite{Calabrese_2003,Calabrese_2004}). 
The same centered
finite difference operators are applied at every point, without
regard to the location of the puncture.  Derivatives computed from
stencils that contain the puncture are therefore unphysical, and
they produce point-to-point oscillations in the solution.  During an
evolution this noise remains mostly confined to a small region
about the puncture.

It is sometimes said that numerical 
noise---such as that generated by naively taking derivatives
about the puncture, but really, any noise whatever the source---simply falls
into the black hole.  While this claim is often made in jest (usually!),
the explanation alone is not sufficient.  Physical modes inside
the event horizon cannot influence the exterior, but numerical
errors are not restricted by physical laws.  Grid-scale modes need
not propagate with the characteristic speeds of the continuum
equations, and unphysical modes do escape from the region about the
puncture.  The confinement of the noise in this case, however, 
results instead from a
combination of both the gauge and high
resolution near the puncture.  On the trumpet slice of
the moving-puncture gauge, the characteristic speeds of all modes,
including the superluminal gauge modes, point inward near the
puncture. 
Explicit operators spread the error from 
derivatives over only a few
points whose stencils cover the puncture. 
Given
sufficient resolution, the gauge propagates this error inward, so that it remains in a small region about the
puncture~\cite{Brown2009Turduckening}.
Simulations with the BSSN equations
typically require at least 70--100 points across the
apparent horizon to keep points contaminated by noise
well inside the horizon so that the solution near and outside
the horizon is accurate.

The numerical practice described above works because the 
error of an explicit operator is
local. An explicit derivative depends only on the few points in its
stencil, so the error made at the puncture enters only the
derivatives at nearby points.  Derivatives computed with CFDs, on
the other hand, are found by solving a linear system that couples
the derivative at every point to the solution at all points of the
domain.  The error made at the puncture is then spread over a much
larger region, which, as we show next, approaches the horizon at the
resolutions used in practice.  Keeping this error away from the
horizon would require substantially higher resolution than explicit
operators need, and this motivates a modification of the compact
operators near the puncture.

\subsubsection{CFDs at the puncture}

A simple example illustrates the challenge of using CFDs naively
when evolving black hole spacetimes.  
As noted previously, the lapse in the trumpet solution scales
as $\alpha \propto |r|$ at the puncture, which has a discontinuous
derivative at the origin.  To investigate the numerical noise
generated by finite derivatives at this point, consider a model function 
$f=|r|\,e^{-r^2/4}$, with a kink like the trumpet lapse, 
and a smooth counterpart, $f_{\rm s}=r\,e^{-r^2/4}$.  
For $r>0$ the two functions are identical, so any difference in their
derivatives in this region,
$D_1f-D_1f_{\rm s}$,  can be thought of as the error due to the kink.
As can be seen in Fig.~\ref{fig:puncture_kink}(a), for explicit operators, this
error is confined to a few points whose stencils cover the point 
$r=0$.  A CFD derivative is effectively a matrix operator, $D_1=P^{-1}Q$, that 
couples each grid point to every other grid point, 
and the error decays only exponentially away from
the puncture, as seen in the error for the C4 and C6 operators in Fig.~\ref{fig:puncture_kink}.  
For the C6 operator, the error remains above
$10^{-6}$ for more than 20 points around $r=0$ and to almost 30 points for the C4 operator.  
This behavior is independent of resolution.
At resolutions commonly used in numerical relativity today,
with typically 70--100 points across the apparent horizon,
this model problem shows that the contaminated region for CFD operators can easily approach the horizon radius.  
For example, with a resolution of $h=0.04$, the region
with error in excess of $10^{-6}$ for C4 extends to $r=1.2M$.

The different properties of explicit and compact finite
derivative operators at irregular points suggest a possible
solution.  We construct \textit{hybrid} CFD operators that blend an 
explicit operator near the puncture with a compact operator
everywhere else.  This blending is done by writing both
compact and explicit derivatives in terms of linear systems, $Pf' = Qf$,
and combining the matrices row by row
\begin{align} 
\label{eq:hybrid} 
P &= \lambda(r)\,P_{\rm CFD} + \left(1-\lambda(r)\right) I,\\
Q &= \lambda(r)\,Q_{\rm CFD} + \left(1-\lambda(r)\right) Q_{\rm E}. 
\end{align} 
(Note that for explicit derivatives, $P_{\rm E}=I$.)
We allow $\lambda(r)$ to be a smooth, position-dependent blending function (such as a $\tanh$ function) that transitions between $0$ for $|r|<r_c$ (an explicit ``core" region about the puncture) and $1$ for $|r|>r_c+\Delta$.  
(In the linear model of Appendix~\ref{sec:appx:puncture_hybrid} the shape of the transition---whether $\tanh$, cubic, or linear---makes little difference.)
Inside the core, the rows of $P$ decouple from the global solve, 
isolating the error at the puncture.  
For the model function test shown in 
Fig.~\ref{fig:puncture_kink}, a core of six points or more
confines the kink error to the explicit stencil, as for E4 and E6. 
If fewer points are used, the CFD tail will remain.  For purposes of
convergence testing, we fix $r_c$ and $\Delta$ in units of the 
black hole mass $M$, so that derivative operators at all 
resolutions are defined in terms of the same physical parameters. 
We set $r_c=\Delta=0.5M$ so that there are 12 to 50 points 
across the core for $h=0.04$ down to $0.01$.  
We denote the hybrid operators as C4h and C6h. 

While we have developed these methods in the 1D case, we emphasize that these hybrid operators should extend naturally to three
dimensions.  Because \dendrogr\ uses an octree with small leaf nodes (fine-scale refinement) and tracks the location of each puncture, such hybrid operators can be extensible to the full binary merger problem. 
In particular, 
explicit derivatives can be used on the leaf that contains a
puncture, and, if necessary, on a few neighboring leaves 
while compact derivatives are applied elsewhere.

\begin{figure*}[tbp]
    \centering
    \includegraphics[width=\linewidth]{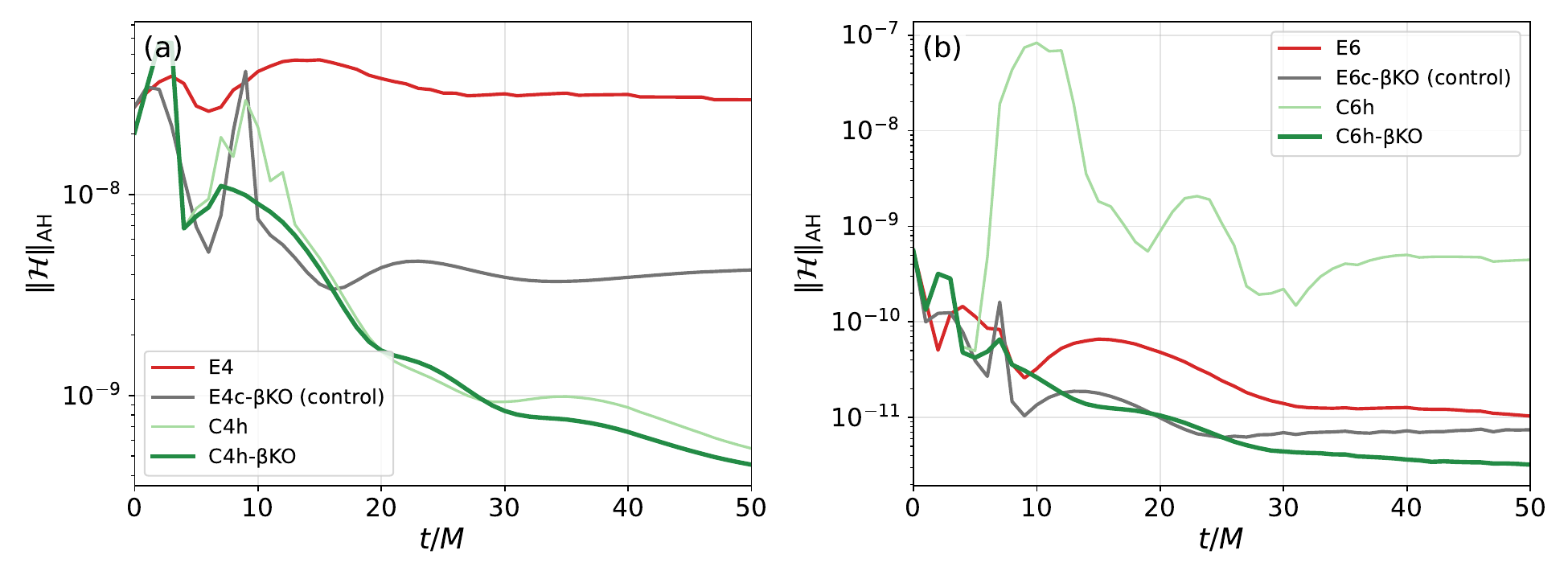}
    \vspace{-.5cm}
    \caption{
    Hamiltonian constraint violation $\|\mathcal{H}\|_{\rm AH}$ against time at $h=0.02$ for (a) the fourth order and (b) sixth order operators.  The red curve is the standard E4/E6 with upwinded advection.  The gray curve is the explicit with shift-weighted dissipation (E4c-$\beta$KO, E6c-$\beta$KO).  The light green curve is the hybrid CFD with constant $\sigma_0=0.1$ (C4h, C6h).  The dark green curve is the hybrid CFD with shift-weighted dissipation (C4h-$\beta$KO, C6h-$\beta$KO).
    }
    \label{fig:puncture_ham_t}
\end{figure*}

\begin{figure}[tbp]
    \centering
    \includegraphics[width=\linewidth]{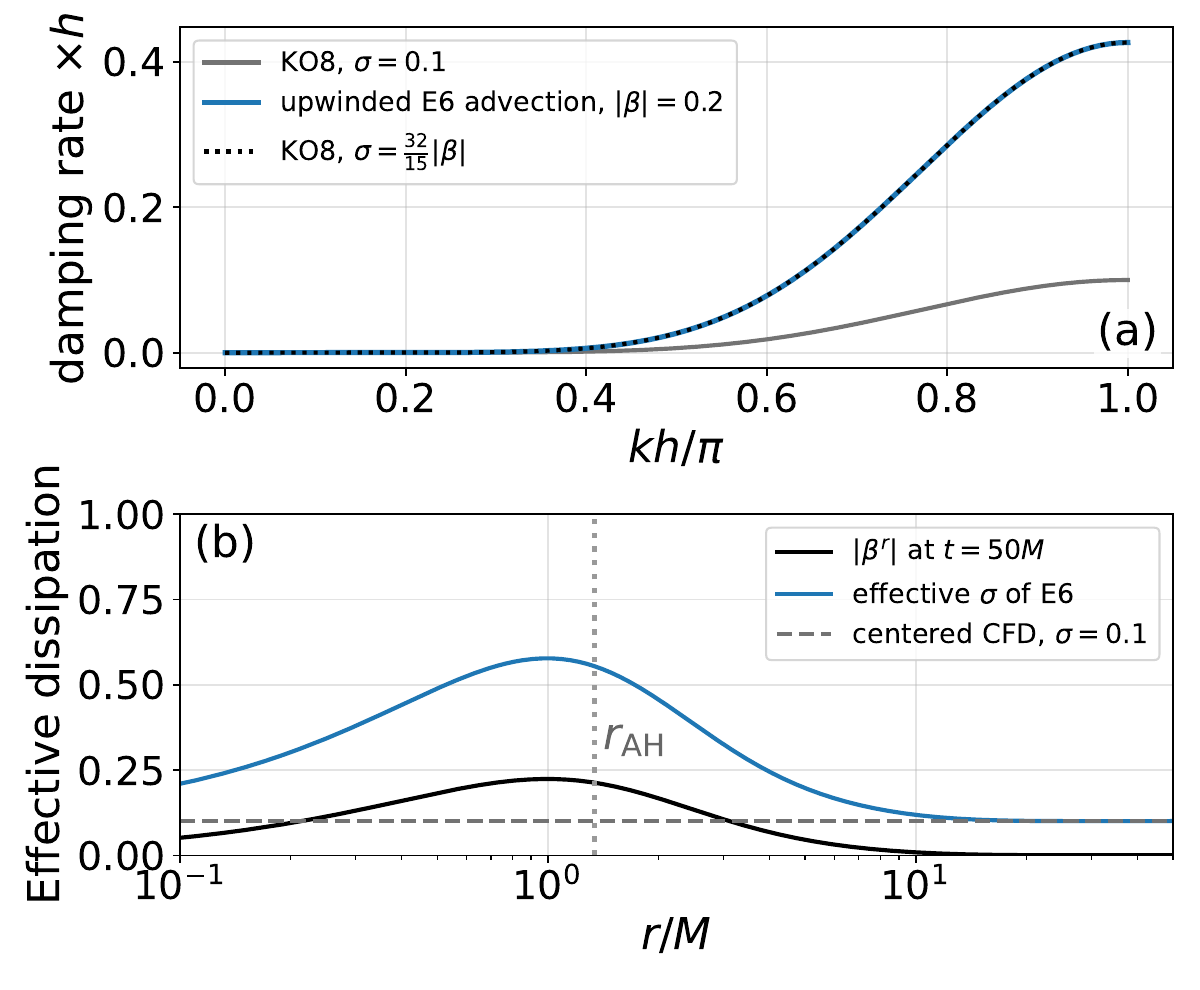}
    \vspace{-.5cm}
    \caption{
    (a) The damping rate of the advection term is plotted against wavenumber.  The shifted E6 stencil with $|\beta|=0.2$ (blue curve) damps exactly as KO8 with $\sigma=\tfrac{32}{15}|\beta|$ (dotted black curve).  This is four times more than KO8 with constant $\sigma_0=0.1$ (grey curve) at the grid scale.  (b) The shift at $t=50M$ (E6, $h=0.02$, grey curve) and the resulting effective dissipation of the standard E6 run (blue curve) with $\sigma_{\rm eff}=0.1+\tfrac{32}{15}|\beta^r|$ are compared with the centered CFD run with constant $\sigma_0=0.1$.  The dotted vertical line indicates the coordinate location of the apparent horizon.  
    }
    \label{fig:puncture_upwind_ko}
\end{figure}

\subsubsection{Dissipation}

All runs use Kreiss--Oliger dissipation with a variable parameter
$\sigma_0$ to control the amount of dissipation.  A sixth-order
derivative (KO6) is used for dissipation with the fourth-order 
evolution operators (E4, C4h), and eighth order dissipation (KO8) is used with (E6, C6h)
(refer to Appendix~\ref{sec:appx:puncture_ko}).  
For constant values of $\sigma_0$, 
the hybrid
operators are stable but noisy for coarser resolutions.  
This transient noise arises as the gauge dynamically relaxes and can be seen in Fig.~\ref{fig:puncture_ham_t}.  
This is not altogether surprising. Such transients might have been expected by virtue of the use of our hybrid CFDs in the vicinity of the puncture.  
On performing a linear stability analysis of a model of the advection terms, we find evidence that this noise originates in slowly growing modes coming from the transition region of the blended operators.  

The more obvious remedies to this blending region instability, 
unfortunately, tend to limit the accuracy of the operators.
For example, increasing the amount of Kreiss--Oliger dissipation removes the instability.  But this comes with a cost, namely that  adding sufficient dissipation globally to compensate for the noise
degrades the solution elsewhere.
An alternative would be to use upwinded advection stencils in the explicit core; the use of which is fairly common in numerical relativity.  Indeed, doing so again   
removes much of this noise.  However, such evolutions
with the hybrid operator are then no more accurate than an explicit 
run with the same advection treatment. 

To address this blending region instability, we combine two observations.  The first is that the shift, $\beta^r$, as it appears in the advective terms of the equations of motion can be understood as the advective velocity,   
and that for such terms, upwinded (i.e., shifted) 
stencils are commonly used~\cite{Zlochower2005,Bruegmann2008}.  The second is that a shifted stencil is equivalent to a centered 
stencil plus Kreiss--Oliger dissipation~\cite{Chirvasa2010}.  In particular, the fourth (sixth) order shifted stencil equals a centered fourth (sixth) order derivative plus the KO6 (KO8) operator with $\sigma$ proportional to the magnitude of the advective velocity, i.e. $\beta^r$.  The proportionality constant is $8/3$ ($32/15$); independent of wavenumber and the sign of $\beta^r$.  (For more detail, see Appendix~\ref{sec:appx:puncture_ko}.) An illustration of this equivalence is shown in Fig.~\ref{fig:puncture_upwind_ko}(a).  
Upwinding, therefore, adds dissipation in proportion to the speed of advection.  The standard E6 run has an effective $\sigma_{\rm eff}\approx0.55$ near the hole, where $|\beta^r|\approx0.2$, and $\sigma_{\rm eff}=0.1$ far away.  The (non-hybrid) CFD runs have constant $\sigma_{\rm eff}=0.1$ everywhere as seen in Fig.~\ref{fig:puncture_upwind_ko}(b).  
We propose, then, to apply dissipation directly to the hybrid CFDs in the form of a shift-weighted Kreiss--Oliger coefficient
\begin{equation}
\label{eq:betako}
\sigma(r,t) = \sigma_0 + c_p\,|\beta^r(r,t)|,
\end{equation}
evaluated pointwise at every Runge--Kutta stage, while the advection terms keep the compact first derivative. 
We denote these runs C4h-$\beta$KO and C6h-$\beta$KO.  

In three dimensions Eq.~\eqref{eq:betako} applies per direction, with $|\beta^i|$ weighting the dissipation along $x^i$, as the shifted stencils do.  Spatially varying Kreiss--Oliger strengths are also used in moving-puncture codes.  In codes that upwind the advection terms, the explicit Kreiss--Oliger term adds to the $|\beta|$-weighted dissipation of the upwind stencils. Etienne~\cite{Etienne2024} weights 
KO dissipation by the conformal factor such that it vanishes at the punctures, perhaps so that the explicit KO dissipation does not add to the substantial implicit dissipation of the advection terms where $|\beta^i|$ is large. 
Because our advection terms are centered, Eq.~\eqref{eq:betako} supplies the $|\beta|$-weighted part explicitly, with $\sigma_0$ playing the role of the constant part of the Kreiss--Oliger term.

\begin{figure*}[tbp]
    \centering
    \includegraphics[width=\linewidth]{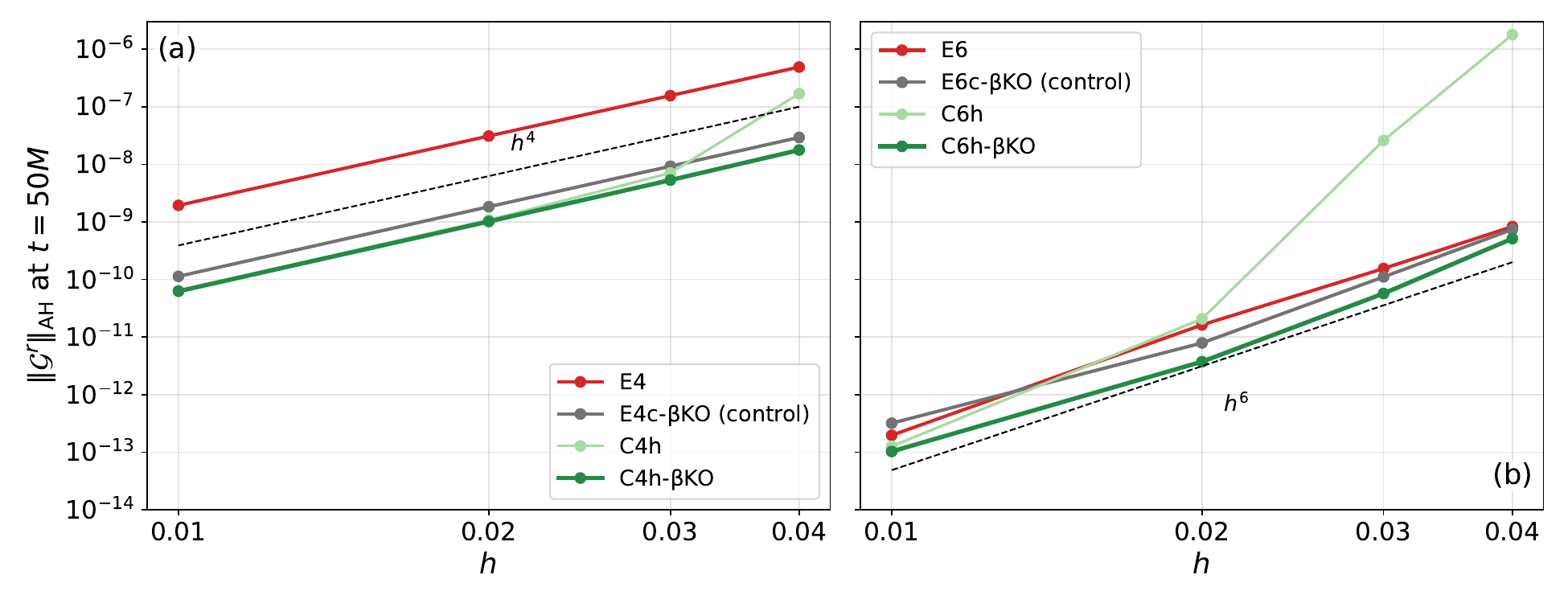}
    \vspace{-.5cm}
    \caption{
    The connection constraint, $\|\mathcal{G}^r\|_{\rm AH}$, at $t=50M$ against $h$ for (a) the fourth order and (b) the sixth order operators.  Colors are as in Fig.~\ref{fig:puncture_ham_t}.  The dashed lines indicate $h^4$ and $h^6$.  $\mathcal{G}^r$ contains no second derivatives and continues to converge at both orders up to and including $h=0.01$.
    }
    \label{fig:puncture_conv_G}
\end{figure*}

\begin{figure*}[tbp]
    \centering
    \includegraphics[width=\linewidth]{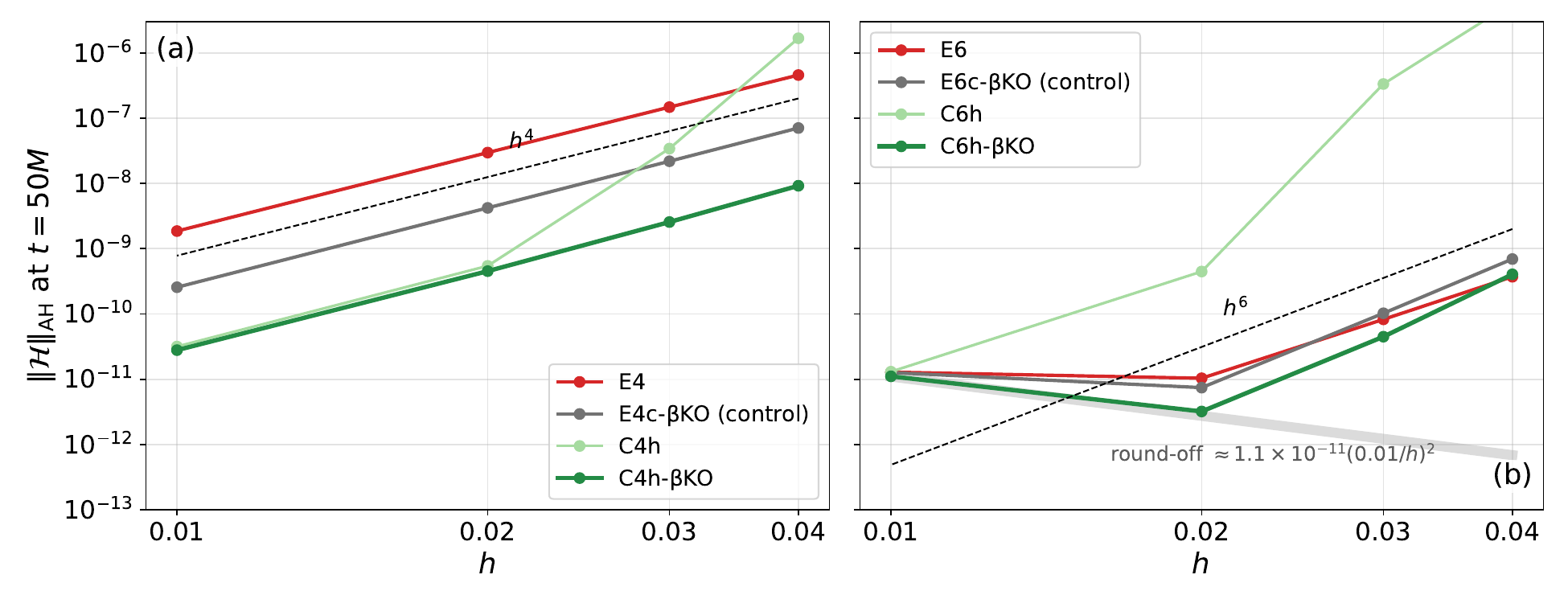}
    \vspace{-.5cm}
    \caption{
    The Hamiltonian constraint, $\|\mathcal{H}\|_{\rm AH}$, at $t=50M$ against $h$ for (a) the fourth order and (b) the sixth order operators.  Colors are as in Fig.~\ref{fig:puncture_ham_t}.  The dashed lines indicate $h^4$ and $h^6$.  The gray band in (b) marks the round-off level of $\mathcal{H}$ which is $\approx1.1\times10^{-11}(0.01/h)^2$ and has been estimated from the $h=0.01$ plateau.
    }
    \label{fig:puncture_conv}
\end{figure*}

\subsubsection{Tests}
To compare the operators, we run evolutions of the Schwarzschild black hole in the moving-puncture gauge with different derivative
operators and at different resolutions.  The slice begins as the wormhole of the puncture initial data and dynamically transitions to a trumpet
slice, after which the solution settles down to a stationary configuration.  Although the physical black hole is static, the dynamic 
coordinates cause the coordinate location of the apparent horizon to change.
The explicit runs follow current practice in moving-puncture codes with 
the equations being integrated via the method of lines using RK4, 
centered finite difference operators being used for the spatial derivatives, 
except for the advection terms which are upwinded~\cite{Zlochower2005,Bruegmann2008}, 
and a constant Kreiss--Oliger dissipation parameter, $\sigma_0$, is used.
We use these choices as the baseline for comparison with CFDs.
We compare four runs at each order: the standard explicit runs E4 and E6 with centered stencils, upwinded advection terms, and a constant Kreiss-Oliger dissipation of $\sigma_0=0.1$; the hybrid CFDs C4h and C6h with constant $\sigma_0=0.1$; and the hybrid CFDs with shift-weighted dissipation, C4h-$\beta$KO and C6h-$\beta$KO with the constant part of the dissipation set to $\sigma_0=0.1$. 
We use resolutions $h = 0.04$, $0.03$, $0.02$, and $0.01$ (corresponding to $6000$ to $24000$ grid points), 
with the time step $\Delta t = 0.1h$ (or $\Delta t=0.0833h$ for the resolution $h=0.03$). 
Radiative (Sommerfeld) conditions are imposed at $r=\pm120M$, 
and the solutions are evolved to $t=50M$.

Finally, we also test the explicit operators with shift-weighted dissipation. 
These are the E4c-$\beta$KO and E6c-$\beta$KO schemes with  
explicit centered operators everywhere, including the advection terms, 
but using the shift-weighted dissipation (and setting the constant part of the dissipation to $\sigma_0=0.1$).   
These are effectively control cases that allow us to separate the effects of the CFDs from those arising due to the dissipation.  

\subsubsection{Error measure}
All three constraints 
vanish for the exact solution, so their
violation is a measure of the error.
We compute the root-mean-square ($L_2$) norm of the constraints between
the radius of the black hole's apparent horizon, $r_{\rm AH}$,
and an outer radius of $r=50 M$, which is causally disconnected
from the outer grid boundary until $t\approx50M$. 
This window includes the strong-field region just outside the horizon, where most of the error is generated.  
We indicate norms computed in this window with the subscript AH as in $\|\mathcal{H}\|_{\rm AH}$ 
for the norm of the Hamiltonian constraint.

\begin{figure}[tbp]
    \centering
    \includegraphics[width=\linewidth]{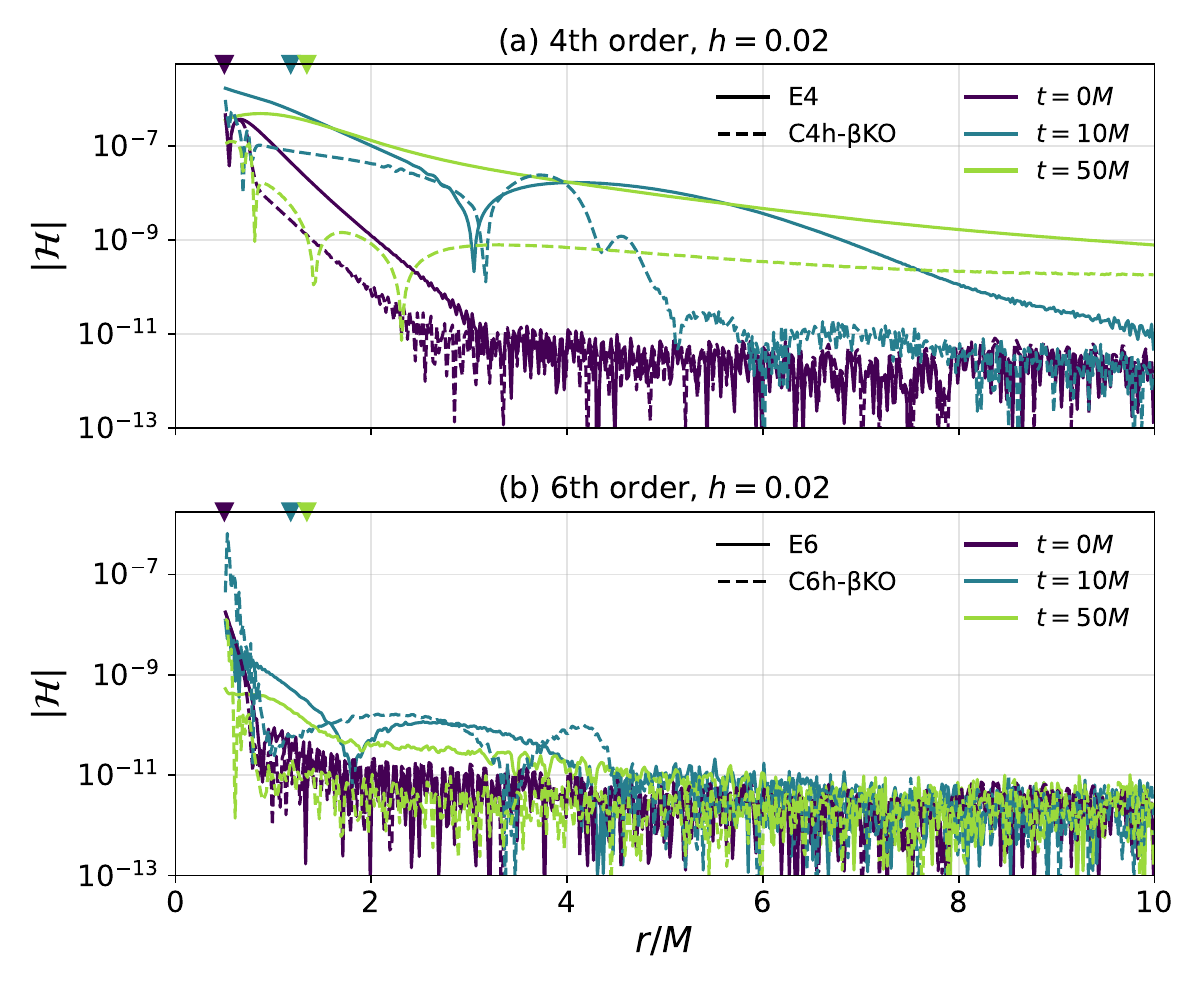}
    \vspace{-.5cm}
    \caption{
    The absolute value of the Hamiltonian constraint, $|\mathcal{H}|$, plotted against $r$ at $t=0$, $10$, and $50M$ ($h=0.02$) for (a) E4 and C4h-$\beta$KO and (b) E6 and C6h-$\beta$KO.  Triangles mark $r_{\rm AH}(t)$ at the given times.  
    }
    \label{fig:puncture_ham_r}
\end{figure}

\subsubsection{Results}

Figure~\ref{fig:puncture_ham_t} shows $\|\mathcal{H}\|_{\rm AH}$ 
as a function of time at $h=0.02$.  
The C4 operators significantly out-perform
the E4 operators, particularly for the
standard configuration with constant dissipation.
The performance of C6h-$\beta$KO is closer to the
explicit operators, but the improvement in
constraint violations is after $t\sim10M$, when
it becomes 2--3 times more accurate than E6.
Without shift-weighted dissipation, C4h and
C6h develop grid-scale noise during the gauge
transient ($t\approx5$--$15M$), and
at $t=50M$ the constraint violation for C6h
is 140 times that of C6h-$\beta$KO.  
This transient is also
observed at other resolutions, and is larger
for coarser resolutions.

Figure~\ref{fig:puncture_conv_G} summarizes the convergence at $t=50M$ 
with the connection constraint 
$\mathcal{G}^r$ (refer to Eq.~\eqref{eq:rf_bssnconstraints}), which contains no second derivatives. 
All runs converge up to the finest resolution, $h=0.01$, at both orders.  
At sixth order, C6h-$\beta$KO is 1.6--4.4$\times$ 
below E6 at every resolution, including $h=0.01$.

Figure~\ref{fig:puncture_conv} shows the convergence of the Hamiltonian constraint.  
Because $\mathcal{H}$ contains second derivatives, its round-off error grows as $h^{-2}$, 
and at the finest resolutions the sixth order runs reach this round-off level.  
We estimate it from the runs at $h=0.01$, where all the sixth order operators agree, 
together with the $h^{-2}$ growth.  This is indicated by the gray band in Fig.~\ref{fig:puncture_conv}(b).  
At fourth order, C4h-$\beta$KO is between 50 and 70 
times more accurate than E4 at every resolution and converges at 
fourth order.  Comparing to the explicit scheme with
shift-weighted dissipation, E4c-$\beta$KO, the 
gain is about a factor of 8, 
so the CFD itself improves the
constraint violation by about an order 
of magnitude.  At sixth order, C6h-$\beta$KO equals E6 at 
$h=0.04$ and is 2 to 3 times more accurate at 
$h=0.03$ and $0.02$. At $h=0.01$ both reach the round-off 
level of $\mathcal{H}$, while $\mathcal{G}^r$ continues to converge 
as can be seen in Fig.~\ref{fig:puncture_conv_G}.

Figure~\ref{fig:puncture_ham_r} shows the spatial profile of the
constraint violations.
The largest violations lie inside and 
just outside the horizon, as expected, and fall off by several orders of 
magnitude by $r=10M$. The error for C4h-$\beta$KO is below that of E4 
at every radius by $t=50M$, and the sixth order runs reach round-off 
beyond $r\approx4M$.  These error profiles show the overall superior 
performance of 6th-order operators for black hole spacetimes.

\subsubsection{Discussion}

These puncture tests show that CFDs can be used in the strong-field
regime of the Einstein equations, provided that two modifications are
made near the puncture.  A hybrid operator with an explicit core
confines the error from differentiating the non-smooth solution at
the puncture, and Kreiss--Oliger dissipation weighted by the shift
suppresses the noise that the hybrids otherwise develop during the
gauge transient.  The shift-weighted dissipation is essential for the
hybrid operators at both fourth and sixth order. For explicit
operators, the shift-weighted dissipation improves the accuracy 
at fourth order, but not at sixth.
With both modifications, the fourth order hybrid is between 50 and 70$\times$ more 
accurate than current explicit practice at every resolution, a factor
of about 7 from centered advection with shift-weighted dissipation and
8--9 from the CFDs themselves.  The sixth order hybrid is as accurate
as E6 at the coarsest resolution and 2--3 times more accurate at
finer ones, until both reach round-off.

The extended domain has no inner boundary and no grid point at the
puncture, as in three-dimensional Cartesian codes, and both
modifications are point-wise or mask-based, so they carry over to three dimensions.  
The spherically symmetric tests are
admittedly limited because
the spacetime is static, with evolution only in the coordinate slicing. 
We can
evaluate constraint violations and stability in numerical tests, 
but there are no other independent measures of the error. 
Binary evolutions in three dimensions, however, are much more complicated.
Many more things can go wrong, and the numerical errors are much harder
to control.  

The most important result of most merger solutions 
is the gravitational waveform.  The waveform amplitude, and particularly
the phase, are notoriously sensitive to errors at all phases of the 
merger simulation. 
Waveform calculations span length scales over a
factor of $10^4$.  This covers a range from the size of the smaller compact object
to the orbital scale,
to the wave extraction zone, and to the outer boundary.  They require
accurate strong-field dynamics near the black holes, as well as
accurate propagation of the radiation from the near zone to the 
wave zone---through regions of continually changing 
resolution---where it is extracted.  
In related work applying CFDs to the binary black hole problem,
Daszuta found that compact operators reduced the phase error of the
dominant $(2,2)$ mode by a factor of two~\cite{Daszuta2024}.
The tests done here, together with the gravitational wave tests of
Sec.~\ref{sec:teukolsky}, also address the binary problem, albeit
examining the strong and weak regimes separately.  
They  show that CFDs improve the strong-field solution, if modestly in the
limits of a static black hole spacetime, and can significantly improve
the wave solutions in the far-field zone.
Together they give confidence that CFDs can significantly advance
gravitational wave science by reducing the computational cost and resource
requirements to compute gravitational waveforms.

\label{sec:experiments} 
 \section{Conclusion}
\label{sec:conclusion}
The compact operators consistently produced smaller errors than explicit
finite difference operators of the same nominal order. In the fourth order
tests, the compact operators frequently achieved errors comparable to those
of the explicit operators evaluated at twice the resolution. They also
produced error levels comparable to sixth order explicit operators in several
of the Maxwell tests. The sixth order compact operators did not always provide
a full factor of two improvement in effective resolution, but they commonly
reduced the error by approximately an order of magnitude relative to their
explicit counterparts.

These improvements were observed in the Maxwell system, Burgers' equation, the nonlinear sigma
model, and evolutions of Teukolsky gravitational wave data using the
BSSN equations. The results therefore indicate that the benefits of the
boundary-closed compact operators are not limited to simple linear systems. In particular,
the operators remained stable and retained their accuracy improvements in
nonlinear and numerical relativity test problems, including, with the modifications discussed below, a black hole puncture. A key factor in these improvements across each of these systems is the careful treatment of the boundary closures for the developed families of CFDs.  

The black hole puncture tests show that CFDs can also be used in the strong-field, nonlinear regime, but not without modification.  Because a CFD couples all points of the grid, it spreads the error from the non-smooth puncture over 25--30 grid points, independent of resolution.  A hybrid operator that switches to explicit stencils within a core of at least six points of the puncture confines this error, and Kreiss--Oliger dissipation proportional to the shift supplies the dissipation that upwinded advection stencils provide in explicit codes.  With these two changes, the fourth order hybrid is 50 to 70$\times$ more accurate than the explicit operators of current practice at every resolution tested, and the sixth order hybrid is up to three times more accurate than its explicit counterpart until both reach round-off.  Both changes are pointwise, and the hybrid matrix stays banded, so they carry over directly to three-dimensional codes.

Compact finite differences require the solution of an implicit matrix system,
but the fixed size leaf nodes used by \dendrogr\ allow these systems to be
solved efficiently using vectorized linear algebra routines. The additional
cost of the compact derivative calculation may therefore be offset by the
ability to obtain a given error at a lower grid resolution. For
three dimensional time dependent simulations, even a modest reduction in the
required resolution could lead to substantial savings in computational cost.

Several next steps suggest themselves at this stage.  Our focus in this work has been exclusively on fourth and sixth order accurate CFDs.  A natural question is how viable eighth order CFDs might be as derived within our current approach.  There are some indications that the stability of higher order CFDs becomes more tenuous~\cite{BradyLivescu2019}.  Of course, this raises the issue of stability itself and efforts to develop compact filters or stabilizers for otherwise unstable CFDs~\cite{Kim2010}.  Indeed, Kreiss-Oliger dissipation can be considered an explicit version of such filtering and how it generalizes to a compact version may allow for the broadening of the class of usable CFDs.  Another fruitful direction may be considering ``combined" or ``coupled" CFDs (CCFDs) in which first and higher order derivatives are simultaneously solved for with high accuracy on yet smaller stencils~\cite{Chu1998ATC}.  
But perhaps the main next step is to apply these CFD operators to fully nonlinear binary black hole
simulations on adaptive meshes. The puncture tests here establish how CFDs can be used near a puncture.  Binary simulations, however, will test the hybrid operators with moving punctures, where the explicit core must follow each puncture across the grid, as well as across refinement boundaries and during long inspiral evolutions. They will also allow direct comparisons of waveform
accuracy and computational cost between compact and explicit finite
difference methods. Overall, the results presented here suggest that compact finite
differences provide a promising route toward more accurate gravitational
waveforms without requiring a corresponding increase in computational
expense.

\begin{acknowledgments}
\label{sec:acknowledgements}
We would like to thank several individuals for their help and contributions to this work.  In particular we would like to thank George Biros, William Black, Milinda Fernando, Jae-Wook Kim, and Hari Sundar for encouragement and useful suggestions.  We thank the Office of Research Computing at Brigham Young University for providing computational resources.  We are grateful as well for support from the College of Computational, Mathematical, and Physical Sciences at Brigham Young University.
This research was supported by NSF grants PHY-2207615 (BYU) and PHY-2207616 (Utah).

\medskip
\noindent\textit{Artificial intelligence assistance.}
The authors acknowledge the limited use of artificial intelligence tools,
including Claude, ChatGPT and Gemini, during the preparation of this manuscript.
These tools were used for spelling and grammar checks, LaTeX editing and
debugging, and improving the clarity and readability of some text. They
were also used to assist with debugging and development
of evolution codes and data analysis scripts. The
authors reviewed and verified all AI-assisted material and take full
responsibility for the scientific content, calculations, code,
interpretations, and conclusions presented in this work.
\end{acknowledgments}

\appendix
\section{Symbolic matrices}
\label{sec:appx:matrices}
Here, we address the form of the matrices in the linear system Eq. (\ref{cfd_linear_system}) and its second derivative counterpart for several families of CFD schemes. The LHS matrix $P$ maintains a banded-diagonal form (pentadiagonal in all schemes presented here) to simplify its inversion in solving the linear system. The RHS matrix $Q$ has a banded-diagonal form on the interior, but the presence of additional parameters in the boundary necessary for maintaining a higher order of accuracy prevent the matrix from taking on a completely banded-diagonal form.

The A family operators for first and second derivatives are chosen to be pentadiagonal on the left side and septadiagonal on the interior of the right side, as in~\cite{WuKim2024}.  The C family operators for first and second derivatives are chosen to be pentadiagonal on both the left and right sides. Since the C family operators have pentadiagonal interior stencils on both sides, they only require two boundary rows on both sides of the grid. The A family operators require three boundary rows on both sides of the grid due to the septadiagonal stencil on the right hand side. The most notable difference in structure between first and second derivatives is that the RHS matrix $Q$ is skew-centrosymmetric for first derivatives, while it is centrosymmetric for second derivatives.

Throughout this section, we define
\begin{equation}
    a_0 = -2 \sum_{j=1}^{m}{a_j},
\end{equation}
where $m = 3$ for the A family operators and $m = 2$ for the C family operators.
\begin{widetext}

\subsection{The A operators:  First derivatives}

\begin{equation}
P = 
\left(
\begin{array}{ccccccccccc}
1 & \beta_{01} & \beta_{02} & 0 & 0 & 0 & 0 & 0 & \cdots & 0 \\
\beta_{10} & 1 & \beta_{12} & \beta_{13} & 0 & 0 & 0 & 0 & \cdots & 0 \\
\beta_{20} & \beta_{21} & 1 & \beta_{23} & \beta_{24} & 0 & 0 & 0 & \cdots & 0 \\
0 & \alpha_2 & \alpha_1 & 1 & \alpha_1 & \alpha_2 & 0 & 0 & \cdots & 0 \\
0 & 0 & \alpha_2 & \alpha_1 & 1 & \alpha_1 & \alpha_2 & 0 & \cdots & 0 \\
\vdots & \ddots & \ddots & \ddots & \ddots & \ddots & \ddots & \ddots & \ddots & \vdots \\
0 & \cdots & 0 & 0 & \alpha_2 & \alpha_1 & 1 & \alpha_1 & \alpha_2 & 0 \\
0 & \cdots & 0 & 0 & 0 & \beta_{24} & \beta_{23} & 1 & \beta_{21} & \beta_{20} \\
0 & \cdots & 0 & 0 & 0 & 0 & \beta_{13} & \beta_{12} & 1 & \beta_{10} \\
0 & \cdots & 0 & 0 & 0 & 0 & 0 & \beta_{02} & \beta_{01} & 1 \\
\end{array}
\right)
\end{equation}

\begin{equation}
Q = 
\left(
\begin{array}{ccccccccccc}
b_{00} & b_{01} & b_{02} & b_{03} & b_{04} & b_{05} & b_{06} & 0 & \cdots & 0 \\
b_{10} & b_{11} & b_{12} & b_{13} & b_{14} & b_{15} & b_{16} & 0 & \cdots & 0 \\
b_{20} & b_{21} & b_{22} & b_{23} & b_{24} & b_{25} & b_{26} & 0 & \cdots & 0 \\
-a_3 & -a_2 & -a_1 & 0 & a_1 & a_2 & a_3 & 0 & \cdots & 0 \\
0 & -a_3 & -a_2 & -a_1 & 0 & a_1 & a_2 & a_3 & \cdots & 0 \\
\vdots & \ddots & \ddots & \ddots & \ddots & \ddots & \ddots & \ddots & \ddots & \vdots \\
0 & \cdots & 0 & -a_3 & -a_2 & -a_1 & 0 & a_1 & a_2 & a_3 \\
0 & \cdots & 0 & -b_{26} & -b_{25} & -b_{24} & -b_{23} & -b_{22} & -b_{21} & -b_{20} \\
0 & \cdots & 0 & -b_{16} & -b_{15} & -b_{14} & -b_{13} & -b_{12} & -b_{11} & -b_{10} \\
0 & \cdots & 0 & -b_{06} & -b_{05} & -b_{04} & -b_{03} & -b_{02} & -b_{01} & -b_{00} \\
\end{array}
\right)
\end{equation}

\subsection{The C operators:  First derivatives}
\begin{equation}
P = 
\left(
\begin{array}{ccccccccccc}
1 & \beta_{01} & \beta_{02} & 0 & 0 & 0 & \cdots & 0 \\
\beta_{10} & 1 & \beta_{12} & \beta_{13} & 0 & 0 & \cdots & 0 \\
\alpha_2 & \alpha_1 & 1 & \alpha_1 & \alpha_2 & 0 & \cdots & 0 \\
0 & \alpha_2 & \alpha_1 & 1 & \alpha_1 & \alpha_2 & \cdots & 0 \\
\vdots & \ddots & \ddots & \ddots & \ddots & \ddots & \ddots & \vdots \\
0 & \cdots & 0 & \alpha_2 & \alpha_1 & 1 & \alpha_1 & \alpha_2 \\
0 & \cdots & 0 & 0 & \beta_{13} & \beta_{12} & 1 & \beta_{10} \\
0 & \cdots & 0 & 0 & 0 & \beta_{02} & \beta_{01} & 1 \\
\end{array}
\right)
\end{equation}

\begin{equation}
Q = 
\left(
\begin{array}{ccccccccccc}
b_{00} & b_{01} & b_{02} & b_{03} & b_{04} & 0 & \cdots & 0 \\
b_{10} & b_{11} & b_{12} & b_{13} & b_{14} & 0 & \cdots & 0 \\
-a_2 & -a_1 & 0 & a_1 & a_2 & 0 & \cdots & 0 \\
0 & -a_2 & -a_1 & 0 & a_1 & a_2 & \cdots & 0 \\
\vdots & \ddots & \ddots & \ddots & \ddots & \ddots & \ddots & \vdots \\
0 & \cdots & 0 & -a_2 & -a_1 & 0 & a_1 & a_2 \\
0 & \cdots & 0 & -b_{14} & -b_{13} & -b_{12} & -b_{11} & -b_{10} \\
0 & \cdots & 0 & -b_{04} & -b_{03} & -b_{02} & -b_{01} & -b_{00} \\
\end{array}
\right)
\end{equation}

\vspace{15pt}  

\subsection{The A operators:  Second derivatives}
\begin{equation}
P = 
\left(
\begin{array}{ccccccccccc}
1 & \beta_{01} & \beta_{02} & 0 & 0 & 0 & 0 & 0 & \cdots & 0 \\
\beta_{10} & 1 & \beta_{12} & \beta_{13} & 0 & 0 & 0 & 0 & \cdots & 0 \\
\beta_{20} & \beta_{21} & 1 & \beta_{23} & \beta_{24} & 0 & 0 & 0 & \cdots & 0 \\
0 & \alpha_2 & \alpha_1 & 1 & \alpha_1 & \alpha_2 & 0 & 0 & \cdots & 0 \\
0 & 0 & \alpha_2 & \alpha_1 & 1 & \alpha_1 & \alpha_2 & 0 & \cdots & 0 \\
\vdots & \ddots & \ddots & \ddots & \ddots & \ddots & \ddots & \ddots & \ddots & \vdots \\
0 & \cdots & 0 & 0 & \alpha_2 & \alpha_1 & 1 & \alpha_1 & \alpha_2 & 0 \\
0 & \cdots & 0 & 0 & 0 & \beta_{24} & \beta_{23} & 1 & \beta_{21} & \beta_{20} \\
0 & \cdots & 0 & 0 & 0 & 0 & \beta_{13} & \beta_{12} & 1 & \beta_{10} \\
0 & \cdots & 0 & 0 & 0 & 0 & 0 & \beta_{02} & \beta_{01} & 1 \\
\end{array}
\right)
\end{equation}

\begin{equation}
Q = 
\left(
\begin{array}{ccccccccccc}
b_{00} & b_{01} & b_{02} & b_{03} & b_{04} & b_{05} & b_{06} & 0 & \cdots & 0 \\
b_{10} & b_{11} & b_{12} & b_{13} & b_{14} & b_{15} & b_{16} & 0 & \cdots & 0 \\
b_{20} & b_{21} & b_{22} & b_{23} & b_{24} & b_{25} & b_{26} & 0 & \cdots & 0 \\
a_3 & a_2 & a_1 & a_0 & a_1 & a_2 & a_3 & 0 & \cdots & 0 \\
0 & a_3 & a_2 & a_1 & a_0 & a_1 & a_2 & a_3 & \cdots & 0 \\
\vdots & \ddots & \ddots & \ddots & \ddots & \ddots & \ddots & \ddots & \ddots & \vdots \\
0 & \cdots & 0 & a_3 & a_2 & a_1 & a_0 & a_1 & a_2 & a_3 \\
0 & \cdots & 0 & b_{26} & b_{25} & b_{24} & b_{23} & b_{22} & b_{21} & b_{20} \\
0 & \cdots & 0 & b_{16} & b_{15} & b_{14} & b_{13} & b_{12} & b_{11} & b_{10} \\
0 & \cdots & 0 & b_{06} & b_{05} & b_{04} & b_{03} & b_{02} & b_{01} & b_{00} \\
\end{array}
\right)
\end{equation}

\vspace{15pt}

\subsection{The C operators:  Second derivatives}
\begin{equation}
P = 
\left(
\begin{array}{ccccccccccc}
1 & \beta_{01} & \beta_{02} & 0 & 0 & 0 & \cdots & 0 \\
\beta_{10} & 1 & \beta_{12} & \beta_{13} & 0 & 0 & \cdots & 0 \\
\alpha_2 & \alpha_1 & 1 & \alpha_1 & \alpha_2 & 0 & \cdots & 0 \\
0 & \alpha_2 & \alpha_1 & 1 & \alpha_1 & \alpha_2 & \cdots & 0 \\
\vdots & \ddots & \ddots & \ddots & \ddots & \ddots & \ddots & \vdots \\
0 & \cdots & 0 & \alpha_2 & \alpha_1 & 1 & \alpha_1 & \alpha_2 \\
0 & \cdots & 0 & 0 & \beta_{13} & \beta_{12} & 1 & \beta_{10} \\
0 & \cdots & 0 & 0 & 0 & \beta_{02} & \beta_{01} & 1 \\
\end{array}
\right)
\end{equation}

\begin{equation}
Q = 
\left(
\begin{array}{ccccccccccc}
b_{00} & b_{01} & b_{02} & b_{03} & b_{04} & 0 & \cdots & 0 \\
b_{10} & b_{11} & b_{12} & b_{13} & b_{14} & 0 & \cdots & 0 \\
a_2 & a_1 & a_0 & a_1 & a_2 & 0 & \cdots & 0 \\
0 & a_2 & a_1 & a_0 & a_1 & a_2 & \cdots & 0 \\
\vdots & \ddots & \ddots & \ddots & \ddots & \ddots & \ddots & \vdots \\
0 & \cdots & 0 & a_2 & a_1 & a_0 & a_1 & a_2 \\
0 & \cdots & 0 & b_{14} & b_{13} & b_{12} & b_{11} & b_{10} \\
0 & \cdots & 0 & b_{04} & b_{03} & b_{02} & b_{01} & b_{00} \\
\end{array}
\right)
\end{equation}

\end{widetext}
\section{Tables of coefficients}
\label{sec:appx:coefficients}
Here, we provide the numerical coefficients of several optimized CFD schemes that were used in this work. Additional CFDs are available upon request and will be included as supplementary material.  They are currently available at https://github.com/dfvankomen/Dendro-5.01/tree/experimental. 

Note that in generating fourth order schemes, two of the interior coefficients are fixed by Taylor constraints, and the rest are optimized by the methods of Sec. (\ref{sec:first_der_int}) and Sec. (\ref{sec:second_der_int}) for first and second derivatives, respectively. The interior coefficients for sixth order schemes are found similarly but require three of the coefficients to be fixed by Taylor constraints, leaving one less coefficient for spectral optimization.

The boundary coefficients are found for first and second derivatives through the procedures described in Sec. (\ref{sec:first_der_bd}) and Sec. (\ref{sec:second_der_bd}), respectively. Different choices of the free parameters $\hat{y}_\ell$ in the boundary optimization lead to different boundary closures for a given interior scheme, and the operators presented here are simply one choice of a boundary closure that we have found successful.

The coefficients of the first-derivative operators are listed in
Tables~I--IV, and those of the second-derivative operators are listed in Tables V--VIII.

\begin{widetext}

\vbox{
\begin{center}
\setlength{\tabcolsep}{3pt}
\begin{tabular}{l r@{.}l @{\hspace{12pt}} l r@{.}l @{\hspace{12pt}} l r@{.}l @{\hspace{12pt}} l r@{.}l}
\toprule
\multicolumn{3}{c}{Interior nodes} & \multicolumn{3}{c}{Node 0} & \multicolumn{3}{c}{Node 1} & \multicolumn{3}{c}{Node 2} \\
\cmidrule(lr){1-3} \cmidrule(lr){4-6} \cmidrule(lr){7-9} \cmidrule(lr){10-12}
 $\alpha_1$ & 0 & 577046020129238 & \multicolumn{3}{c}{---} & $\beta_{10}$ & 0 & 363939605166858 & $\beta_{20}$ & 0 & 010832502509738 \\
 $\alpha_2$ & 0 & 089008368450921 & $\beta_{01}$ & 9 & 820500862970050 & \multicolumn{3}{c}{---} & $\beta_{21}$ & 0 & 238186806866178 \\
 \multicolumn{3}{c}{---} & $\beta_{02}$ & 10 & 282867809058313 & $\beta_{12}$ & $-$6 & 345815042732480 & \multicolumn{3}{c}{---} \\
 \multicolumn{3}{c}{---} & \multicolumn{3}{c}{---} & $\beta_{13}$ & $-$5 & 455121314714797 & $\beta_{23}$ & 1 & 128279076992181 \\
 \multicolumn{3}{c}{---} & \multicolumn{3}{c}{---} & \multicolumn{3}{c}{---} & $\beta_{24}$ & 0 & 288649699198454 \\
 \midrule
 $a_1$ & 0 & 651707844089884 & $b_{00}$ & $-$3 & 734452513805820 & $b_{10}$ & $-$1 & 169012965558053 & $b_{20}$ & $-$0 & 046786865516800 \\
 $a_2$ & 0 & 248158826270359 & $b_{01}$ & $-$10 & 765902315893966 & $b_{11}$ & 2 & 569303708875268 & $b_{21}$ & $-$0 & 510448282160808 \\
 $a_3$ & 0 & 006009630649852 & $b_{02}$ & 11 & 158777481815811 & $b_{12}$ & 7 & 670098232641336 & $b_{22}$ & $-$0 & 770033072247311 \\
 \multicolumn{3}{c}{---} & $b_{03}$ & 3 & 893279579988119 & $b_{13}$ & $-$7 & 815504910269126 & $b_{23}$ & 0 & 622893361976584 \\
 \multicolumn{3}{c}{---} & $b_{04}$ & $-$0 & 638983973815703 & $b_{14}$ & $-$1 & 385429162739448 & $b_{24}$ & 0 & 672712515935698 \\
 \multicolumn{3}{c}{---} & $b_{05}$ & 0 & 095877273974209 & $b_{15}$ & 0 & 141536126951696 & $b_{25}$ & 0 & 033041689527406 \\
 \multicolumn{3}{c}{---} & $b_{06}$ & $-$0 & 008595531676509 & $b_{16}$ & $-$0 & 010991029895684 & $b_{26}$ & $-$0 & 001379347514431 \\
\bottomrule
\end{tabular}
\end{center} 

\noindent {\small TABLE I.  Coefficients for the first derivative A4 operator with $r = 0.85$ and $\zeta = 8$. Dashes indicate entries absent from the stencil, and the boundary normalization $\beta_{\ell\ell} = 1$ is omitted.}
}

\vfil

\vbox{
\begin{center}
\setlength{\tabcolsep}{3pt}
\begin{tabular}{l r@{.}l @{\hspace{12pt}} l r@{.}l @{\hspace{12pt}} l r@{.}l @{\hspace{12pt}} l r@{.}l}
\toprule
\multicolumn{3}{c}{Interior nodes} & \multicolumn{3}{c}{Node 0} & \multicolumn{3}{c}{Node 1} & \multicolumn{3}{c}{Node 2} \\
\cmidrule(lr){1-3} \cmidrule(lr){4-6} \cmidrule(lr){7-9} \cmidrule(lr){10-12}
 $\alpha_1$ & 0 & 540617285466742 & \multicolumn{3}{c}{---} & $\beta_{10}$ & 0 & 090429191604611 & $\beta_{20}$ & 0 & 016010598975206 \\
 $\alpha_2$ & 0 & 067880165635939 & $\beta_{01}$ & 9 & 962102444245476 & \multicolumn{3}{c}{---} & $\beta_{21}$ & 0 & 317247092258112 \\
 \multicolumn{3}{c}{---} & $\beta_{02}$ & 11 & 411433814977729 & $\beta_{12}$ & 1 & 416370503547988 & \multicolumn{3}{c}{---} \\
 \multicolumn{3}{c}{---} & \multicolumn{3}{c}{---} & $\beta_{13}$ & 0 & 252739912724219 & $\beta_{23}$ & 0 & 771663694357348 \\
 \multicolumn{3}{c}{---} & \multicolumn{3}{c}{---} & \multicolumn{3}{c}{---} & $\beta_{24}$ & 0 & 133286140564755 \\
 \midrule
 $a_1$ & 0 & 681917831062329 & $b_{00}$ & $-$3 & 729969280213450 & $b_{10}$ & $-$0 & 345218167858421 & $b_{20}$ & $-$0 & 069406775428812 \\
 $a_2$ & 0 & 208472056739400 & $b_{01}$ & $-$11 & 349271662861987 & $b_{11}$ & $-$1 & 269395398216239 & $b_{21}$ & $-$0 & 613092105801682 \\
 $a_3$ & 0 & 003211835520517 & $b_{02}$ & 10 & 748586385182973 & $b_{12}$ & 0 & 806010001352573 & $b_{22}$ & $-$0 & 422399795487770 \\
 \multicolumn{3}{c}{---} & $b_{03}$ & 5 & 278407679613040 & $b_{13}$ & 0 & 824688615428068 & $b_{23}$ & 0 & 733610651984882 \\
 \multicolumn{3}{c}{---} & $b_{04}$ & $-$1 & 153964870568922 & $b_{14}$ & $-$0 & 024406452414811 & $b_{24}$ & 0 & 360830850155511 \\
 \multicolumn{3}{c}{---} & $b_{05}$ & 0 & 230998897587554 & $b_{15}$ & 0 & 009453443489961 & $b_{25}$ & 0 & 010799181111352 \\
 \multicolumn{3}{c}{---} & $b_{06}$ & $-$0 & 024787148773197 & $b_{16}$ & $-$0 & 001132041781164 & $b_{26}$ & $-$0 & 000342006533467 \\
\bottomrule
\end{tabular}
\end{center}

\noindent {\small TABLE II. Coefficients for the first derivative A6 operator with $r = 0.70$ and $\zeta = 8$. Dashes indicate entries absent from the stencil, and the boundary normalization $\beta_{\ell\ell} = 1$ is omitted.}
}

\vfil

\vbox{
\begin{center}
\setlength{\tabcolsep}{3pt}
\begin{tabular}{l r@{.}l @{\hspace{12pt}} l r@{.}l @{\hspace{12pt}} l r@{.}l}
\toprule
\multicolumn{3}{c}{Interior nodes} & \multicolumn{3}{c}{Node 0} & \multicolumn{3}{c}{Node 1} \\
\cmidrule(lr){1-3} \cmidrule(lr){4-6} \cmidrule(lr){7-9}
 $\alpha_1$ & 0 & 536293088894328 & \multicolumn{3}{c}{---} & $\beta_{10}$ & 0 & 048140712200938 \\
 $\alpha_2$ & 0 & 058316965201791 & $\beta_{01}$ & 5 & 887245740617931 & \multicolumn{3}{c}{---} \\
 \multicolumn{3}{c}{---} & $\beta_{02}$ & 3 & 474040160620668 & $\beta_{12}$ & 1 & 771375615989656 \\
 \multicolumn{3}{c}{---} & \multicolumn{3}{c}{---} & $\beta_{13}$ & 0 & 457084096179427 \\
 \midrule
 $a_1$ & 0 & 689919122426667 & $b_{00}$ & $-$3 & 265641421769470 & $b_{10}$ & $-$0 & 240768857101101 \\
 $a_2$ & 0 & 202345465834726 & $b_{01}$ & $-$3 & 222064890928744 & $b_{11}$ & $-$1 & 593145513766301 \\
 \multicolumn{3}{c}{---} & $b_{02}$ & 5 & 830868610926915 & $b_{12}$ & 0 & 669951719128067 \\
 \multicolumn{3}{c}{---} & $b_{03}$ & 0 & 705737236771541 & $b_{13}$ & 1 & 126008107077200 \\
 \multicolumn{3}{c}{---} & $b_{04}$ & $-$0 & 048899535000228 & $b_{14}$ & 0 & 037954544662153 \\
\bottomrule
\end{tabular}
\end{center}

\noindent {\small TABLE III. Coefficients for the first derivative C4 operator with $r = 0.85$ and $\zeta = 6$. Dashes indicate entries absent from the stencil, and the boundary normalization $\beta_{\ell\ell} = 1$ is omitted.}
}

\vfil

\vbox{
\begin{center}
\setlength{\tabcolsep}{3pt}
\begin{tabular}{l r@{.}l @{\hspace{12pt}} l r@{.}l @{\hspace{12pt}} l r@{.}l}
\toprule
\multicolumn{3}{c}{Interior nodes} & \multicolumn{3}{c}{Node 0} & \multicolumn{3}{c}{Node 1} \\
\cmidrule(lr){1-3} \cmidrule(lr){4-6} \cmidrule(lr){7-9}
 $\alpha_1$ & 0 & 496347737001743 & \multicolumn{3}{c}{---} & $\beta_{10}$ & 0 & 161230506685449 \\
 $\alpha_2$ & 0 & 040753600917102 & $\beta_{01}$ & $-$1 & 231044150167879 & \multicolumn{3}{c}{---} \\
 \multicolumn{3}{c}{---} & $\beta_{02}$ & $-$7 & 846566219762000 & $\beta_{12}$ & 0 & 474149303585844 \\
 \multicolumn{3}{c}{---} & \multicolumn{3}{c}{---} & $\beta_{13}$ & $-$0 & 038978437534431 \\
 \midrule
 $a_1$ & 0 & 723439643221641 & $b_{00}$ & $-$2 & 429452817307832 & $b_{10}$ & $-$0 & 543136243834623 \\
 $a_2$ & 0 & 156830847348602 & $b_{01}$ & 10 & 256914293538290 & $b_{11}$ & $-$0 & 524000061082533 \\
 \multicolumn{3}{c}{---} & $b_{02}$ & $-$4 & 846566242840590 & $b_{12}$ & 1 & 074776136245368 \\
 \multicolumn{3}{c}{---} & $b_{03}$ & $-$3 & 282188754146896 & $b_{13}$ & $-$0 & 001408486640869 \\
 \multicolumn{3}{c}{---} & $b_{04}$ & 0 & 301293506989430 & $b_{14}$ & $-$0 & 006231344687110 \\
\bottomrule
\end{tabular}
\end{center}

\noindent {\small TABLE IV. Coefficients for the first derivative C6 operator with $r = 0.85$ and $\zeta = 6$. Dashes indicate entries absent from the stencil, and the boundary normalization $\beta_{\ell\ell} = 1$ is omitted.}
}

\vfil

\vbox{
\begin{center}
\setlength{\tabcolsep}{3pt}
\begin{tabular}{l r@{.}l @{\hspace{12pt}} l r@{.}l @{\hspace{12pt}} l r@{.}l @{\hspace{12pt}} l r@{.}l}
\toprule
\multicolumn{3}{c}{Interior nodes} & \multicolumn{3}{c}{Node 0} & \multicolumn{3}{c}{Node 1} & \multicolumn{3}{c}{Node 2} \\
\cmidrule(lr){1-3} \cmidrule(lr){4-6} \cmidrule(lr){7-9} \cmidrule(lr){10-12}
 $\alpha_1$ & 0 & 491759329411652 & \multicolumn{3}{c}{---} & $\beta_{10}$ & 0 & 053356389606601 & $\beta_{20}$ & 0 & 014595876680905 \\
 $\alpha_2$ & 0 & 052107304747970 & $\beta_{01}$ & 12 & 591315362048217 & \multicolumn{3}{c}{---} & $\beta_{21}$ & 0 & 325183672451359 \\
 \multicolumn{3}{c}{---} & $\beta_{02}$ & 15 & 084784378502926 & $\beta_{12}$ & 2 & 354755322703094 & \multicolumn{3}{c}{---} \\
 \multicolumn{3}{c}{---} & \multicolumn{3}{c}{---} & $\beta_{13}$ & 0 & 691692701050310 & $\beta_{23}$ & 0 & 635313262540460 \\
 \multicolumn{3}{c}{---} & \multicolumn{3}{c}{---} & \multicolumn{3}{c}{---} & $\beta_{24}$ & 0 & 096035125180862 \\
 \midrule
 $a_1$ & 0 & 245609692247672 & $b_{00}$ & 12 & 874331545332872 & $b_{10}$ & 0 & 836972934846871 & $b_{20}$ & 0 & 248763237853617 \\
 $a_2$ & 0 & 421122964802472 & $b_{01}$ & $-$7 & 791236348900909 & $b_{11}$ & 1 & 148595867621256 & $b_{21}$ & 0 & 648343380607949 \\
 $a_3$ & 0 & 017514635206854 & $b_{02}$ & $-$25 & 746221106082196 & $b_{12}$ & $-$4 & 349701163379025 & $b_{22}$ & $-$1 & 413385401524118 \\
 \multicolumn{3}{c}{---} & $b_{03}$ & 24 & 030231590355000 & $b_{13}$ & 1 & 887820598513551 & $b_{23}$ & $-$0 & 064781233583626 \\
 \multicolumn{3}{c}{---} & $b_{04}$ & $-$4 & 139878085038264 & $b_{14}$ & 0 & 493996899024063 & $b_{24}$ & 0 & 530901672865382 \\
 \multicolumn{3}{c}{---} & $b_{05}$ & 0 & 884138295826331 & $b_{15}$ & $-$0 & 017467887367104 & $b_{25}$ & 0 & 051785630955102 \\
 \multicolumn{3}{c}{---} & $b_{06}$ & $-$0 & 111365891498172 & $b_{16}$ & $-$0 & 000217249287663 & $b_{26}$ & $-$0 & 001627287174316 \\
\bottomrule
\end{tabular}
\end{center}

\noindent{\small TABLE V. Coefficients for the second derivative A4 operator with $r = 0.85$ and $\zeta = 9$. Dashes indicate entries absent from the stencil, and the boundary normalization $\beta_{\ell\ell} = 1$ is omitted.}
}

\vfil

\vbox{
\begin{center}
\setlength{\tabcolsep}{3pt}
\begin{tabular}{l r@{.}l @{\hspace{12pt}} l r@{.}l @{\hspace{12pt}} l r@{.}l @{\hspace{12pt}} l r@{.}l}
\toprule
\multicolumn{3}{c}{Interior nodes} & \multicolumn{3}{c}{Node 0} & \multicolumn{3}{c}{Node 1} & \multicolumn{3}{c}{Node 2} \\
\cmidrule(lr){1-3} \cmidrule(lr){4-6} \cmidrule(lr){7-9} \cmidrule(lr){10-12}
 $\alpha_1$ & 0 & 421441939860056 & \multicolumn{3}{c}{---} & $\beta_{10}$ & 0 & 038922912375088 & $\beta_{20}$ & 0 & 011128970535301 \\
 $\alpha_2$ & 0 & 033572380827797 & $\beta_{01}$ & 18 & 920308890334717 & \multicolumn{3}{c}{---} & $\beta_{21}$ & 0 & 285851315697724 \\
 \multicolumn{3}{c}{---} & $\beta_{02}$ & 41 & 061698897191455 & $\beta_{12}$ & 3 & 047856520339225 & \multicolumn{3}{c}{---} \\
 \multicolumn{3}{c}{---} & \multicolumn{3}{c}{---} & $\beta_{13}$ & 0 & 909898320360794 & $\beta_{23}$ & 0 & 762929527925996 \\
 \multicolumn{3}{c}{---} & \multicolumn{3}{c}{---} & \multicolumn{3}{c}{---} & $\beta_{24}$ & 0 & 128942907386487 \\
 \midrule
 $a_1$ & 0 & 451038492831484 & $b_{00}$ & 15 & 946001292219606 & $b_{10}$ & 0 & 726683704023814 & $b_{20}$ & 0 & 205456106643763 \\
 $a_2$ & 0 & 345658613583728 & $b_{01}$ & 19 & 159899679593043 & $b_{11}$ & 2 & 230208169065466 & $b_{21}$ & 0 & 716541715184638 \\
 $a_3$ & 0 & 008483966023257 & $b_{02}$ & $-$93 & 364401692720760 & $b_{12}$ & $-$6 & 024989213300739 & $b_{22}$ & $-$1 & 257627441576375 \\
 \multicolumn{3}{c}{---} & $b_{03}$ & 66 & 804916432761370 & $b_{13}$ & 2 & 422181845704929 & $b_{23}$ & $-$0 & 390177439710213 \\
 \multicolumn{3}{c}{---} & $b_{04}$ & $-$10 & 035347499808632 & $b_{14}$ & 0 & 677730244764552 & $b_{24}$ & 0 & 657890938631592 \\
 \multicolumn{3}{c}{---} & $b_{05}$ & 1 & 638046333230389 & $b_{15}$ & $-$0 & 033192242905466 & $b_{25}$ & 0 & 069814992387183 \\
 \multicolumn{3}{c}{---} & $b_{06}$ & $-$0 & 149114543190944 & $b_{16}$ & 0 & 001377492649234 & $b_{26}$ & $-$0 & 001898871560592 \\
\bottomrule
\end{tabular}
\end{center}

\noindent {\small TABLE VI. Coefficients for the second derivative A6 operator with $r = 0.65$ and $\zeta = 9$. Dashes indicate entries absent from the stencil, and the boundary normalization $\beta_{\ell\ell} = 1$ is omitted.}
}

\vfil

\vbox{
\begin{center}

\setlength{\tabcolsep}{3pt}
\begin{tabular}{l r@{.}l @{\hspace{12pt}} l r@{.}l @{\hspace{12pt}} l r@{.}l}
\toprule
\multicolumn{3}{c}{Interior nodes} & \multicolumn{3}{c}{Node 0} & \multicolumn{3}{c}{Node 1} \\
\cmidrule(lr){1-3} \cmidrule(lr){4-6} \cmidrule(lr){7-9}
 $\alpha_1$ & 0 & 397555820664099 & \multicolumn{3}{c}{---} & $\beta_{10}$ & 0 & 071076188333291 \\
 $\alpha_2$ & 0 & 021185375111256 & $\beta_{01}$ & 8 & 684466815062526 & \multicolumn{3}{c}{---} \\
 \multicolumn{3}{c}{---} & $\beta_{02}$ & 5 & 233449438581340 & $\beta_{12}$ & 2 & 088038416782180 \\
 \multicolumn{3}{c}{---} & \multicolumn{3}{c}{---} & $\beta_{13}$ & 0 & 362113017673258 \\
 \midrule
 $a_1$ & 0 & 520787237631124 & $b_{00}$ & 10 & 441307127258520 & $b_{10}$ & 0 & 919792929767469 \\
 $a_2$ & 0 & 329173788479896 & $b_{01}$ & $-$16 & 162845440315607 & $b_{11}$ & 0 & 622095262712131 \\
 \multicolumn{3}{c}{---} & $b_{02}$ & 0 & 758609811076265 & $b_{12}$ & $-$3 & 863815743952570 \\
 \multicolumn{3}{c}{---} & $b_{03}$ & 5 & 206088189802421 & $b_{13}$ & 2 & 182173980698801 \\
 \multicolumn{3}{c}{---} & $b_{04}$ & $-$0 & 243159687804645 & $b_{14}$ & 0 & 139753570774153 \\
\bottomrule
\end{tabular}
\end{center}

\noindent{\small TABLE VII. Coefficients for the second derivative C4 operator with $r = 0.85$ and $\zeta = 5$. Dashes indicate entries absent from the stencil, and the boundary normalization $\beta_{\ell\ell} = 1$ is omitted.}
}

\vfil

\vbox{
\begin{center}
\setlength{\tabcolsep}{3pt}
\begin{tabular}{l r@{.}l @{\hspace{12pt}} l r@{.}l @{\hspace{12pt}} l r@{.}l}
\toprule
\multicolumn{3}{c}{Interior nodes} & \multicolumn{3}{c}{Node 0} & \multicolumn{3}{c}{Node 1} \\
\cmidrule(lr){1-3} \cmidrule(lr){4-6} \cmidrule(lr){7-9}
 $\alpha_1$ & 0 & 355275366852167 & \multicolumn{3}{c}{---} & $\beta_{10}$ & $-$2 & 950208127212412 \\
 $\alpha_2$ & 0 & 015387330930434 & $\beta_{01}$ & 9 & 999999999978664 & \multicolumn{3}{c}{---} \\
 \multicolumn{3}{c}{---} & $\beta_{02}$ & 5 & 499999999880623 & $\beta_{12}$ & 170 & 752403854933600 \\
 \multicolumn{3}{c}{---} & \multicolumn{3}{c}{---} & $\beta_{13}$ & 30 & 502081272124034 \\
 \midrule
 $a_1$ & 0 & 654468431791322 & $b_{00}$ & 11 & 625000000000858 & $b_{10}$ & $-$24 & 459314131624570 \\
 $a_2$ & 0 & 271714240943470 & $b_{01}$ & $-$18 & 000000000182425 & $b_{11}$ & 261 & 739035999794200 \\
 \multicolumn{3}{c}{---} & $b_{02}$ & 0 & 750000000272768 & $b_{12}$ & $-$439 & 156946209790140 \\
 \multicolumn{3}{c}{---} & $b_{03}$ & 6 & 000000000056858 & $b_{13}$ & 190 & 934040946695940 \\
 \multicolumn{3}{c}{---} & $b_{04}$ & $-$0 & 375000000007331 & $b_{14}$ & 10 & 943183394924528 \\
\bottomrule
\end{tabular}
\end{center}

\noindent {\small TABLE VIII. Coefficients for the second derivative C6 operator with $r = 0.85$ and $\zeta = 6$. Dashes indicate entries absent from the stencil, and the boundary normalization $\beta_{\ell\ell} = 1$ is omitted.}
}

\end{widetext}

\section{Single black hole in spherical coordinates}
\label{sec:appx:1D_BSSN}

\subsection{Equations}
\label{sec:appx:puncture_eqs}

We write the BSSN equations in reference-metric
form~\cite{Brown2009,Montero2012,Baumgarte2013}, reduced to spherical
symmetry, with the flat metric in spherical coordinates,
$\hat\gamma_{ij}=\mathrm{diag}(1,r^2,r^2\sin^2\theta)$, as the
reference metric.  The spatial metric and the trace-free extrinsic
curvature are

\begin{align}
\gamma_{ij} & = \chi^{-1}\bar\gamma_{ij}, \nonumber \\ 
\bar\gamma_{ij} & = \mathrm{diag}\left(a,\; b\,r^2,\; b\,r^2\sin^2\theta\right),
\nonumber\\
\bar A^i{}_j & = \mathrm{diag}\left(A_a,\; -\tfrac12A_a,\; -\tfrac12A_a\right),
\end{align}
with $a = 1+h_a$ and $b = 1+h_b$.  The evolved variables are 
$\delta\chi=1-\chi$, $h_a$, $h_b$, $A_a$, the trace $K$ of the 
extrinsic curvature, the radial conformal connection vector 
$\bar\Lambda^r$, and the gauge variables $\alpha$, $\beta^r$, 
and $B^r$.  Apart from the lapse, all of them vanish in flat space, 
and none grows with $r$.  

With the auxiliary quantities
\begin{align}
L & = \frac{a'}{2a}+\frac{b'}{b}, \\
\bar D_k\beta^k & = {\beta^r}'+\frac{2\beta^r}{r}+\beta^r L,
\\
\Delta^r & = \frac{a'}{2a^2}-\frac{b'}{ab}+\frac{2(h_a-h_b)}{ab\,r},
\\
P(f) & = f''-\frac{f'}{r}-f'\left(\frac{a'}{2a}+\frac{b'}{2b}\right),
\\
D^2\alpha & = \frac{\chi}{a}\left(\alpha''-\frac{a'\alpha'}{2a}+\frac{b'\alpha'}{b}+\frac{2\alpha'}{r}\right)
-\frac{\chi'\alpha'}{2a},
\end{align}
where primes denote $\partial_r$, and with the Lagrangian choice $\partial_t\ln\det\bar\gamma=0$, the evolution equations are

\begin{widetext}
\begin{subequations}
\label{eq:rfbssn}
\begin{align}
\partial_t h_a & = \beta^r h_a' + \frac43 a\left({\beta^r}'-\frac{\beta^r}{r}\right) - \frac23 a\beta^r L - 2\alpha a A_a , \\
\partial_t h_b & = \beta^r h_b' - \frac23 b\left({\beta^r}'-\frac{\beta^r}{r}\right) - \frac23 b\beta^r L + \alpha b A_a ,
\\
\partial_t \chi & = \beta^r\chi' + \frac23\chi\left(\alpha K - \bar D_k\beta^k\right), \\
\partial_t K & = \beta^r K' - D^2\alpha + \alpha\left(\frac32 A_a^2 + \frac13 K^2\right), \\
\partial_t A_a & = \beta^r A_a' + \alpha K A_a + \frac23\left[\frac{\alpha}{2a}P(\chi) - \frac{\alpha\chi'^2}{4a\chi} - \frac{\alpha'\chi'}{a} - \frac{\chi}{a}P(\alpha) + \alpha\chi\left(\bar\Lambda^{r\prime}-\frac{\bar\Lambda^r}{r}+\mathcal{R}\right)\right], \\
\partial_t\bar\Lambda^r & = \beta^r\bar\Lambda^{r\prime} - \Delta^r\beta^{r\prime} + \frac{\beta^{r\prime\prime}}{a} + \frac{2}{b\,r}\left(\beta^{r\prime}-\frac{\beta^r}{r}\right) + \frac23\Delta^r\bar D_k\beta^k + \frac{1}{3a}\,\partial_r\!\left(\bar D_k\beta^k\right)
\nonumber \\
&\quad - \frac{2A_a}{a}\left(\alpha' + \frac{3\alpha\chi'}{2\chi}\right) + \alpha A_a\left(\frac{a'}{a^2}+\frac{b'}{ab}-\frac{2(h_a-h_b)}{ab\,r}\right) - \frac{4\alpha K'}{3a}, 
\end{align}
\end{subequations}

where $\partial_t\delta\chi=-\partial_t\chi$, and
\begin{equation}
\mathcal{R} = \frac{b''}{2ab}-\frac{b'^2}{2ab^2}-\frac{a''}{2a^2}-\frac{3a'b'}{4a^2b}+\frac{a'^2}{a^3}
+\frac1r\left(\frac{2b'}{b^2}-\frac{b'}{ab}-\frac{a'}{a^2}\right)+\frac{3(h_a-h_b)}{ab\,r^2}
\end{equation}
\end{widetext}
\noindent is the part of $\bar R^r{}_r-\bar R^\theta{}_\theta$ that
does not contain $\bar\Lambda^r$.  The $1/r$ factors appear only
in combinations that are regular for smooth data, e.g.\
$\beta^{r\prime} -\beta^r/r=O(r^2)$ for the odd $\beta^r$ and $(h_a-h_b)/r^2=O(1)$.

The gauge is the moving-puncture gauge~\cite{Campanelli2006,Baker2006}, namely 
1+log slicing and the Gamma-driver shift~\cite{Alcubierre2003} in
\begin{align}
\partial_t\alpha &= \beta^r\alpha' - 2\alpha K,\\
\partial_t\beta^r &= \beta^r\beta^{r\prime} + \frac{3}{4}B^r,
\nonumber\\
\partial_t B^r &= \beta^r{B^r}' + \partial_t\bar\Lambda^r - \beta^r\bar\Lambda^{r\prime} - \eta B^r,
\end{align}
with $\eta = 2/M$.  With this driver the slice settles to a stationary trumpet~\cite{Hannam2007}.  The Hamiltonian, momentum, and connection constraints are
\begin{align}
\mathcal{H} &= \chi\bar R + \frac{2}{a}\left(\chi''-\frac{a'\chi'}{2a}+\frac{b'\chi'}{b}+\frac{2\chi'}{r}\right)\nonumber\\
            & \qquad\quad - \frac{5\chi'^2}{2a\chi} - \frac32A_a^2 + \frac23K^2,
\\
\mathcal{M}_r &= A_a' + \frac{3A_a}{r} + \frac{3A_ab'}{2b} - \frac{3A_a\chi'}{2\chi} - \frac23K',
\\
\mathcal{G}^r &= \bar\Lambda^r - \Delta^r , \label{eq:rf_bssnconstraints}
\end{align}
where
\begin{equation}
\bar R = -\frac{2b''}{ab}+\frac{b'^2}{2ab^2}+\frac{a'b'}{a^2b}-\frac{6b'}{ab\,r}+\frac{2a'}{a^2r}+\frac{2(h_a-h_b)}{ab\,r^2}.
\end{equation}
\noindent All three constraints vanish for exact solutions of the 
Einstein equations.  In $\mathcal{H}$ the flat-space parts cancel analytically, and the only $1/r^2$ term multiplies $h_a-h_b$.  
After each Runge--Kutta stage we enforce $ab^2=1$, 
the Lagrangian condition on the determinant.


\subsection{Initial data and extended domain}
\label{sec:appx:puncture_id}

The initial data are the Schwarzschild puncture of mass $M=1$ in 
isotropic coordinates with a pre-collapsed lapse,
\begin{gather}
\chi = \psi^{-4},\quad \alpha = \psi^{-2},\quad \psi = 1 + \frac{M}{2|r|},
\nonumber\\
h_a=h_b=A_a=K=\bar\Lambda^r=\beta^r=B^r=0 .
\end{gather}

Following Ref.~\cite{Brown2008}, we evolve on $r\in[-120M,120M]$.
The scalars ($\chi$, $h_a$, $h_b$, $A_a$, $K$, $\alpha$) are continued
to $r<0$ as even functions and the vector components ($\beta^r$,
$B^r$, $\bar\Lambda^r$) as odd functions.  The grid is cell-centered,
so no point lies at $r=0$, and $1/r$ is finite at every grid point.
The puncture is an interior point of the grid, and the boundary closures
of the CFDs act only at $r=\pm120M$. 
We impose Sommerfeld conditions at outer boundaries.  As $\chi$ and $\alpha$
are the only two fields that do not vanish as $r\to\infty$, we apply the 
Sommerfeld condition to $\chi-1$ and $\alpha-1$.



\subsection{Dissipation}
\label{sec:appx:puncture_ko}

Kreiss--Oliger dissipation~\cite{KreissOliger1973} of order $2p$ is added to the right-hand side of every evolution equation,
\begin{equation}
\label{eq:ko}
\partial_t u \;\to\; \partial_t u + (-1)^{p+1}\frac{\sigma}{2^{2p}}\,h^{2p-1}\left(D_+D_-\right)^p u ,
\end{equation}
with $p=3$ (KO6) for the fourth order operators and $p=4$ (KO8) for the sixth order operators.  At the grid scale ($kh=\pi$) the damping rate is $\sigma/h$.

The explicit runs use upwinded or shifted stencils for the advection terms, 
$\beta\,\partial u$, shifted one point upwind.  Chirvasa and
Husa~\cite{Chirvasa2010} have shown that for the linear shifted wave equation this upwinded stencil is equivalent to a wider centered stencil plus
Kreiss--Oliger dissipation with strength proportional to $|\beta|$.  Further, they established that dissipation of this size is the minimum needed for stability for some off-centered stencils.  In our notation, an upwinded derivative
operator found within advection terms of the form, $\beta D_{\rm up}$, 
can be written in terms of a centered
operator, $D_{\rm c}$, as
\begin{align}
\label{eq:lopsided}
\beta D_{\rm up}u ={}& \beta\left[D_{\rm c} + (-1)^{p+1}\frac{h^{2p-2}}{\kappa_p}\left(D_+D_-\right)^{p-1}D_0\right]u
\nonumber\\
&+ (-1)^{p+1}\frac{c_p|\beta|}{2^{2p}}\,h^{2p-1}\left(D_+D_-\right)^p u,
\end{align}
with parameters $p=3$ (fourth order) or $p=4$ (sixth order), $\kappa_3=12$,
$\kappa_4=60$, and $c_p = 2^{2p-1}/\kappa_p$, i.e., $c_3=8/3$ and
$c_4=32/15$. 
Note that the first term in the above expression is a wider centered first derivative of
the same order while the second term is exactly the Kreiss--Oliger
piece from Eq.~\ref{eq:ko} with $\sigma=c_p|\beta|$.  
Using explicit upwinded derivatives for the advective
terms in the Einstein equations, therefore, gives an effective total 
Kreiss--Oliger dissipation  coefficient of $\sigma_0+c_p|\beta|$.

In our puncture evolutions with centered derivatives for the advective terms
and shift-weigthed  dissipation, 
(C4h-$\beta$KO, C6h-$\beta$KO, E4c-$\beta$KO, E6c-$\beta$KO),
we use the modified Kreiss-Oliger coefficient of Eq.~\ref{eq:betako},
$\sigma(r,t) = \sigma_0+c_p|\beta^r(r,t)|$,
for the Kreiss-Oliger dissipation in Eq.~\ref{eq:ko}.
This dissipation is added to every evolved variable, with 
$\beta^r$ taken from the same Runge--Kutta stage.

\subsection{Linear stability of hybrid operators}
\label{sec:appx:puncture_hybrid}

We used a model problem and a linearized stability test to 
investigate the noise observed in test runs of the hybrid
CFD operators with constant Kreiss--Oliger parameter
$\sigma_0$. We computed the eigenvalues of the semi-discrete operator
$\beta(r)D_1$, with $\beta(r)$ the shift of an evolution at $t=50M$,
on $|r|<20M$.  Without dissipation the centered hybrids have growing
modes with $\Re(\lambda) = 0.02$--$0.2/M$.
They are mostly grid-scale modes that sit in the transition
region next to the apparent horizon ($|r|\approx1.2$--$1.9M$),
and grow 10--80$\times$ faster than the modes of the plain CFDs,
and about 100 times faster than those of the
centered explicit operators.  Wider transitions make matters worse while the particular 
blend profile ($\tanh$, cubic, linear) barely makes a difference.  Kreiss--Oliger
dissipation with any $\sigma_0\ge 0.005$ removes the growing modes in  
this scalar model.  So the model helps identify where the noise forms
but provides little information on how much dissipation the full nonlinear system needs.

\bibliography{references}  

@article{Knapp:2002fm,
  author        = {Knapp, A. M. and Walker, E. J. and Baumgarte, T. W.},
  title         = {Illustrating stability properties of numerical relativity in electrodynamics},
  journal       = {Phys. Rev. D},
  volume        = {65},
  pages         = {064031},
  year          = {2002},
  doi           = {10.1103/PhysRevD.65.064031},
  eprint        = {gr-qc/0201051},
  archivePrefix = {arXiv},
  primaryClass  = {gr-qc}
}

@book{Baumgarte2010,
  author    = {Baumgarte, Thomas W. and Shapiro, Stuart L.},
  title     = {Numerical Relativity: Solving Einstein's Equations on the Computer},
  publisher = {Cambridge University Press},
  address   = {Cambridge, UK},
  year      = {2010},
  doi       = {10.1017/CBO9781139193344}
}

@article{Abbott2016b,
  author        = {Abbott, B. P. and others},
  title         = {Observation of Gravitational Waves from a Binary Black Hole Merger},
  journal       = {Phys. Rev. Lett.},
  volume        = {116},
  pages         = {061102},
  year          = {2016},
  doi           = {10.1103/PhysRevLett.116.061102},
  eprint        = {1602.03837},
  archivePrefix = {arXiv},
  primaryClass  = {gr-qc}
}

@article{GWTC1,
  author        = {Abbott, B. P. and others},
  title         = {{GWTC-1}: A Gravitational-Wave Transient Catalog of Compact Binary Mergers Observed by {LIGO} and {Virgo} during the First and Second Observing Runs},
  journal       = {Phys. Rev. X},
  volume        = {9},
  pages         = {031040},
  year          = {2019},
  doi           = {10.1103/PhysRevX.9.031040},
  eprint        = {1811.12907},
  archivePrefix = {arXiv},
  primaryClass  = {gr-qc}
}

@article{GWTC2,
  author        = {Abbott, R. and others},
  title         = {{GWTC-2}: Compact Binary Coalescences Observed by {LIGO} and {Virgo} during the First Half of the Third Observing Run},
  journal       = {Phys. Rev. X},
  volume        = {11},
  pages         = {021053},
  year          = {2021},
  doi           = {10.1103/PhysRevX.11.021053},
  eprint        = {2010.14527},
  archivePrefix = {arXiv},
  primaryClass  = {gr-qc}
}

@article{GWTC3,
  author        = {Abbott, R. and others},
  title         = {{GWTC-3}: Compact Binary Coalescences Observed by {LIGO} and {Virgo} during the Second Part of the Third Observing Run},
  journal       = {Phys. Rev. X},
  volume        = {13},
  pages         = {041039},
  year          = {2023},
  doi           = {10.1103/PhysRevX.13.041039},
  eprint        = {2111.03606},
  archivePrefix = {arXiv},
  primaryClass  = {gr-qc}
}

@misc{GWTC4,
  author        = {Abac, A. G. and others},
  title         = {{GWTC-4.0}: Updating the Gravitational-Wave Transient Catalog with Observations from the First Part of the Fourth {LIGO--Virgo--KAGRA} Observing Run},
  year          = {2025},
  eprint        = {2508.18082},
  archivePrefix = {arXiv},
  primaryClass  = {gr-qc}
}

@misc{GWTC5,
  author        = {{LIGO Scientific Collaboration} and {Virgo Collaboration} and {KAGRA Collaboration}},
  title         = {{GWTC-5.0}: Observations from the Second Part of the Fourth {LIGO--Virgo--KAGRA} Observing Run and Updates to the Gravitational-Wave Transient Catalog},
  year          = {2026},
  eprint        = {2605.27225},
  archivePrefix = {arXiv},
  primaryClass  = {gr-qc}
}

@article{Maggiore2020_ET,
  author        = {Maggiore, Michele and Van Den Broeck, Chris and Bartolo, Nicola and Belgacem, Enis and Bertacca, Daniele and Bizouard, Marie Anne and Branchesi, Marica and Clesse, Sebastien and Foffa, Stefano and Garcia-Bellido, Juan and Grimm, Stefan and Harms, Jan and Hinderer, Tanja and Matarrese, Sabino and Palomba, Cristiano and Peloso, Marco and Ricciardone, Angelo and Sakellariadou, Mairi},
  title         = {Science Case for the Einstein Telescope},
  journal       = {J. Cosmol. Astropart. Phys.},
  volume        = {2020},
  number        = {03},
  pages         = {050},
  year          = {2020},
  doi           = {10.1088/1475-7516/2020/03/050},
  eprint        = {1912.02622},
  archivePrefix = {arXiv},
  primaryClass  = {astro-ph.CO}
}

@article{Reitze2019_CosmicExplorer,
  author        = {Reitze, David and Adhikari, Rana X. and Ballmer, Stefan and Barish, Barry and Barsotti, Lisa and Billingsley, GariLynn and Brown, Duncan A. and Chen, Yanbei and Coyne, Dennis and Eisenstein, Robert and Evans, Matthew and Fritschel, Peter and Hall, Evan D. and Lazzarini, Albert and Lovelace, Geoffrey and Read, Jocelyn and Sathyaprakash, B. S. and Shoemaker, David and Smith, Joshua and Torrie, Calum and Vitale, Salvatore and Weiss, Rainer and Wipf, Christopher and Zucker, Michael},
  title         = {Cosmic Explorer: The U.S. Contribution to Gravitational-Wave Astronomy beyond LIGO},
  journal       = {Bull. Am. Astron. Soc.},
  volume        = {51},
  number        = {7},
  pages         = {035},
  year          = {2019},
  eprint        = {1907.04833},
  archivePrefix = {arXiv},
  primaryClass  = {astro-ph.IM}
}

@misc{Evans2021_CEHorizon,
  author        = {Evans, Matthew and Adhikari, Rana X. and Afle, Chaitanya and Ballmer, Stefan W. and Biscoveanu, Sylvia and Borhanian, Ssohrab and Brown, Duncan A. and Chen, Yanbei and Eisenstein, Robert and Gruson, Alexandra and Gupta, Anuradha and Hall, Evan D. and Huxford, Rachael and Kamai, Brittany and Kashyap, Rahul and Kissel, Jeff S. and Kuns, Kevin and Landry, Philippe and Lenon, Amber and Lovelace, Geoffrey and McCuller, Lee and Ng, Ken K. Y. and Nitz, Alexander H. and Read, Jocelyn and Sathyaprakash, B. S. and Shoemaker, David H. and Slagmolen, Bram J. J. and Smith, Joshua R. and Srivastava, Varun and Sun, Ling and Vitale, Salvatore and Weiss, Rainer},
  title         = {A Horizon Study for Cosmic Explorer: Science, Observatories, and Community},
  year          = {2021},
  eprint        = {2109.09882},
  archivePrefix = {arXiv},
  primaryClass  = {astro-ph.IM}
}

@article{Lindblom2008AccuracyStandards,
  author        = {Lindblom, Lee and Owen, Benjamin J. and Brown, Duncan A.},
  title         = {Model waveform accuracy standards for gravitational wave data analysis},
  journal       = {Phys. Rev. D},
  volume        = {78},
  pages         = {124020},
  year          = {2008},
  doi           = {10.1103/PhysRevD.78.124020},
  eprint        = {0809.3844},
  archivePrefix = {arXiv},
  primaryClass  = {gr-qc}
}

@article{Purrer2020_AccuracyRequirements,
  author        = {P{\"u}rrer, Michael and Haster, Carl-Johan},
  title         = {Gravitational waveform accuracy requirements for future ground-based detectors},
  journal       = {Phys. Rev. Research},
  volume        = {2},
  pages         = {023151},
  year          = {2020},
  doi           = {10.1103/PhysRevResearch.2.023151},
  eprint        = {1912.10055},
  archivePrefix = {arXiv},
  primaryClass  = {gr-qc}
}

@article{Jan2024AccuracyLimitations,
  author        = {Jan, Aasim and Ferguson, Deborah and Lange, Jacob and Shoemaker, Deirdre and Zimmerman, Aaron},
  title         = {Accuracy limitations of existing numerical relativity waveforms on the data analysis of current and future ground-based detectors},
  journal       = {Phys. Rev. D},
  volume        = {110},
  number        = {2},
  pages         = {024023},
  year          = {2024},
  doi           = {10.1103/PhysRevD.110.024023},
  eprint        = {2312.10241},
  archivePrefix = {arXiv},
  primaryClass  = {gr-qc}
}

@article{Ferguson2021_Readiness,
  author        = {Ferguson, Deborah and Jani, Karan and Laguna, Pablo and Shoemaker, Deirdre},
  title         = {Assessing the Readiness of Numerical Relativity for {LISA} and 3G Detectors},
  journal       = {Phys. Rev. D},
  volume        = {104},
  number        = {4},
  pages         = {044037},
  year          = {2021},
  doi           = {10.1103/PhysRevD.104.044037},
  eprint        = {2006.04272},
  archivePrefix = {arXiv},
  primaryClass  = {gr-qc}
}

@article{Thompson2025,
  title = {Use and interpretation of signal-model indistinguishability measures for gravitational-wave astronomy},
  author = {Thompson, Jonathan E. and Hoy, Charlie and Fauchon-Jones, Edward and Hannam, Mark},
  journal = {Phys. Rev. D},
  volume = {112},
  issue = {6},
  pages = {064011},
  numpages = {25},
  year = {2025},
  month = {Sep},
  publisher = {American Physical Society},
  doi = {10.1103/ddz7-x9zz},
  url = {https://link.aps.org/doi/10.1103/ddz7-x9zz},
  eprint = {2506.10530},
  archivePrefix = {arXiv},
  primaryClass  = {gr-qc}
}

@inproceedings{Fernando2019,
  author    = {Fernando, Milinda and Neilsen, David and Hirschmann, Eric and Sundar, Hari},
  title     = {A Scalable Framework for Adaptive Computational General Relativity on Heterogeneous Clusters},
  booktitle = {Proceedings of the ACM International Conference on Supercomputing},
  series    = {ICS '19},
  pages     = {1--12},
  year      = {2019},
  publisher = {Association for Computing Machinery},
  address   = {New York, NY, USA},
  doi       = {10.1145/3330345.3330346}
}

@article{Fernando2023,
  author  = {Fernando, M. and Neilsen, D. and Zlochower, Y. and Hirschmann, E. W. and Sundar, H.},
  title   = {Massively parallel simulations of binary black holes with adaptive wavelet multiresolution},
  journal = {Phys. Rev. D},
  volume  = {107},
  number  = {6},
  pages   = {064035},
  year    = {2023},
  doi     = {10.1103/PhysRevD.107.064035}
}

@article{Black2025_ORBIT,
  author        = {Black, William K. and Neilsen, David and Hirschmann, Eric W. and Van Komen, David F. and Fernando, Milinda},
  title         = {Nyquist-resolving gravitational waves via orbital frequency-based refinement},
  journal       = {Phys. Rev. D},
  volume        = {111},
  number        = {12},
  pages         = {124001},
  year          = {2025},
  doi           = {10.1103/PhysRevD.111.124001},
  eprint        = {2502.20282},
  archivePrefix = {arXiv},
  primaryClass  = {gr-qc}
}

@article{Etienne2024,
  author        = {Etienne, Zachariah B.},
  title         = {Improved moving-puncture techniques for compact binary simulations},
  journal       = {Phys. Rev. D},
  volume        = {110},
  number        = {6},
  pages         = {064045},
  year          = {2024},
  doi           = {10.1103/PhysRevD.110.064045},
  eprint        = {2404.01137},
  archivePrefix = {arXiv},
  primaryClass  = {gr-qc}
}

@article{Assumpcao2022_HyperbolicRelaxation,
  author        = {Assump{\c{c}}{\~a}o, Thiago and Werneck, Leonardo R. and Jacques, Terrence Pierre and Etienne, Zachariah B.},
  title         = {Fast hyperbolic relaxation elliptic solver for numerical relativity: Conformally flat, binary puncture initial data},
  journal       = {Phys. Rev. D},
  volume        = {105},
  number        = {10},
  pages         = {104037},
  year          = {2022},
  doi           = {10.1103/PhysRevD.105.104037},
  eprint        = {2111.02424},
  archivePrefix = {arXiv},
  primaryClass  = {gr-qc}
}

@misc{Tootle2025,
  author        = {Tootle, Samuel D. and Werneck, Leonardo R. and Assump{\c{c}}{\~a}o, Thiago and Jacques, Terrence Pierre and Etienne, Zachariah B.},
  title         = {Accelerating Numerical Relativity with Code Generation: CUDA-enabled Hyperbolic Relaxation},
  year          = {2025},
  eprint        = {2501.14030},
  archivePrefix = {arXiv},
  primaryClass  = {gr-qc}
}

@article{Lele1992,
  author  = {Lele, Sanjiva K.},
  title   = {Compact Finite Difference Schemes with Spectral-like Resolution},
  journal = {J. Comput. Phys.},
  volume  = {103},
  number  = {1},
  pages   = {16--42},
  year    = {1992},
  doi     = {10.1016/0021-9991(92)90324-R}
}

@article{Daszuta2024,
  author  = {Daszuta, Boris},
  title   = {Spectrally-tuned compact finite-difference schemes with domain decomposition and applications to numerical relativity},
  journal = {J. Comput. Phys.},
  volume  = {508},
  pages   = {112958},
  year    = {2024},
  doi     = {10.1016/j.jcp.2024.112958}
}

@article{Kim2007,
  author  = {Kim, Jae Wook},
  title   = {Optimised boundary compact finite difference schemes for computational aeroacoustics},
  journal = {J. Comput. Phys.},
  volume  = {225},
  number  = {1},
  pages   = {995--1019},
  year    = {2007},
  doi     = {10.1016/j.jcp.2007.01.008}
}

@article{Kim2010,
  author  = {Kim, Jae Wook},
  title   = {High-order compact filters with variable cut-off wavenumber and stable boundary treatment},
  journal = {Comput. Fluids},
  volume  = {39},
  number  = {7},
  pages   = {1168--1182},
  year    = {2010},
  doi     = {10.1016/j.compfluid.2010.02.007}
}

@article{Kim2013,
  author  = {Kim, Jae Wook},
  title   = {Quasi-disjoint pentadiagonal matrix systems for the parallelization of compact finite-difference schemes and filters},
  journal = {J. Comput. Phys.},
  volume  = {241},
  pages   = {168--194},
  year    = {2013},
  doi     = {10.1016/j.jcp.2013.01.046}
}

@article{KimSandberg2012,
  author  = {Kim, Jae Wook and Sandberg, Richard D.},
  title   = {Efficient parallel computing with a compact finite difference scheme},
  journal = {Comput. Fluids},
  volume  = {58},
  pages   = {70--87},
  year    = {2012},
  doi     = {10.1016/j.compfluid.2012.01.004}
}

@article{WuKim2024,
  author  = {Wu, Long and Kim, Jae Wook},
  title   = {Towards a genuinely stable boundary closure for pentadiagonal compact finite difference schemes},
  journal = {J. Comput. Phys.},
  volume  = {504},
  pages   = {112887},
  year    = {2024},
  doi     = {10.1016/j.jcp.2024.112887}
}

@article{Wang2018,
  author  = {Wang, Zhikai and Li, Jingye and Wang, Benfeng and Xu, Yiran and Chen, Xiaohong},
  title   = {A new central compact finite difference scheme with high spectral resolution for acoustic wave equation},
  journal = {J. Comput. Phys.},
  volume  = {366},
  pages   = {191--206},
  year    = {2018},
  doi     = {10.1016/j.jcp.2018.03.030}
}

@mastersthesis{Tyler2007,
  author  = {Tyler, Jonathan G.},
  title   = {Analysis and Implementation of High-Order Compact Finite Difference Schemes},
  school  = {Brigham Young University},
  address = {Provo, UT},
  year    = {2007},
  type    = {Master's thesis}
}

@article{BradyLivescu2019,
  author  = {Brady, P. T. and Livescu, D.},
  title   = {High-order, stable, and conservative boundary schemes for central and compact finite differences},
  journal = {Comput. Fluids},
  volume  = {183},
  pages   = {84--101},
  year    = {2019},
  doi     = {10.1016/j.compfluid.2018.12.010}
}

@article{Radia2022_AMR,
author        = {Radia, Miren and Sperhake, Ulrich and Drew, Amelia and Clough, Katy and Figueras, Pau and Lim, Eugene A. and Ripley, Justin L. and Aurrekoetxea, Josu C. and Fran{\c{c}}a, Tiago and Helfer, Thomas},
title         = {Lessons for adaptive mesh refinement in numerical relativity},
journal       = {Class. Quantum Grav.},
volume        = {39},
number        = {13},
pages         = {135006},
year          = {2022},
doi           = {10.1088/1361-6382/ac6fa9},
eprint        = {2112.10567},
archivePrefix = {arXiv},
primaryClass  = {gr-qc}
}

@article{Rashti2024_AMR,
author        = {Rashti, Alireza and Bhattacharyya, Maitraya and Radice, David and Daszuta, Boris and Cook, William and Bernuzzi, Sebastiano},
title         = {Adaptive mesh refinement in binary black holes simulations},
journal       = {Class. Quantum Grav.},
volume        = {41},
number        = {9},
pages         = {095001},
year          = {2024},
doi           = {10.1088/1361-6382/ad36a5},
eprint        = {2312.05438},
archivePrefix = {arXiv},
primaryClass  = {gr-qc}
}

@article{Daszuta2024_AdaptiveMeshes,
author        = {Daszuta, Boris and Cook, William and Hammond, Peter and Fields, Jacob and Guti{'e}rrez, Eduardo M. and Bernuzzi, Sebastiano and Radice, David},
title         = {Numerical relativity simulations of compact binaries: Comparison of cell- and vertex-centered adaptive meshes},
journal       = {Phys. Rev. D},
volume        = {112},
number        = {10},
pages         = {103006},
year          = {2025},
doi           = {10.1103/lxp5-c1g1},
eprint        = {2406.09139},
archivePrefix = {arXiv},
primaryClass  = {gr-qc}
}

@article{Lewis2018_GPU,
author        = {Lewis, Adam G. M. and Pfeiffer, Harald P.},
title         = {{GPU}-Accelerated Simulations of Isolated Black Holes},
journal       = {Class. Quantum Grav.},
volume        = {35},
number        = {9},
pages         = {095017},
year          = {2018},
doi           = {10.1088/1361-6382/aab5c9},
eprint        = {1804.09101},
archivePrefix = {arXiv},
primaryClass  = {gr-qc}
}

@article{AthenaK2024_NR,
author        = {Zhu, Hengrui and Fields, Jacob and Zappa, Francesco and Radice, David and Stone, James M. and Rashti, Alireza and Cook, William and Bernuzzi, Sebastiano and Daszuta, Boris},
title         = {Performance-Portable Numerical Relativity with {AthenaK}},
journal       = {Astrophys. J. Suppl. Ser.},
volume        = {278},
number        = {2},
pages         = {50},
year          = {2025},
eprint        = {2409.10383},
archivePrefix = {arXiv},
primaryClass  = {gr-qc}
}

@article{VisbalGaitonde2002,
  author  = {Visbal, Miguel R. and Gaitonde, Datta V.},
  title   = {On the Use of Higher-Order Finite-Difference Schemes on Curvilinear and Deforming Meshes},
  journal = {J. Comput. Phys.},
  volume  = {181},
  number  = {1},
  pages   = {155--185},
  year    = {2002},
  doi     = {10.1006/jcph.2002.7117}
}

@article{Teukolsky1982,
  author  = {Teukolsky, Saul A.},
  title   = {Linearized Quadrupole Waves in General Relativity and the Motion
             of Test Particles},
  journal = {Phys. Rev. D},
  volume  = {26},
  pages   = {745--750},
  year    = {1982},
  doi     = {10.1103/PhysRevD.26.745}
}

@article{Baumgarte2013,
  author        = {Baumgarte, Thomas W. and Montero, Pedro J. and Cordero-Carri{\'o}n, Isabel and M{\"u}ller, Ewald},
  title         = {Numerical Relativity in Spherical Polar Coordinates:
                   Evolution Calculations with the {BSSN} Formulation},
  journal       = {Phys. Rev. D},
  volume        = {87},
  number        = {4},
  pages         = {044026},
  year          = {2013},
  doi           = {10.1103/PhysRevD.87.044026},
  eprint        = {1211.6632},
  archivePrefix = {arXiv},
  primaryClass  = {gr-qc}
}

@article{Hilditch2013_Teukolsky,
  author        = {Hilditch, David and Baumgarte, Thomas W. and Weyhausen,
                   Andreas and Dietrich, Tim and Br{\"u}gmann, Bernd and
                   Montero, Pedro J. and M{\"u}ller, Ewald},
  title         = {Collapse of Nonlinear Gravitational Waves in
                   Moving-Puncture Coordinates},
  journal       = {Phys. Rev. D},
  volume        = {88},
  number        = {10},
  pages         = {103009},
  year          = {2013},
  doi           = {10.1103/PhysRevD.88.103009},
  eprint        = {1309.5008},
  archivePrefix = {arXiv},
  primaryClass  = {gr-qc}
}

@article{ZhouZhang2011,
    author = {Zhou, Hongbo and Zhang, Guanquan},
    title = {Prefactored optimized compact finite-difference schemes for second spatial derivatives},
    journal = {Geophysics},
    volume = {76},
    number = {5},
    pages = {WB87-WB95},
    year = {2011},
    month = {11},
    issn = {0016-8033},
    doi = {10.1190/geo2011-0048.1},
    url = {https://doi.org/10.1190/geo2011-0048.1},
    eprint = {https://pubs.geoscienceworld.org/seg/geophysics/article-pdf/76/5/WB87/3224764/geo2011-0048.pdf},
}

@article{Chen2023,
AUTHOR = {Chen, Liang and Huang, Jianping and Fu, Li-Yun and Peng, Weiting and Song, Cheng and Han, Jiale},
TITLE = {A Compact High-Order Finite-Difference Method with Optimized Coefficients for 2D Acoustic Wave Equation},
JOURNAL = {Remote Sensing},
VOLUME = {15},
YEAR = {2023},
NUMBER = {3},
ARTICLE-NUMBER = {604},
URL = {https://www.mdpi.com/2072-4292/15/3/604},
ISSN = {2072-4292},
DOI = {10.3390/rs15030604}
}

@article{Zlochower2005,
  author  = {Zlochower, Yosef and Baker, John G. and Campanelli, Manuela and Lousto, Carlos O.},
  title   = {Accurate Black Hole Evolutions by Fourth-Order Numerical Relativity},
  journal = {Phys. Rev. D},
  volume  = {72},
  pages   = {024021},
  year    = {2005},
  doi     = {10.1103/PhysRevD.72.024021}
}

@article{Bruegmann2008,
  author  = {Br{\"u}gmann, Bernd and Gonz{\'a}lez, Jos{\'e} A. and Hannam, Mark and Husa, Sascha and Sperhake, Ulrich and Tichy, Wolfgang},
  title   = {Calibration of Moving Puncture Simulations},
  journal = {Phys. Rev. D},
  volume  = {77},
  pages   = {024027},
  year    = {2008},
  doi     = {10.1103/PhysRevD.77.024027}
}

@unpublished{vankomenCFDframework,
  title  = {A Matrix-Form Compact Finite Difference Framework for Octree Adaptive Meshes},
  author = {Van Komen, David F. and Carroll, Andrew J. and Sundar, Hari and Neilsen, David and Hirschmann, Eric W.},
  note   = {In preparation},
  year   = {2026}
}

@article{Brown2008,
  author  = {Brown, J. David},
  title   = {Puncture Evolution of {S}chwarzschild Black Holes},
  journal = {Phys. Rev. D},
  volume  = {77},
  pages   = {044018},
  year    = {2008},
  eprint  = {0705.3845},
  archivePrefix = {arXiv},
  primaryClass  = {gr-qc}
}

@article{Brown2009,
  author  = {Brown, J. David},
  title   = {Covariant Formulations of {B}aumgarte, {S}hapiro, {S}hibata, and {N}akamura and the Standard Gauge},
  journal = {Phys. Rev. D},
  volume  = {79},
  pages   = {104029},
  year    = {2009},
  eprint  = {0902.3652},
  archivePrefix = {arXiv},
  primaryClass  = {gr-qc}
}

@article{Montero2012,
  author  = {Montero, Pedro J. and Cordero-Carri{\'o}n, Isabel},
  title   = {{BSSN} equations in spherical coordinates without regularization: vacuum and non-vacuum spherically symmetric spacetimes},
  journal = {Phys. Rev. D},
  volume  = {85},
  pages   = {124037},
  year    = {2012},
  eprint  = {1204.5377},
  archivePrefix = {arXiv},
}

@article{Alcubierre2003,
  author  = {Alcubierre, Miguel and Br{\"u}gmann, Bernd and Diener, Peter and Koppitz, Michael and Pollney, Denis and Seidel, Edward and Takahashi, Ryoji},
  title   = {Gauge Conditions for Long-Term Numerical Black Hole Evolutions without Excision},
  journal = {Phys. Rev. D},
  volume  = {67},
  pages   = {084023},
  year    = {2003}
}

@techreport{KreissOliger1973,
  author      = {Kreiss, Heinz-Otto and Oliger, Joseph},
  title       = {Methods for the Approximate Solution of Time Dependent Problems},
  institution = {World Meteorological Organization / International Council of Scientific Unions},
  type        = {GARP Publications Series},
  number      = {10},
  year        = {1973}
}

@article{Campanelli2006,
  author  = {Campanelli, Manuela and Lousto, Carlos O. and Marronetti, Pedro and Zlochower, Yosef},
  title   = {Accurate Evolutions of Orbiting Black-Hole Binaries without Excision},
  journal = {Phys. Rev. Lett.},
  volume  = {96},
  pages   = {111101},
  year    = {2006}
}

@article{Baker2006,
  author  = {Baker, John G. and Centrella, Joan and Choi, Dae-Il and Koppitz, Michael and van Meter, James},
  title   = {Gravitational-Wave Extraction from an Inspiraling Configuration of Merging Black Holes},
  journal = {Phys. Rev. Lett.},
  volume  = {96},
  pages   = {111102},
  year    = {2006}
}

@article{Hannam2007,
  author  = {Hannam, Mark and Husa, Sascha and Pollney, Denis and Br{\"u}gmann, Bernd and {\'O} Murchadha, Niall},
  title   = {Geometry and Regularity of Moving Punctures},
  journal = {Phys. Rev. Lett.},
  volume  = {99},
  pages   = {241102},
  year    = {2007}
}

@article{Chirvasa2010,
  author  = {Chirvasa, M. and Husa, S.},
  title   = {Finite Difference Methods for Second Order in Space, First Order in Time Hyperbolic Systems and the Linear Shifted Wave Equation as a Model Problem in Numerical Relativity},
  journal = {J. Comput. Phys.},
  volume  = {229},
  number  = {7},
  pages   = {2675--2696},
  year    = {2010},
  doi     = {10.1016/j.jcp.2009.12.016},
  eprint  = {0812.3752},
  archivePrefix = {arXiv},
  primaryClass  = {gr-qc}
}

@article{Brown2009Turduckening,
  author  = {Brown, David and Diener, Peter and Sarbach, Olivier and Schnetter, Erik and Tiglio, Manuel},
  title   = {Turduckening Black Holes: An Analytical and Computational Study},
  journal = {Phys. Rev. D},
  volume  = {79},
  number  = {4},
  pages   = {044023},
  year    = {2009},
  doi     = {10.1103/PhysRevD.79.044023},
  eprint  = {0809.3533},
  archivePrefix = {arXiv},
  primaryClass  = {gr-qc}
}

@techreport{WilsonDemurenCarpenter1998,
  author      = {Wilson, Robert V. and Demuren, Ayodeji O. and Carpenter, Mark},
  title       = {{Higher-Order Compact Schemes for Numerical Simulation of Incompressible Flows}},
  institution = {Institute for Computer Applications in Science and Engineering,
                 NASA Langley Research Center},
  type        = {NASA Contractor Report},
  number      = {NASA/CR-1998-206922},
  year        = {1998},
  month       = {feb},
  address     = {Hampton, Virginia},
  note        = {ICASE Report No. 98-13},
  url         = {https://ntrs.nasa.gov/citations/19980022720}
}

@InProceedings{Akpan_compact,
author="Akpan, Okon H.",
editor="Li, Keqiu
and Jesshope, Chris
and Jin, Hai
and Gaudiot, Jean-Luc",
title="On a High-Order Compact Scheme and Its Utilization in Parallel Solution of a Time-Dependent System on a Distributed Memory Processor",
booktitle="Network and Parallel Computing",
year="2007",
publisher="Springer Berlin Heidelberg",
address="Berlin, Heidelberg",
pages="1--12",
isbn="978-3-540-74784-0"
}

@article{SAN2012105,
  author  = {San, Omer and Staples, Anne E.},
  title   = {High-order methods for decaying two-dimensional homogeneous isotropic turbulence},
  journal = {Computers \& Fluids},
  volume  = {63},
  pages   = {105--127},
  year    = {2012},
  doi     = {10.1016/j.compfluid.2012.04.006}
}

@article{Calabrese_2003,
doi = {10.1088/0264-9381/20/20/102},
url = {https://doi.org/10.1088/0264-9381/20/20/102},
year = {2003},
month = {sep},
publisher = {},
volume = {20},
number = {20},
pages = {L245},
author = {Gioel Calabrese and Luis Lehner and David Neilsen and Jorge Pullin and Oscar Reula and Olivier Sarbach and Manuel Tiglio},
title = {Novel finite-differencing techniques for numerical relativity: application to black-hole excision},
journal = {Classical and Quantum Gravity}
}

@article{Calabrese_2004,
doi = {10.1088/0264-9381/21/24/004},
url = {https://doi.org/10.1088/0264-9381/21/24/004},
year = {2004},
month = {nov},
publisher = {},
volume = {21},
number = {24},
pages = {5735},
author = {Calabrese, Gioel and Lehner, Luis and Reula, Oscar and Sarbach, Olivier and Tiglio, Manuel},
title = {Summation by parts and dissipation for domains with excised regions},
journal = {Classical and Quantum Gravity}
}

@article{PhysRevD.64.061501,
  title = {Black hole excision for dynamic black holes},
  author = {Alcubierre, Miguel and Br{\"u}gmann, Bernd and Pollney, Denis and Seidel, Edward and Takahashi, Ryoji},
  journal = {Phys. Rev. D},
  volume = {64},
  issue = {6},
  pages = {061501(R)},
  numpages = {5},
  year = {2001},
  month = {Aug},
  publisher = {American Physical Society},
  doi = {10.1103/PhysRevD.64.061501},
  url = {https://link.aps.org/doi/10.1103/PhysRevD.64.061501}
}

@article{Gustafsson1981,
author = {Gustafsson, Bertil},
title = {The Convergence Rate for Difference Approximations to General Mixed Initial-Boundary Value Problems},
journal = {SIAM Journal on Numerical Analysis},
volume = {18},
number = {2},
pages = {179-190},
year = {1981},
doi = {10.1137/0718014},
URL = {https://doi.org/10.1137/0718014},
eprint = {https://doi.org/10.1137/0718014}
}

@article{SvardNordstrom2006,
title = {On the order of accuracy for difference approximations of initial-boundary value problems},
journal = {Journal of Computational Physics},
volume = {218},
number = {1},
pages = {333-352},
year = {2006},
issn = {0021-9991},
doi = {https://doi.org/10.1016/j.jcp.2006.02.014},
url = {https://www.sciencedirect.com/science/article/pii/S0021999106000878},
author = {Magnus Svärd and Jan Nordström},
}

@article{Chu1998ATC,
  title={A Three-Point Combined Compact Difference Scheme},
  author={Peter C. Chu and Chen-Wu Fan},
  journal={Journal of Computational Physics},
  year={1998},
  volume={140},
  pages={370-399},
  url={https://api.semanticscholar.org/CorpusID:6869614}
}

@misc{theligoscientificcollaboration2026gwtc60observationsendfourth,
      title={{GWTC-6.0}: Observations Up to the End of the Fourth {LIGO-Virgo-KAGRA} Observing Run}, 
      author={{The LIGO Scientific Collaboration} and {the Virgo Collaboration} and {the KAGRA Collaboration} and additional authors},
      year={2026},
      eprint={2612.23563},
      archivePrefix={arXiv},
      primaryClass={gr-qc},
      url={https://arxiv.org/abs/2612.23563}, 
}

\end{document}